\documentclass[11pt]{article}

\usepackage[letterpaper, hmargin=1in, top=1in, bottom=1.2in, footskip=0.6in]{geometry}
\usepackage{titlesec}
\titleformat{\section}[block]{\filcenter\normalfont\bfseries\large}{\thesection.}{.5em}{}\titlespacing*{\section}{0pt}{2\baselineskip}{1\baselineskip}
\titleformat{\subsection}[runin]{\normalfont\bfseries}{\thesubsection.}{.4em}{}[.]\titlespacing{\subsection}{0pt}{2ex plus .1ex minus .2ex}{.8em}
\titleformat{\subsubsection}[runin]{\normalfont\itshape}{\thesubsubsection.}{.3em}{}[.]\titlespacing{\subsubsection}{0pt}{1ex plus .1ex minus .2ex}{.5em}
\titleformat{\paragraph}[runin]{\normalfont\itshape}{\theparagraph.}{.3em}{}[.]\titlespacing{\paragraph}{0pt}{1ex plus .1ex minus .2ex}{.5em}

\usepackage[labelfont=bf,font=small,labelsep=period]{caption}
\usepackage[T1]{fontenc}
\usepackage[utf8]{inputenc}
\usepackage{lmodern}
\usepackage{float} 
\let\originalleft\left
\let\originalright\right
\renewcommand{\left}{\mathopen{}\mathclose\bgroup\originalleft}
\renewcommand{\right}{\aftergroup\egroup\originalright}

\usepackage{amsmath}
\usepackage{amssymb}
\usepackage{amsfonts}
\usepackage{latexsym}
\usepackage{amsthm}
\usepackage{amsxtra}
\usepackage{amscd}
\usepackage{bbm}
\usepackage{mathrsfs}
\usepackage{bm}
\usepackage{mathtools}

\usepackage{tikz}
\usetikzlibrary{arrows,decorations.pathmorphing,backgrounds,positioning,fit,petri}

\usepackage{graphicx, color}

\definecolor{darkred}{rgb}{0.9,0,0.3}
\definecolor{darkblue}{rgb}{0,0.3,0.9}

\definecolor{vdarkred}{rgb}{0.6,0,0.2}
\definecolor{vdarkblue}{rgb}{0,0.2,0.6}
\usepackage[pdftex, colorlinks, linkcolor=vdarkblue,citecolor=vdarkred]{hyperref}

\usepackage{booktabs}
\usepackage[nottoc,notlof,notlot]{tocbibind}
\usepackage{cite} 

\numberwithin{equation}{section}
\numberwithin{figure}{section}

\usepackage{enumitem}

\theoremstyle{plain} 
\newtheorem{theorem}{Theorem}[section]
\newtheorem*{theorem*}{Theorem}
\newtheorem{lemma}[theorem]{Lemma}
\newtheorem*{lemma*}{Lemma}

\newtheorem*{corollary*}{Corollary}
\newtheorem{proposition}[theorem]{Proposition}
\newtheorem*{proposition*}{Proposition}

\newtheorem*{conjecture*}{Conjecture}

\theoremstyle{definition} 

\newtheorem*{definition*}{Definition}

\newtheorem*{example*}{Example}
\newtheorem{remark}[theorem]{Remark}
\newtheorem*{remark*}{Remark}
\newtheorem{assumption}[theorem]{Assumption}
\newtheorem*{assumption*}{Assumption}

\renewcommand{\b}[1]{\boldsymbol{\mathrm{#1}}} 
\renewcommand{\r}{\mathrm} 
\newcommand{\bb}{\mathbb} 

\newcommand{\R}{\mathbb{R}}
\newcommand{\C}{\mathbb{C}}
\newcommand{\N}{\mathbb{N}}
\newcommand{\Z}{\mathbb{Z}}

\newcommand{\T}{\mathbb{T}}

\newcommand{\ee}{\r e}

\newcommand{\dd}{\r d}
\newcommand*{\deq}{\mathrel{\vcenter{\baselineskip0.65ex \lineskiplimit0pt \hbox{.}\hbox{.}}}=}
\newcommand*{\eqd}{=\mathrel{\vcenter{\baselineskip0.65ex \lineskiplimit0pt \hbox{.}\hbox{.}}}}

\renewcommand{\leq}{\leqslant}
\renewcommand{\geq}{\geqslant}
\renewcommand{\epsilon}{\varepsilon}

\newcommand{\K}{M}

\newcommand{\hatN}{\hat{N}}

\title{The $N \rightarrow \infty$ and $N \rightarrow 0$ limits of interacting Bose gases of $N$ species in thermal equilibrium}

\author{	
J\"urg Fr\"ohlich
\and Antti Knowles
\and Vedran Sohinger
}

\begin{document}

\maketitle

\begin{abstract}
We study interacting gases of $N$ identical species of bosons in thermal equilibrium and analyze the $N \rightarrow \infty$ and $N \rightarrow 0$ limits of their grand canonical Gibbs states. When writing the free energy and reduced density matrices in the Ginibre loop ensemble, the parameter $N$ is regarded as an arbitrary complex number. In the limit $N \rightarrow \infty$, we obtain an ideal Bose gas with a renormalized chemical potential. In this regime, we derive a rigorous and systematic $\frac{1}{N}$ expansion, the leading term of which corresponds to trees. In the $N \rightarrow 0$ limit, we obtain a regularized version of the Edwards model of a weakly self-avoiding random walk.
\end{abstract}

\section{Introduction}

\subsection{Motivation and statement of the problem}
In this paper, we consider interacting Bose gases of $N$ identical species of particles in thermal equilibrium, and we study the limits $N \rightarrow \infty$ and $N \rightarrow 0$ of the grand canonical Gibbs states of such gases. The goal of our study is to shed some light on Bose-Einstein condensation. By letting $N \rightarrow \infty$ and $N \rightarrow 0$, as well as in the (single-species) mean-field limit, we identify regimes 
known to exhibit a critical point, and the onset of a \emph{condensation transition}. 
\begin{itemize}
\item[(1)] We show that the limit $N \rightarrow \infty$ corresponds to a free (ideal) Bose gas, with a suitably renormalized chemical potential. The phase transition in this regime is well understood; see \cite{Araki_Woods, Betz_Ueltschi, Cannon, Lewis_Pule, Landau_Wilde, Suto_1993,Suto_2002,Ueltschi_2006} and references therein. 
\item[(2)] We show that the limit $N \rightarrow 0$ corresponds to a regularized version of the Edwards model of a \emph{weakly self-avoiding (WSAW) walk} \cite{Edwards, Westwater}, in which the phase transition is also understood by means of lace expansions; see \cite{Bauerschmidt_Brydges_Slade_1,Bauerschmidt_Brydges_Slade_2,Brydges_Spencer,Hara_Slade_1,Hara_Slade_2} and references therein. This is also referred to as the \emph{de Gennes limit}. We also refer the reader to \cite{Arnaudon_Iagolnitzer_Magnen, Iagolnitzer_Magnen}.
\item[(3)] The \emph{mean-field limit} in the single-species regime $N=1$ has been studied more extensively than the limits in (1)--(2); see \cite{AFP24,AFPR26,AR21,CKRT,Dinh_Rougerie,FaRo,FKSS_2017,FKSS_2019,FKSS_2020_1,FKSS_2022,FKSS_2023,Jougla_Rougerie,LNR_1,LNR_2,LNR_3,LNR_4,Liang, Liang_2,Lu,Lu_Nam_Zhu,Nam_Liang_Zhu,Nam_Zhu_Zhu,Nam_Zhu_Zhu_2,Nam_Zhu_Zhu_3,RS22,RS23,Salmhofer_2020, Sohinger_2019} and references therein. Here one obtains a classical field-theory in the limit.
\end{itemize}

In (1) and (2) above, the number $N$ of species of particles in the Bose gas appears as a parameter in the Ginibre loop representation. In particular, it can take arbitrary complex values. This point of view and related ideas have been developed in \cite{Moshe_Zinn-Justin}. The Bogoliubov limit, corresponding to large density and weak interactions, is also relevant in this context. This was first done in the seminal paper \cite{Bogoliubov} and has been studied more recently in \cite{Fournais_Solovej_1,Fournais_Solovej_2,Haberberger_Hainzl_Nam_Seiringer_Triay,Boccato_Brennecke_Cenatiempo_Schlein}. 

We consider $N \in \N^*$ identical species of non-relativistic spinless bosons in a spatial domain $\Lambda \subset \R^d$. Given $n_1, \ldots, n_N \in \N^*$, we consider the Hamiltonian of $n_a$ non-relativistic bosons of species $a=1,\ldots,N$ given by 
\begin{equation}
\label{Hamiltonian_introduction}
H_{n_1,\ldots,n_N}=-\frac{1}{2m}\,\sum_{a=1}^{N} \sum_{i=1}^{n_a} \Delta_i^{a}+
\frac{\lambda}{2N} \sum_{a,b=1}^{N} \sum_{i=1}^{n_a} \sum_{j=1}^{n_b} v(x_i^{a}-x_j^{b})\,;
\end{equation}
see \eqref{x^a} below for the precise notation. We denote by $\Delta_i^a$ the operator $\Delta$ acting on the variable $x_i^a$ for $a=1,\ldots,N$ and $i=1,\ldots,n_a$.
In \eqref{Hamiltonian_introduction}, the parameter $m>0$ corresponds to the mass of the bosons and $\lambda \geq 0$ is a coupling constant.
The Hamiltonian \eqref{Hamiltonian_introduction} is densely defined on the Hilbert space 
\begin{equation}
\label{Hilbert_space_introduction}
\mathcal{H}_{n_1} \otimes \cdots \otimes \mathcal{H}_{n_N}\,,
\end{equation}
where $\mathcal{H}_n=L^2_{\mathrm{sym}}(\Lambda^n)$ is the subspace of $L^2(\Lambda^n)$ of wave functions that are symmetric under permutation of their $n$ arguments.

We introduce the new parameter $\nu \deq \frac{1}{m}$. The mean field-limit in the single-species regime (3) above corresponds to setting $N=1$ and to letting $\nu \rightarrow 0$ with $\lambda=\lambda_0 \nu^2$ and $\lambda_0 \geq 0$ fixed. Similarly, in the single-species regime $N=1$, one can consider the \emph{large-mass (classical particle)} limit, which corresponds to $\nu \rightarrow 0$ with $\lambda=\lambda_0$ fixed. This was studied on the lattice in \cite[Sections 4 and 5.2]{FKSS_2023}, and on the continuum in \cite{Garouniatis_Saksida_Sohinger}; in the latter work it was also necessary to suitably tune the chemical potential. 

The first goal of our paper is to study the \emph{$N \rightarrow \infty$ (large number of species) limit}. Here, we set $\nu$ and $\lambda_0$ to $1$.
We work in the grand canonical ensemble and analyze the limit as $N \rightarrow \infty$ of the grand canonical partition function and of the reduced density matrices associated with the Hamiltonian
\begin{equation*}
\bigoplus_{n_1,\ldots,n_N \in \N} H_{n_1,\ldots,n_N}
\end{equation*}
acting on the $N$-species bosonic Fock space given by
\begin{equation}
\label{F^N}
\mathcal{F}^{\otimes N} \deq \bigoplus_{n_1,\ldots,n_N \in \N} \mathcal{H}_{n_1} \otimes \cdots \otimes \mathcal{H}_{n_N}\,.
\end{equation}
The precise definitions are given in \eqref{Z^N_definition} and \eqref{Gamma_{p_1,...,p_N}} below. By using \eqref{Hamiltonian_introduction} and the Ginibre loop representation given in Lemma \ref{Ginibre_representation_Z} below, we can regard $N>0$ as a parameter which now no longer has to be a positive integer. 
Furthermore, the fact that we introduce different species of bosons becomes invisible in the setup: in the Ginibre representation, we multiply every loop by $N$ and every interaction by $\frac{1}{N}$.

The second goal of our paper is to study the \emph{$N \rightarrow 0$ (de Gennes) limit} in the setup given by the Ginibre representation from above. In this limit, we are again interested in the behaviour of the grand canonical partition function and of the reduced density matrices. Our main results are stated in Theorems \ref{Theorem_1} and \ref{Theorem_2} below.

\begin{remark}
\label{lambda_lambda'_remark}
Instead of \eqref{Hamiltonian_introduction}, one can can also consider 
\begin{equation}
\label{Hamiltonian_introduction_tilde}
\widetilde{H}_{n_1,\ldots,n_N}=-\frac{1}{2m}\,\sum_{a=1}^{N} \sum_{i=1}^{n_a} \Delta_i^{a}+
\frac{\lambda}{2N} \mathop{\sum^{N}_{a,b=1}}_{a \neq b} \sum_{i=1}^{n_a} \sum_{j=1}^{n_b} v(x_i^{a}-x_j^{b})+\frac{\lambda'}{2N} \sum^{N}_{a=1}\sum_{i,j=1}^{n_a} v(x_i^{a}-x_j^{a})\,,
\end{equation}
for general coupling constants $\lambda, \lambda' \geq 0$. In other words, in  \eqref{Hamiltonian_introduction_tilde}, the interactions are scaled differently, depending on whether they are bosons of the same species or a different species.
We do not pursue this in the current paper.
\end{remark}

\subsubsection*{Notation and conventions} We denote by $\mathbb{N}^* \deq \{1,2,3,\ldots\}$ the set of positive integers and by $\mathbb{N} \deq \{0,1,2,\ldots\}$ the set of nonnegative integers.
Given $A,B>0$ and parameters $a_1, \dots, a_n$ for some $n \in \N$, we write $A \lesssim_{a_1,\ldots,a_n} B$ if $A \leq C B$ for some $C>0$ which depends on $a_1,\ldots,a_n$.
When it is more convenient, we also write this as $A=\mathcal{O}_{a_1,\ldots,a_n}(B)$ or $C=C_{a_1,\ldots,a_n}$. The constant $C$ can change from line to line. We write $A \sim B$ if $A \lesssim B$ and $B \lesssim A$.

\subsection{General setup}
\label{General_setup}

Given $d \in \N^{*}$, we fix the spatial domain to be torus $\Lambda=\T^d \equiv [0,1)^d$. Throughout the paper, we make the following assumption on the two-body interaction potential.
\begin{assumption}[The interaction potential]
\label{Assumption_on_v}
We consider $v:\Lambda \rightarrow [0,\infty)$ which is bounded, even, and not identically zero.
\end{assumption}

\begin{remark}
\label{thermodynamic_limit}
In order to study the thermodynamic limit as $\Lambda \nearrow \R^d$, one would have to make suitable integrability or decay assumptions on $v$ at infinity, in addition to Assumption \ref{Assumption_on_v}. This was done in the mean-field and large-mass limit on the lattice in \cite[Section 5]{FKSS_2023} and in the large-mass limit in the continuum in \cite[Section 5]{Garouniatis_Saksida_Sohinger}. The thermodynamic limit is of particular interest in the study of phase transitions, for instance Bose-Einstein condensation for $d \geq 3$. During the preparation of our manuscript, Bose-Einstein condensation at positive temperature in the three-dimensional dilute hard-sphere gas was established in \cite{OpenAI}. For brevity, in this paper we do not pursue the thermodynamic limit.
\end{remark}

For fixed $N \in \N^*$ and $n_1,\ldots,n_N \in \N$, we write elements of $\mathcal{H}_{n_1} \otimes \cdots \otimes \mathcal{H}_{n_N}$ as 
$f(\b{x}^1,\ldots,\b{x}^N)$, where 
\begin{equation}
\label{x^a}
\b{x}^{a}=(x_1^{a}, \ldots, x_{n_a}^{a}) \in \Lambda^{n_a} \text{ for } a=1,\ldots,N\,. 
\end{equation}
Here, $a$ denotes the label of the species. In particular, $f$ as above is invariant under the action of the group $S_{n_1} \times \cdots \times S_{n_N}$ acting on its arguments, i.e.\
\begin{equation*}
(\pi_1,\ldots, \pi_N) f (\b{x}^1,\ldots,\b{x}^N) \deq
f(\pi_1 \b{x}^1,\ldots,\pi_N \b{x}^N)\,,
\end{equation*}
where for $\sigma \in S_n$ and $\b{x} \in \Lambda^n$, we define
$\sigma \b{x}\deq(x_{\sigma(1)},\ldots,x_{\sigma(n)}).$ Moreover, we write
\begin{equation}
\label{permutation_x}
(\pi_1, \ldots,  \pi_N) (\b{x}^1,\ldots,\b{x}^N) \deq (\pi_1 \b{x}^1,\ldots,\pi_N \b{x}^N)\,.
\end{equation}
In \eqref{permutation_x} and throughout the sequel, we adopt the convention that $\pi_1$ permutes the labels $\{1,2\ldots,n_1\}$, $\pi_2$ permutes the labels $\{n_1+1,n_1+2,\ldots,n_1+n_2-1\}$, etc.\

We henceforth fix a parameter $\kappa>0$.
Let  $n_1,\ldots,n_N \in \N$ be given. On the sector $\mathcal{H}_{n_1} \otimes \cdots \otimes \mathcal{H}_{n_N}$ of $\mathcal{F}^{\otimes N}$, we define the Hamiltonian 
\begin{equation}
\label{H_{n_1,...,n_N}}
H_{n_1,\ldots,n_N} \deq -\frac{1}{2}\,\sum_{a=1}^{N} \sum_{i=1}^{n_a} \Delta_i^{a}+
\frac{1}{2 N} \sum_{a,b=1}^{N} \sum_{i=1}^{n_a} \sum_{j=1}^{n_b} v(x_i^{a}-x_j^{b})\,.
\end{equation}

In this paper, we work in the \emph{grand canonical ensemble}. To that end, we work on the $N$-species bosonic Fock space \eqref{F^N}, where the number of particle of each species can vary. The grand canonical partition function for $N$ species of interacting bosons at inverse temperature $\beta>0$ is defined as
\begin{equation}
\label{Z^N_definition}
\Xi^{N} \deq \sum_{n_1,\ldots,n_N \in \N} \mathrm{Tr} \,\left(\ee^{-\kappa(n_1+\cdots+n_N)}\, \ee^{-\beta H_{n_1,\ldots,n_N}} P^+_{n_1} \otimes \cdots \otimes P^+_{n_N} \right)\,,
\end{equation}
where $P^+_n$ denotes the orthogonal projection onto the symmetric subspace $\mathcal{H}_n=L^2_{\mathrm{sym}}(\Lambda^n)$ of $L^2(\Lambda^n)$. Using \eqref{Z^N_definition}, we define the \emph{grand canonical Gibbs state} 
\begin{equation}
\label{rho}
\rho\deq\mathop{\bigoplus}_{n_1, \ldots, n_N \in \N} \rho_{n_1,\ldots,n_N}
\end{equation}
on $\mathcal{F}^{\otimes N}$ as
\begin{equation}
\label{rho_{n_1,...,n_N}}
\rho_{n_1,\ldots,n_N}\deq\frac{1}{\Xi^{N}}\,\ee^{-\kappa(n_1+\cdots+n_N)}\,\ee^{-\beta H_{n_1,\ldots,n_N}}\,
P^+_{n_1} \otimes \cdots \otimes P^+_{n_N} 
\end{equation}
for $n_1, \ldots, n_N \in \N$. By scaling, we can set $\beta=1$ throughout the sequel; we refer the reader to \cite[Section 1]{FKSS_2020_2} for a more detailed explanation.

For $p_1, \ldots, p_N \in \N$, we define the \emph{reduced $(p_1,\ldots,p_N)$--particle density matrix} as
\begin{equation}
\label{Gamma_{p_1,...,p_N}}
\Gamma^N_{p_1, \ldots, p_N}\deq\sum_{n_1, \ldots, n_N \in \N} \prod_{a=1}^{N} \Biggl[ 
\frac{(p_a+n_a)!}{n_a!}\,\mathrm{Tr}_{p_a+1,\ldots,p_a+n_a}^{a}\Biggr]\, \rho_{p_1+n_1, \ldots, p_N+n_N}\,.
\end{equation}
In \eqref{Gamma_{p_1,...,p_N}}, $\mathrm{Tr}_{p_a+1,\ldots,p_a+n_a}^{a}$ denotes the partial trace over the coordinates $x_{p_a+1}^{a}, \ldots, x_{p_a+n_a}^{a}$.
When $p_a=0$ for some $1 \leq a \leq N$, by convention the expression in \eqref{Gamma_kernel} does not depend on $\mathbf{x}^a$ or $\mathbf{y}^a$ (as we integrate out the $\mathbf{x}^a$ dependence in \eqref{Gamma_{p_1,...,p_N}}), and we take $\mathbf{x}^a=\mathbf{y}^a=\emptyset$.

\subsection{The Ginibre representation}

We now write \eqref{Z^N_definition} and \eqref{Gamma_{p_1,...,p_N}} in the Ginibre representation, following \cite{Ginibre}. 
Given $T \geq 0$, and $x,y \in \Lambda$, let us denote by $\Omega^{T}_{y,x}$ the set of continuous paths $\omega: [0,T] \rightarrow \Lambda$ such that $\omega(0)=x$ and $\omega(T)=y$. 
With this notation, we call $T$ the \emph{duration} of $\omega \in \Omega^T$.
We then write
\begin{equation*}
\Omega^{T} \deq \bigcup_{x,y \in \Lambda} \Omega^{T}_{y,x}\,,\qquad \Omega \deq \bigcup_{T \geq 0} \Omega^{T}\,.
\end{equation*}

Given $x \in \Lambda$, we denote by $\mathbb{P}^{T}_{x}(\dd \omega)$ the law on $\Omega^T$ of the standard Brownian motion equal to $x$ at time $t=0$, with periodic boundary conditions on $\Lambda$. For $x,y \in \Lambda$, let $\mathbb{P}^{T}_{y,x}$ denote the law on $\Omega^T$ of the Brownian bridge equal to $x$ at time $t=0$ and equal to $y$ at time $t=T$, with periodic boundary conditions on $\Lambda$.

For $t>0$, we denote the heat kernel $\psi^t: \Lambda \rightarrow \R$ by
\begin{equation}
\label{heat_kernel}
\psi^t(x) \deq (\ee^{t \Delta /2})_{x,0} = \sum_{n \in \Z^d} \frac{1}{(2 \pi t)^{d/2}}\, \ee^{-\frac{|x-n|^2}{2t}}
\end{equation}
The heat kernel \eqref{heat_kernel} satisfies the estimate
\begin{equation}
\label{heat_kernel_estimate}
0 \leq \psi^t(x) \lesssim_d 1+\frac{1}{t^{d/2}}\,.
\end{equation}
One obtains \eqref{heat_kernel_estimate} from \eqref{heat_kernel} by considering Riemann sums; see also \cite[Lemma 2.2]{FKSS_2020_1}. 

We define the positive measure

\begin{equation}
\label{W^T_definition} 
\mathbb{W}^{T}_{y,x}(\dd \omega) \deq \psi^{T}(y-x) \, \bb P^{T}_{y,x}(\dd \omega)\,.
\end{equation}
In particular, it can be characterized in terms of its finite-dimensional distribution as follows. For all $n \in \N^*$, $0 <t_1 <\cdots t_n <T$ and $f: \Lambda^n \rightarrow \C$ continuous, we have
\begin{multline} 
\label{W^T_identity} 
\int \mathbb{W}^{T}_{y,x}(\dd \omega)\, f(\omega(t_1), \dots, \omega(t_n))
\\
= \int \dd {x}_{1} \cdots \dd {x}_{n} \, \psi^{{t}_{1}}({x}_{1} -x) \,\psi^{{t}_{2}-{t}_{1}} ({x}_{2}-{x}_{1}) \cdots \psi^{{t}_{n}- {t}_{n-1}} ({x}_{n}-{x}_{n-1}) \,\psi^{T -{t}_n} (y - x_n) \, f({x}_{1},\ldots,{x}_{n})\,.
\end{multline}
In particular, we can write
\begin{equation}
\label{path_measures_1}
\mathbb{W}^{T}_{y,x}(\dd \omega) =
\mathbb{P}^{T}_{x}(\dd \omega)\,\delta\left(\omega(T) - y\right)\,.
\end{equation}
We also use the shorthand
\begin{equation}
\label{path_measures_2}
\mathbb{W}^{T} (\dd \omega) \deq \int \dd x\, \mathbb{W}^{T}_{x,x}(\dd \omega)\,.
\end{equation}
With notation as in \eqref{path_measures_1}--\eqref{path_measures_2}, $\mathbb{W}^T(\dd \omega)$ is the path measure for \emph{closed paths} (loops), and $\mathbb{W}^{T}_{y,x}(\dd \omega)$ is the measure for \emph{open} paths from $x$ to $y$.

For $\kappa>0$ as in \eqref{Z^N_definition}, we define the \emph{loop measure}
\begin{equation}
\label{L_kappa}
\int \mathbb{L}_{\kappa}(\dd \omega) \deq \sum_{r=1}^{\infty} \frac{\ee^{-\kappa r}}{r}\,\int \mathbb{W}^{r}(\dd \omega) 
= \sum_{r=1}^{\infty} \frac{\ee^{-\kappa r}}{r}\,\int \dd x\,\int \mathbb{W}^{r}_{x,x}(\dd \omega)\,.
\end{equation}
Given $\omega \in \Omega^r$ and $\tilde{\omega} \in \Omega^{\tilde{r}}$ with $r, \tilde{r} \in \N^{*}$, we define their interaction as 
\begin{equation}
\label{loop_interaction}
\mathcal{V}(\omega,\tilde{\omega}) \deq
\sum_{0 \leq t < r} \sum_{0 \leq \tilde{t} < \tilde{r}} \int_0^1 \dd \tau\, v (\omega(t+\tau)-\tilde{\omega}(\tilde{t}+\tau))=\int_0^{r} \dd s \, \int_0^{\tilde{r}} \dd \tilde{s}\,
\delta([s]-[\tilde{s}])\,
 v(\omega(s)-\tilde{\omega}(\tilde{s}))\,.
\end{equation}
In \eqref{loop_interaction} and in the sequel, we write $[s]\deq s-\lfloor s \rfloor$ for the fractional part of $s$.
By \eqref{loop_interaction} and Assumption \ref{Assumption_on_v}, we have 
\begin{align}
\label{loop_interaction_bound_1}
\mathcal{V}(\omega,\tilde{\omega}) &\geq 0
\\
\label{loop_interaction_bound_2}
\mathcal{V}(\omega,\tilde{\omega}) &\leq r \tilde{r} \|v\|_{L^{\infty}}\,,
\end{align}
whenever $\omega \in \Omega^r$ and $\tilde{\omega} \in \Omega^{\tilde{r}}$.
Given $N>0$, we also define
\begin{equation}
\label{G_N}
G_N(\omega,\tilde{\omega})\deq \ee^{-\frac{1}{\hatN} \mathcal{V}(\omega,\tilde{\omega})}-1\,,
\end{equation}
where in \eqref{G_N} and throughout the sequel, we use the shorthand
\begin{equation}
\label{N_hat}
\hatN \deq \max\{N,1\}\,.
\end{equation}

Given an $n$-tuple $\b \omega=(\omega_1, \ldots, \omega_n) \in \prod_{i=1}^{n} \Omega^{r_i}$, where $r_i \in \N^{*}$ for $i=1,\ldots,n$, we define
\begin{equation}
\label{vector_of_loops_interaction}
V(\b \omega) \deq \sum_{i,j=1}^{n} \mathcal{V}(\omega_i,\omega_j)\,.
\end{equation}
Given $\b \omega=(\omega_1, \ldots, \omega_n) \in \prod_{i=1}^{n} \Omega^{r_i}, 
\tilde{\b \omega}=(\tilde{\omega}_1,\ldots,\tilde{\omega}_m) \in \prod_{j=1}^{m} \Omega^{\tilde{r}_j}$ with $r_i, \tilde{r}_j \in \N^*$ for all $i=1,\ldots, n$ and $j=1,\ldots,m$,  we define 
\begin{equation}
\label{concatenation}
\b \omega \tilde{\b \omega}  \deq (\omega_1, \ldots, \omega_n, \tilde{\omega}_1,\ldots,\tilde{\omega}_m)\,.
\end{equation}

We now write the partition function \eqref{Z^N_definition} and the reduced density matrices \eqref{Gamma_{p_1,...,p_N}} using the Ginibre representation, following \cite[Section 2]{Ginibre}. The precise result is stated as follows.
\begin{lemma}[The Ginibre representation]
\label{Ginibre_representation_Z}
The following identities hold.
\begin{itemize}
\item[(i)]
With notation as in \eqref{L_kappa}, \eqref{loop_interaction}, \eqref{G_N}, we can write \eqref{Z^N_definition} as
\begin{multline}
\label{Z^N}
\Xi^N =\sum_{k \in \N} \frac{1}{k!} \prod_{i=1}^{k} \Biggl(N \sum_{r_i \in \N^*} \frac{\ee^{-\kappa r_i}}{r_i}
\int \mathbb{W}^{r_i}(\dd \omega_i) \Biggr)\,
\\
\times
\exp \left\{-\frac{1}{2 \hatN} \sum_{i,j=1}^{k}\sum_{0 \leq s<r_i} \sum_{0 \leq t<r_j} \int_0^1 \dd \tau \,v (\omega_i(s+\tau)-\omega_j(t+\tau))
\right\}
\\
=\sum_{k \in \N} \frac{1}{k!} \sum_{\mathcal{G} \in \mathscr{G}_k} \int \prod_{i=1}^{k} N \mathbb{L}_{\kappa}(\dd \omega_i)\,\ee^{-\frac{1}{2 \hatN} \mathcal{V}(\omega_i,\omega_i)}\,\prod_{\{i,j\} \in \mathcal{G}} G_N(\omega_i,\omega_j)\,,
\end{multline}
where $\mathscr{G}_k$ denotes the set of all labelled graphs on $\{1,\ldots,k\}$. 
\item[(ii)] Given $p_1, \ldots, p_N \in \N$ and $\mathbf{x}^{a}, \mathbf{y}^{a} \in \Lambda^{p_a}$ for $a=1\,\ldots,N$, the operator kernel of $\Gamma^{N}_{p_1,\ldots,p_N}$ given by \eqref{Gamma_{p_1,...,p_N}} can be written as 
\begin{equation}
\label{Gamma_kernel}
(\Gamma^N_{p_1,\ldots,p_N})_{\mathbf{x}^1,\ldots,\mathbf{x}^N;\mathbf{y}^1,\ldots,\mathbf{y}^N}
=\sum_{\mathbf{r} \in (\N^{*})^p} \sum_{\pi \in S_{p_1} \times \cdots \times S_{p_N}} \int \ee^{-\kappa |\mathbf{r}|}\,\mathbb{W}^{\mathbf{r}}_{\pi \mathbf{y},\mathbf{x}}(\dd \b \omega)\, \frac{\Xi^N(\b \omega)}{\Xi^N}\,,
\end{equation}
where for $\b \omega=(\omega_1,\ldots,\omega_p) \in \prod_{i=1}^{p} \Omega^{r_i}$ with $r_i \in \N^*$ for $i=1,\ldots,p$, we let
\begin{multline}
\label{Z^N(omega)}
\Xi^N(\b \omega)\deq\sum_{k \in \N} \frac{1}{k!}\,\sum_{\b \ell \in (\N^{*})^{k}} \prod_{i=1}^{k} \Biggl(N \,\sum_{\ell_i \in \N^*} \frac{\ee^{-\kappa \ell_i}}{\ell_i}\,\int \mathbb{W}^{\ell_i} (\dd \tilde{\omega}_i)\Biggr)\,\exp\left\{-\frac{1}{2 \hatN}\,V(\b \omega\tilde{\b \omega})\right\}
\\
=\sum_{k \in \N} \frac{1}{k!}\, \prod_{i=1}^{k} N \mathbb{L}_{\kappa}(\dd \tilde{\omega}_i)\,\exp\left\{-\frac{1}{2 \hatN}\,V(\b \omega\tilde{\b \omega})\right\}\,.
\end{multline}
In \eqref{Gamma_kernel}, we recall the convention \eqref{permutation_x}. In \eqref{Z^N(omega)}, we recall \eqref{vector_of_loops_interaction}--\eqref{concatenation}.
\end{itemize}
\end{lemma}
For a self-contained summary of the result of Lemma \ref{Ginibre_representation_Z}, when $N=1$, we refer the reader to \cite[Proposition 2.3]{FKSS_2023}.
One can obtain the claim for general $N$ using a functional integral approach, as is explained in \cite{FKSS_2020_2}; see in particular \cite[(30), (32)--(33), (37)--(38)]{FKSS_2020_2}. We omit the proof and refer the reader to \cite{FKSS_2020_2, FKSS_2023} for the full details.

Throughout the sequel, we extend \eqref{Z^N} and \eqref{Z^N(omega)} to all values of $N>0$. Namely, for $N>0$,  we let 
\begin{equation}
\label{Z^N_new}
\Xi^N  \deq 
\sum_{k \in \N} \frac{1}{k!} \sum_{\mathcal{G} \in \mathscr{G}_k} \int \prod_{i=1}^{k} N \mathbb{L}_{\kappa}(\dd \omega_i)\,\ee^{-\frac{1}{2 \hatN } \mathcal{V}(\omega_i,\omega_i)}\,\prod_{\{i,j\} \in \mathcal{G}} \left[\ee^{-\frac{1}{\hatN} \mathcal{V}(\omega_i,\omega_j)}-1\right]
\end{equation}
and
\begin{equation}
\label{Z^N(omega)_new}
\Xi^N(\b \omega)\deq \sum_{k \in \N} \frac{1}{k!}\, \prod_{i=1}^{k} N \mathbb{L}_{\kappa}(\dd \tilde{\omega}_i)\,\exp\left\{-\frac{1}{2\hatN}\,V(\b \omega\tilde{\b \omega})\right\}\,.
\end{equation}

Suppose that $N \in \N^*$ and $(p_1,\ldots,p_N) \neq \mathbf{0}$. 
By symmetry, we may assume that there exists $1 \leq \K \leq N$ such that 
$p_a \in \N^*$ for all $1 \leq a \leq \K$ and $p_a=0$ for all $\K+1 \leq a \leq N$.
In particular, we interpret \eqref{Gamma_kernel} as
\begin{equation}
\label{Gamma_kernel_rewritten}
(\Gamma^N_{p_1,\ldots,p_{\K}})_{\mathbf{x}^1,\ldots,\mathbf{x}^{\K};\mathbf{y}^1,\ldots,\mathbf{y}^{\K}}
=\sum_{\mathbf{r} \in (\N^{*})^p} \sum_{\pi \in S_{p_1} \times \cdots \times S_{p_{\K}}} \int \ee^{-\kappa |\mathbf{r}|}\,\mathbb{W}^{\mathbf{r}}_{\pi \mathbf{y},\mathbf{x}}(\dd \b \omega)\, \frac{\Xi^N(\b \omega)}{\Xi^N}\,.
\end{equation}
Let us note that \eqref{Gamma_kernel_rewritten} now is well defined for general $N>0$ and $\K \in \N^*$ if we recall \eqref{Z^N(omega)_new} and \eqref{N_hat}.
Throughout the paper, with the above notation, we use the definition
\begin{equation}
\label{p=p_1+...+p_M}
p \deq p_1+\cdots+p_{\K}\,.
\end{equation}

\subsection{Statement of the main results}
We now state the main results of the paper. 
Our first result concerns the limiting behaviour of the (rescaled) free energy 
\begin{equation}
\label{rescaled_free_energy}
\frac{\log \Xi^N}{N}
\end{equation}
as $N \rightarrow \infty$ and of the partition function \eqref{Z^N_new} as $N \rightarrow 0$. 
In particular, as $N \rightarrow \infty$, we obtain in the limit the free energy of a one-species ideal Bose gas with a suitably renormalized chemical potential 
\begin{equation}
\label{renormalization_of_chemical_potential}
\kappa_{\mathrm{ren}} \deq \kappa-f_{\kappa}\,,
\end{equation}
for $f_{\kappa} < 0$ satisfying the fixed-point equation \eqref{self_consistent_equation} below. The analysis as $N \rightarrow 0$ for the partition function \eqref{Z^N_new} is simpler and follows directly from the Ginibre representation in Proposition \ref{Ginibre_representation_Z}.
\begin{theorem}[The $N \rightarrow \infty$ and $N \rightarrow 0$ limits of the free energy]
\label{Theorem_1}
The partition function \eqref{Z^N_new} satisfies the following claims.
\begin{itemize}
\item[(i)] 
Assume that
\begin{equation}
\label{smallness_condition_1}
\|v\|_{L^{\infty}} \leq c \kappa^2 
\end{equation}
for $c>0$ sufficiently small. 
We have
\begin{equation}
\label{Theorem_1_i_B}
\frac{\log \Xi^N}{N}=\log \widetilde{\Xi}+\mathcal{O}_{d,v,\kappa} \left(\frac{1}{N}\right) \text{ as $N \rightarrow \infty$}\,,
\end{equation}
where $\widetilde{\Xi} \equiv \widetilde{\Xi}(\kappa)$ is given by 
\begin{equation}
\label{Z_tilde}
\widetilde{\Xi} \deq \sum_{n \in \N} \mathrm{Tr} \,\left(\ee^{-\kappa_{\mathrm{ren}} n}\,\ee^{-H_{n}^{(0)}} P_{n}^{+}\right)\,,
\end{equation}
for
\begin{equation}
\label{H_n^{(0)}}
H_{n}^{(0)} \deq -\frac{1}{2}\,\sum_{i=1}^{n} \Delta_i\,.
\end{equation}
In other words, \eqref{Z_tilde} is the grand canonical partition function of the one-species ideal Bose gas with renormalized chemical potential $\kappa_{\mathrm{ren}} = \kappa-f_{\kappa}$.
\item[(ii)] We have
\begin{equation}
\label{Theorem_1.5_ii}
\Xi^N=1 + \mathcal{O}_{d,\kappa}(N) \text{ as $N \rightarrow 0$}\,.
\end{equation}
\end{itemize}
\end{theorem}

Our second result concerns the behaviour of the reduced density matrices \eqref{Gamma_kernel_rewritten} for fixed $M$ as $N \rightarrow \infty$ and $N \rightarrow 0$.
\begin{theorem}[The $N \rightarrow \infty$ and $N \rightarrow 0$ limits of the reduced density matrices]
\label{Theorem_2}
The reduced density matrices \eqref{Gamma_kernel_rewritten} satisfy the following claims.
\begin{itemize}
\item[(i)] 
Let $\K \in \N^*$ and $p_1,\ldots,p_{\K} \in \N^*$. 
Let $\mathbf{x}^i, \mathbf{y}^i \in \Lambda^{p_i}$ for $i=1,\ldots,\K$. Then, provided that \eqref{smallness_condition_1} holds with $c>0$ sufficiently small, we have 
\begin{equation}
\label{Theorem_2_i_claim}
(\Gamma^N_{p_1,\ldots,p_{\K}})_{\mathbf{x}^1,\ldots,\mathbf{x}^{\K};\,\mathbf{y}^1,\ldots,\mathbf{y}^{\K}}
=\prod_{i=1}^{\K} (\widetilde{\Gamma}_{p_i})_{\mathbf{x}^i;\,\mathbf{y}^i}
+\mathcal{O}_{p,d,v,\kappa,\K}\left(\frac{1}{N}\right) \text{ as $N \rightarrow \infty$}\,,
\end{equation}
pointwise uniformly in $\mathbf{x},\mathbf{y} \in \Lambda^{p}$.
In \eqref{Theorem_2_i_claim},
\begin{equation*}
\label{Gamma_{p_1,...,p_N}_2}
\widetilde{\Gamma}_{q}\deq\sum_{n \in \N} 
\frac{(q+n)!}{n!}\,\mathrm{Tr}_{q+1,\ldots,q+n}\, \widetilde{\rho}_{q+n}
\end{equation*}
for
\begin{equation}
\label{rho_{n_1,...,n_N}}
\widetilde{\rho}_{n}\deq \frac{1}{\widetilde{\Xi}}\,\ee^{-\kappa_{\mathrm{ren}} n}\,\ee^{-H_{n}^{(0)}}\,P^{+}_{n}\,,
\end{equation}
where $f_{\kappa}$ is given as in Proposition \ref{Proposition_2}, and where we recall \eqref{renormalization_of_chemical_potential}, \eqref{Z_tilde}--\eqref{H_n^{(0)}}. Furthermore, we recall \eqref{p=p_1+...+p_M}.

In other words, $\widetilde{\Gamma}_q$ is the $q$-particle reduced-density matrix  \eqref{Gamma_{p_1,...,p_N}} of the one-species ideal Bose gas with renormalized chemical potential.

\item[(ii)] Let $p \in \N^*$.  For $N>0$ small enough depending on $d, \kappa,p$,
\begin{equation}
\label{Gamma_ii_convergence_rate}
(\Gamma_p^N)_{\mathbf{x};\mathbf{y}} = (\widehat{\Gamma}_p)_{\mathbf{x};\mathbf{y}}+\mathcal{O}_{d,\kappa,p}(N) \text{ as $N \rightarrow 0$}\,,
\end{equation}
pointwise uniformly in $\mathbf{x},\mathbf{y} \in \Lambda^{p}$.
Recalling \eqref{loop_interaction} and denoting by $\mathscr{P}_p$ the set of all partitions of $\{1,\ldots,p\}$, the quantity $(\widehat{\Gamma}_p)_{\mathbf{x};\mathbf{y}}$ in \eqref{Gamma_ii_convergence_rate} is given by
\begin{multline}
\label{widetilde_Gamma}
(\widehat{\Gamma}_p)_{\mathbf{x};\mathbf{y}} \deq 
\sum_{\pi \in S_p} \sum_{\xi \in \mathscr{P}_p}
\int \prod_{i=1}^{p} \left[ \sum_{r_i=1}^{\infty} \ee^{-\kappa r_i} \,\mathbb{W}^{r_i}_{y_{\pi(i)},x_i}(\dd \omega_i) \, \ee^{-\frac{1}{2} \mathcal{V}(\omega_i,\omega_i)}\right] \, \prod_{\xi \in \Pi} F\left((\omega_j)_{j \in \xi}\right)
 \,.
\end{multline}
In \eqref{widetilde_Gamma}, for $q \in \N^*$, we define
\begin{equation}
\label{F_definition}
F(\omega_1,\ldots,\omega_q) \deq 
\begin{cases}
1 \text{ if $q=1$ }\\
\sum_{\mathcal{G} \in \mathscr{C}_q} \prod_{\{i,j\} \in \mathcal{G}} \,[\ee^{-\mathcal{V}(\omega_i,\omega_j)}-1] \text{ if $q \geq 2$}\,,
\end{cases}
\end{equation}
where in \eqref{F_definition}, $\mathscr{C}_q$ denotes the set of all labelled connected graphs on $\{1,\ldots,q\}$.
\end{itemize}
\end{theorem}

We add a few remarks on Theorems \ref{Theorem_1} and \ref{Theorem_2}.

\begin{remark}[The sign of $f_{\kappa}$ in Theorem \ref{Theorem_1}]
\label{f_kappa_sign}
By Assumption \ref{Assumption_on_v}, the two-body interaction potential $v$ is nonnegative, i.e.\ repulsive. As a result, one would expect the limiting free gas whose grand canonical partition function is given by \eqref{Z_tilde} to be further away from condensation. This means that the renormalized chemical potential \eqref{renormalization_of_chemical_potential} should be greater than or equal to $\kappa$, i.e.\ that $f_{\kappa} <0$. This is shown in Proposition \ref{Proposition_2} below; in particular, we refer the reader to \eqref{self_consistent_equation}.
\end{remark}

\begin{remark}[Comments on the assumption \eqref{smallness_condition_1}]
\label{Assumption_3.1_remark}
In Theorems \ref{Theorem_1} and \ref{Theorem_2} we only assume that \eqref{smallness_condition_1}, with $c>0$ sufficiently small, holds in the $N \rightarrow \infty$ regime. The assumption \eqref{smallness_condition_1} is purely technical and it is used to justify the $\frac{1}{N}$ expansion given by Proposition \ref{Proposition_1} for the free energy, and related claims for the reduced density matrices. All of the quantities we are analyzing can be defined, provided that $v$ just satisfies Assumption \ref{Assumption_on_v}. 
We refer the reader to Remarks \ref{smallness_assumption_on_v}, \ref{smallness_assumption_on_v_2}, and \ref{Assumption_3.1_remark_2} below for more detailed explanations. 
\end{remark}

\begin{remark}[Connection of Theorem \ref{Theorem_2} (ii) to a regularized version of the Edwards model of the weakly self-avoiding random walk \cite{Edwards,Westwater,Westwater_2}]
\label{weakly_self_avoiding_random_walk}
Let us note that, when $p=1$ and $x,y \in \Lambda$, the quantity 
\begin{equation}
\label{widetilde_Gamma_*}
(\widehat{\Gamma}_1)_{x;y}= \int \sum_{r=1}^{\infty} \ee^{-\kappa r} \,\mathbb{W}^{r}_{y,x}(\dd \omega)\, \ee^{-\frac{1}{2} \mathcal{V}(\omega,\omega)}
\end{equation}
given by
\eqref{widetilde_Gamma}--\eqref{F_definition} in Theorem \ref{Theorem_2} (ii) corresponds to the Green function of a suitable regularization of the Edwards model of the self-avoiding random walk. The original Edwards model of the self-avoiding random walk was introduced in \cite{Edwards} and further studied in \cite{Westwater,Westwater_2}.

Let us explain this setup in more detail. First, we rewrite \eqref{widetilde_Gamma}. Given $s,t \in \N^*$, we define 
\begin{equation}
\label{V_{s,t}}
\mathcal{V}_{s,t}(\omega,\omega) \deq \int_0^1 \dd \tau\, v(\omega(s+\tau-1)-\omega(t+\tau-1))\,.
\end{equation}
We view \eqref{V_{s,t}} as the interaction of the segments $\omega|_{[s-1,s]}$ and $\omega|_{[t-1,t]}$.
In particular, recalling \eqref{loop_interaction} and using \eqref{V_{s,t}}, we can rewrite for $\omega \in \Omega^r, r \in \N^*$ the self-interaction as
\begin{equation}
\label{self-interaction_rewritten}
\mathcal{V}(\omega,\omega)=\sum_{s=1}^{r} \sum_{t=1}^{r} \mathcal{V}_{s,t}(\omega,\omega)\,.
\end{equation}
Using \eqref{self-interaction_rewritten}, we can rewrite \eqref{widetilde_Gamma_*} as 
\begin{multline}
\label{widetilde_Gamma_rewritten}
(\widehat{\Gamma}_1)_{x;y}=\sum_{r=1}^{\infty} \int \ee^{-\kappa r}\, \mathbb{W}^{r}_{y,x}(\dd \omega)\,\ee^{-\frac{1}{2} \sum_{s,t=1}^{r} \mathcal{V}_{s,t}(\omega,\omega)}
\\
=\sum_{r=1}^{\infty} \int \ee^{-r\left(\kappa +\frac{1}{2} v(0)\right)}\, \mathbb{W}^{r}_{y,x}(\dd \omega)\, \prod_{1 \leq i < j \leq r} \left[\ee^{-\mathcal{V}_{i,j} (\omega,\omega)}-1\right]\,. 
\end{multline}
In \eqref{widetilde_Gamma_rewritten}, the factor $\ee^{-\mathcal{V}_{i,j} (\omega,\omega)}-1$ for $i \neq j$ equals $\ee^{-v(0)}-1$ if the segments $\omega|_{[i-1,i]}$ and $\omega|_{[j-1,j]}$ coincide. This factor vanishes if $v(0)=0$. More generally, we have $|\ee^{-v(0)}-1|<1$, hence the scenario of two distinct segments coinciding is penalized. We refer the reader to Figures \ref{Feynman_rule_3} and \ref{N_tends_to_0} below for an illustration of the setup.
\end{remark}

\begin{remark}[Dependence of rate on $v$]
The implicit constant in the convergence rates \eqref{Theorem_1.5_ii} and \eqref{Gamma_ii_convergence_rate} in the limit $N \to 0$ does not depend on $v$. This is in contrast with the convergence rates \eqref{Theorem_1_i_B} and \eqref{Theorem_2_i_claim} in the limit $N \to \infty$. 
\end{remark}

\subsection{Main ideas of the proof}
\label{Main_ideas_of_the_proof}
The starting point of our analysis is the Ginibre representation given in Lemma \ref{Ginibre_representation_Z} above.  In practice, we write the Ginibre representation by using the linked cluster theorem. In particular, we write the free energy as
\begin{equation}
\label{log_Z^N_introduction}
\log \Xi^N= \sum_{n=1}^{\infty} \frac{1}{n!} \sum_{\mathcal{G} \in \mathscr{C}_n} \int \prod_{i=1}^{n}
N \mathbb{L}_{\kappa}(\dd \omega_i)\,\ee^{-\frac{1}{2 \hatN} \mathcal{V}(\omega_i,\omega_i)}\,\prod_{\{i,j\} \in \mathcal{G}} G_N(\omega_i,\omega_j)\,,
\end{equation}
where $\mathscr{C}_n$ denotes the set of all connected graphs on $\{1,\ldots,n\}$; see \eqref{log_Z^N} below for details.
When studying reduced density matrices, we consider \eqref{Gamma_kernel_rewritten}  with $M=1$ and fix $p_1=1$ for the purposes of the discussion. For $x, y \in \Lambda$, we write the reduced density matrix $(\Gamma^N_1)_{x;y}$ as 
\begin{equation}
\label{reduced_density_matrix_introduction}
(\Gamma^N_1)_{x;y}=\sum_{n=1}^{\infty} \int \ee^{-\kappa r}\, \mathbb{W}^{r}_{y,x}(\dd \omega) \,\ee^{-\frac{1}{2 \hatN} \mathcal{V}(\omega,\omega)}\sum_{n=1}^{\infty} \sum_{\mathcal{G} \in \mathscr{C}_n} \int \prod_{i=1}^{n} N \mathbb{L}_{\kappa}(\dd \omega_i)\,\ee^{-\frac{1}{2\hatN} \mathcal{V}(\omega_i,\omega_i)} \,
\prod_{\{i,j\} \in \mathcal{G}} G_N(\omega_i,\omega_j)\,.
\end{equation}
See \eqref{Gamma_kernel_rewritten_3} (as well as \eqref{mu^N_2} and \eqref{Xi_hat_definition}) below for details and a more general identity.
We analyze \eqref{log_Z^N_introduction} and \eqref{reduced_density_matrix_introduction} graphically. The precise Feynman rules are outlined in Section \ref{Feynman_rules} below.
A key observation in our analysis is that each particle loop $N \mathbb{L}_{\kappa}(\dd \omega_i)$ gives a contribution of order $N$ and that each interaction line $-\frac{1}{\hatN} \mathcal{V}(\omega_i,\omega_j)$ (which in turn comes from $G_N(\omega_i,\omega_j)$) gives a contribution of order $1/\hatN$. 
The goal is to determine for which diagrams the factors of $N$ and $1/\hatN$ balance out and give us a nontrivial contribution in the limit. 

When analyzing \eqref{rescaled_free_energy} in the $N \rightarrow \infty$ regime, we write it as a systematic expansion in terms of powers of $\frac{1}{N}$. This is done by suitably expanding the Green function \eqref{G_N} and counting the powers of $N$ and $\frac{1}{N}$ in Proposition \ref{Proposition_1}. In the expansion, we can explicitly read off the leading term, which corresponds to tree diagrams. Diagrams which have more edges (i.e.\ loops) contribute lower order terms in powers of $\frac{1}{N}$. 
A key step consists in observing that the contribution from the tree diagrams in Proposition \ref{Proposition_1} corresponds to the free energy of an ideal Bose gas with renormalized chemical potential. The renormalization of the chemical potential is obtained by graphical means and is explained in Proposition \ref{Proposition_2}. Theorem \ref{Theorem_1} then follows by combining Propositions \ref{Proposition_1} and \ref{Proposition_2}.

When analyzing the reduced density matrices \eqref{Gamma_kernel_rewritten}, the Ginibre representation from Lemma \ref{Ginibre_representation_Z} involves open paths. In the $N \rightarrow \infty$ regime, we estimate the relevant quantities using the integration algorithm set up in \cite[Section 5]{FKSS_2023}; see  \eqref{mu^N_1}--\eqref{mu^N_3} and \eqref{(i)}--\eqref{(iii)} below. 
In the $N \rightarrow 0$ regime, the analysis is quite different from that of the partition function in Theorem \ref{Theorem_1} (in which case the result immediately follows from Lemma \ref{Ginibre_representation_Z}). The new phenomenon is that only diagrams with exactly one open path (and associated self-interactons) contribute to the limit as $N \rightarrow 0$. This observation allows us to obtain the Green function for the weakly self-avoiding random walk, as explained in Remark \ref{weakly_self_avoiding_random_walk}.

\subsubsection{The Feynman rules}
\label{Feynman_rules}

We now introduce the Feynman rules used in our graphical proofs that serve to implement the methods outlined in Section \ref{Main_ideas_of_the_proof}. We first analyze  \eqref{log_Z^N_introduction} as $N \rightarrow \infty$ by expanding the factors of \eqref{G_N} as
\begin{equation}
\label{expansion_of_G_N}
G_N(\omega_i,\omega_j)=\sum_{k=1}^{\infty} \frac{1}{k!} \left[-\frac{1}{\hatN}\, \mathcal{V}(\omega_i,\omega_j)\right]^k\,.
\end{equation}
We represent each particle loop $\omega_i \in \Omega^r$ as a circle of length $r$.
Moreover (ignoring the signs), each factor $-\frac{1}{\hatN}\mathcal{V}(\omega_i,\omega_j)$, which corresponds to an interaction of $\omega_i$ and $\omega_j$ 
is represented by a wiggly line; see Figure \ref{Feynman_rules}.


\begin{figure}[htbp]
  \centering
  \begin{tikzpicture}[
    wave/.style={line width=0.5pt, decorate,
      decoration={snake, amplitude=0.7mm, segment length=2.2mm,
        pre length=0mm, post length=0mm}},
  ]
  
    \begin{scope}[shift={(0.52,0)}]
      \draw[line width=0.7pt] (0,0) circle (0.34);
      \foreach \a in {90,162,234,306,18}{%
        \filldraw[fill=white,draw=black,line width=0.4pt] (\a:0.34) circle (1.5pt);}
    \end{scope}
    \node[anchor=west] at (1.35,0)
      {$\longleftrightarrow\ N \mathbb{L}_{\kappa} (\dd \omega_i) \propto N\,, \qquad \text{\emph{a loop $\omega_i \in \Omega^r$ $(r=5)$ of $N$ particles.}}$};
    \draw[wave] (0,-1.55) -- (1.05,-1.55);
    \fill (0,-1.55) circle (1.5pt);
    \fill (1.05,-1.55) circle (1.5pt);
    \node[anchor=west] at (1.35,-1.55)
      {$\longleftrightarrow\ -\frac{1}{\hatN}\mathcal{V}(\omega_i,\omega_j) \propto \dfrac{1}{\hat N}\,,\qquad \hat N:=\max(N,1)\,.$};
  \end{tikzpicture}
  \caption{The circles denote the particle loops. They carry a factor of $N$ coming from $\mathbb{L}_{\kappa}(\dd \omega_i)$.
  The wiggly lines on the bottom line represent the interaction $-\frac{1}{\hatN} \mathcal{V}(\omega_i,\omega_j)$ between the particle loops $\omega_i,\omega_j$. The black endpoints of the wiggly lines are used to denote insertion points of the interactions on the particle loops.}
\label{Feynman_rules}
\end{figure}

When analyzing the quantity \eqref{rescaled_free_energy} as $N \rightarrow \infty$, we see from \eqref{log_Z^N_introduction} and Figure \ref{Feynman_rules} that the terms that contribute to the limit correspond to trees. Here, we are ignoring the self-interactions (which tend to $1$ as $N \rightarrow \infty$). This is explained in Proposition \ref{Proposition_1} below. The connection of this limiting regime with the ideal Bose gas with renormalized chemical potential is explained in turn in Proposition \ref{Proposition_2}. This also has a graphical interpretation which we explain in detail in Remark \ref{Proposition_2_graph_remark} below.

\begin{figure}[htbp]
  \centering
\scalebox{0.75}{%
\begin{tikzpicture}[
  loopc/.style={line width=1.3pt, line cap=round},
  loopo/.style={line width=0.7pt},
  wave/.style={line width=0.5pt, decorate,
    decoration={snake, amplitude=0.7mm, segment length=2.2mm,
      pre length=0mm, post length=0mm}},
]
\draw[loopc] plot[smooth, tension=0.55] coordinates {(0.000,0.048) (0.171,0.101) (0.361,0.153) (0.551,0.193) (0.708,0.213) (0.741,0.215) (0.931,0.217) (1.121,0.198) (1.311,0.160) (1.415,0.133) (1.501,0.109) (1.691,0.051) (1.881,-0.008) (2.071,-0.061) (2.261,-0.100) (2.451,-0.121) (2.641,-0.121) (2.831,-0.101) (3.021,-0.063) (3.211,-0.011) (3.401,0.048) (3.541,0.091) (3.591,0.106) (3.781,0.158) (3.971,0.196) (4.161,0.216) (4.251,0.218) (4.351,0.216) (4.541,0.195) (4.731,0.156) (4.921,0.103) (5.111,0.044) (5.301,-0.014) (5.491,-0.065) (5.671,-0.101) (5.681,-0.103) (5.871,-0.122) (6.061,-0.120) (6.251,-0.098) (6.379,-0.073) (6.441,-0.058) (6.631,-0.006) (6.821,0.054) (7.011,0.112) (7.087,0.133) (7.201,0.162) (7.391,0.199) (7.581,0.217) (7.771,0.214) (7.961,0.191) (8.151,0.151) (8.341,0.098) (8.502,0.048)};
\draw[wave] (0.708,0.213) -- (0.880,0.890);
\fill (0.708,0.213) circle (1.7pt);
\fill (0.880,0.890) circle (1.7pt);
\draw[wave] (3.541,0.091) -- (3.922,-0.367);
\fill (3.541,0.091) circle (1.7pt);
\fill (3.922,-0.367) circle (1.7pt);
\draw[wave] (6.379,-0.073) -- (6.793,-0.977);
\fill (6.379,-0.073) circle (1.7pt);
\fill (6.793,-0.977) circle (1.7pt);
\draw[wave] (0.777,1.806) -- (0.691,2.427);
\fill (0.777,1.806) circle (1.7pt);
\fill (0.691,2.427) circle (1.7pt);
\draw[wave] (0.061,3.100) -- (-0.564,3.075);
\fill (0.061,3.100) circle (1.7pt);
\fill (-0.564,3.075) circle (1.7pt);
\draw[wave] (0.958,3.309) -- (1.452,3.513);
\fill (0.958,3.309) circle (1.7pt);
\fill (1.452,3.513) circle (1.7pt);
\draw[wave] (1.621,1.437) -- (2.171,1.880);
\fill (1.621,1.437) circle (1.7pt);
\fill (2.171,1.880) circle (1.7pt);
\draw[wave] (2.722,2.618) -- (3.100,3.033);
\fill (2.722,2.618) circle (1.7pt);
\fill (3.100,3.033) circle (1.7pt);
\draw[wave] (3.087,1.772) -- (3.875,1.716);
\fill (3.087,1.772) circle (1.7pt);
\fill (3.875,1.716) circle (1.7pt);
\draw[wave] (4.566,2.015) -- (4.717,2.272);
\fill (4.566,2.015) circle (1.7pt);
\fill (4.717,2.272) circle (1.7pt);
\draw[wave] (4.015,-1.113) -- (3.673,-1.879);
\fill (4.015,-1.113) circle (1.7pt);
\fill (3.673,-1.879) circle (1.7pt);
\draw[wave] (2.762,-2.022) -- (2.080,-2.260);
\fill (2.762,-2.022) circle (1.7pt);
\fill (2.080,-2.260) circle (1.7pt);
\draw[wave] (3.156,-2.736) -- (3.003,-3.248);
\fill (3.156,-2.736) circle (1.7pt);
\fill (3.003,-3.248) circle (1.7pt);
\draw[wave] (3.516,-2.679) -- (3.850,-3.340);
\fill (3.516,-2.679) circle (1.7pt);
\fill (3.850,-3.340) circle (1.7pt);
\draw[wave] (4.764,-3.867) -- (5.281,-3.963);
\fill (4.764,-3.867) circle (1.7pt);
\fill (5.281,-3.963) circle (1.7pt);
\draw[wave] (6.736,-1.897) -- (6.602,-2.199);
\fill (6.736,-1.897) circle (1.7pt);
\fill (6.602,-2.199) circle (1.7pt);
\draw[wave] (7.561,-1.486) -- (8.521,-1.347);
\fill (7.561,-1.486) circle (1.7pt);
\fill (8.521,-1.347) circle (1.7pt);
\draw[wave] (9.441,-1.294) -- (9.909,-1.124);
\fill (9.441,-1.294) circle (1.7pt);
\fill (9.909,-1.124) circle (1.7pt);
\draw[wave] (9.027,-2.118) -- (8.728,-2.349);
\fill (9.027,-2.118) circle (1.7pt);
\fill (8.728,-2.349) circle (1.7pt);
\draw[loopo] (-1.093,3.135) circle (0.532);
\draw[loopo] (0.570,2.945) circle (0.532);
\draw[loopo] (1.900,3.800) circle (0.532);
\draw[loopo] (1.093,1.377) circle (0.532);
\draw[loopo] (2.660,2.090) circle (0.532);
\draw[loopo] (3.325,3.515) circle (0.532);
\draw[loopo] (4.370,1.520) circle (0.532);
\draw[loopo] (4.940,2.755) circle (0.532);
\draw[loopo] (4.341,-0.694) circle (0.532);
\draw[loopo] (3.258,-2.213) circle (0.532);
\draw[loopo] (1.548,-2.280) circle (0.532);
\draw[loopo] (2.688,-3.676) circle (0.532);
\draw[loopo] (4.341,-3.543) circle (0.532);
\draw[loopo] (5.766,-4.180) circle (0.532);
\draw[loopo] (7.030,-1.454) circle (0.532);
\draw[loopo] (6.337,-2.660) circle (0.532);
\draw[loopo] (8.996,-1.587) circle (0.532);
\draw[loopo] (10.383,-0.883) circle (0.532);
\draw[loopo] (8.550,-2.850) circle (0.532);
\filldraw[fill=white,draw=black,line width=0.35pt] (-0.629,3.397) circle (1.7pt);
\filldraw[fill=white,draw=black,line width=0.35pt] (-1.199,3.656) circle (1.7pt);
\filldraw[fill=white,draw=black,line width=0.35pt] (-1.621,3.195) circle (1.7pt);
\filldraw[fill=white,draw=black,line width=0.35pt] (-1.313,2.651) circle (1.7pt);
\filldraw[fill=white,draw=black,line width=0.35pt] (-0.700,2.776) circle (1.7pt);
\filldraw[fill=white,draw=black,line width=0.35pt] (0.449,3.463) circle (1.7pt);
\filldraw[fill=white,draw=black,line width=0.35pt] (0.182,2.581) circle (1.7pt);
\filldraw[fill=white,draw=black,line width=0.35pt] (1.079,2.790) circle (1.7pt);
\filldraw[fill=white,draw=black,line width=0.35pt] (2.431,3.825) circle (1.7pt);
\filldraw[fill=white,draw=black,line width=0.35pt] (2.144,4.273) circle (1.7pt);
\filldraw[fill=white,draw=black,line width=0.35pt] (1.613,4.248) circle (1.7pt);
\filldraw[fill=white,draw=black,line width=0.35pt] (1.369,3.775) circle (1.7pt);
\filldraw[fill=white,draw=black,line width=0.35pt] (1.656,3.327) circle (1.7pt);
\filldraw[fill=white,draw=black,line width=0.35pt] (2.187,3.352) circle (1.7pt);
\filldraw[fill=white,draw=black,line width=0.35pt] (1.305,1.865) circle (1.7pt);
\filldraw[fill=white,draw=black,line width=0.35pt] (0.564,1.318) circle (1.7pt);
\filldraw[fill=white,draw=black,line width=0.35pt] (1.408,0.949) circle (1.7pt);
\filldraw[fill=white,draw=black,line width=0.35pt] (3.149,2.300) circle (1.7pt);
\filldraw[fill=white,draw=black,line width=0.35pt] (2.233,2.408) circle (1.7pt);
\filldraw[fill=white,draw=black,line width=0.35pt] (2.598,1.562) circle (1.7pt);
\filldraw[fill=white,draw=black,line width=0.35pt] (3.825,3.697) circle (1.7pt);
\filldraw[fill=white,draw=black,line width=0.35pt] (3.143,4.015) circle (1.7pt);
\filldraw[fill=white,draw=black,line width=0.35pt] (2.825,3.333) circle (1.7pt);
\filldraw[fill=white,draw=black,line width=0.35pt] (3.507,3.015) circle (1.7pt);
\filldraw[fill=white,draw=black,line width=0.35pt] (4.858,1.731) circle (1.7pt);
\filldraw[fill=white,draw=black,line width=0.35pt] (4.159,2.008) circle (1.7pt);
\filldraw[fill=white,draw=black,line width=0.35pt] (3.882,1.309) circle (1.7pt);
\filldraw[fill=white,draw=black,line width=0.35pt] (4.581,1.032) circle (1.7pt);
\filldraw[fill=white,draw=black,line width=0.35pt] (5.163,3.238) circle (1.7pt);
\filldraw[fill=white,draw=black,line width=0.35pt] (4.550,3.116) circle (1.7pt);
\filldraw[fill=white,draw=black,line width=0.35pt] (4.476,2.495) circle (1.7pt);
\filldraw[fill=white,draw=black,line width=0.35pt] (5.043,2.233) circle (1.7pt);
\filldraw[fill=white,draw=black,line width=0.35pt] (5.468,2.692) circle (1.7pt);
\filldraw[fill=white,draw=black,line width=0.35pt] (4.869,-0.628) circle (1.7pt);
\filldraw[fill=white,draw=black,line width=0.35pt] (4.276,-0.166) circle (1.7pt);
\filldraw[fill=white,draw=black,line width=0.35pt] (3.814,-0.759) circle (1.7pt);
\filldraw[fill=white,draw=black,line width=0.35pt] (4.407,-1.221) circle (1.7pt);
\filldraw[fill=white,draw=black,line width=0.35pt] (3.176,-1.688) circle (1.7pt);
\filldraw[fill=white,draw=black,line width=0.35pt] (2.844,-2.548) circle (1.7pt);
\filldraw[fill=white,draw=black,line width=0.35pt] (3.755,-2.405) circle (1.7pt);
\filldraw[fill=white,draw=black,line width=0.35pt] (1.999,-1.997) circle (1.7pt);
\filldraw[fill=white,draw=black,line width=0.35pt] (1.528,-1.748) circle (1.7pt);
\filldraw[fill=white,draw=black,line width=0.35pt] (1.078,-2.032) circle (1.7pt);
\filldraw[fill=white,draw=black,line width=0.35pt] (1.098,-2.563) circle (1.7pt);
\filldraw[fill=white,draw=black,line width=0.35pt] (1.569,-2.812) circle (1.7pt);
\filldraw[fill=white,draw=black,line width=0.35pt] (2.019,-2.528) circle (1.7pt);
\filldraw[fill=white,draw=black,line width=0.35pt] (3.176,-3.463) circle (1.7pt);
\filldraw[fill=white,draw=black,line width=0.35pt] (2.475,-3.189) circle (1.7pt);
\filldraw[fill=white,draw=black,line width=0.35pt] (2.201,-3.890) circle (1.7pt);
\filldraw[fill=white,draw=black,line width=0.35pt] (2.902,-4.164) circle (1.7pt);
\filldraw[fill=white,draw=black,line width=0.35pt] (4.869,-3.474) circle (1.7pt);
\filldraw[fill=white,draw=black,line width=0.35pt] (4.272,-3.016) circle (1.7pt);
\filldraw[fill=white,draw=black,line width=0.35pt] (3.814,-3.613) circle (1.7pt);
\filldraw[fill=white,draw=black,line width=0.35pt] (4.411,-4.071) circle (1.7pt);
\filldraw[fill=white,draw=black,line width=0.35pt] (6.123,-3.785) circle (1.7pt);
\filldraw[fill=white,draw=black,line width=0.35pt] (5.501,-3.719) circle (1.7pt);
\filldraw[fill=white,draw=black,line width=0.35pt] (5.246,-4.290) circle (1.7pt);
\filldraw[fill=white,draw=black,line width=0.35pt] (5.710,-4.709) circle (1.7pt);
\filldraw[fill=white,draw=black,line width=0.35pt] (6.252,-4.397) circle (1.7pt);
\filldraw[fill=white,draw=black,line width=0.35pt] (7.324,-1.010) circle (1.7pt);
\filldraw[fill=white,draw=black,line width=0.35pt] (6.499,-1.421) circle (1.7pt);
\filldraw[fill=white,draw=black,line width=0.35pt] (7.267,-1.930) circle (1.7pt);
\filldraw[fill=white,draw=black,line width=0.35pt] (6.797,-2.393) circle (1.7pt);
\filldraw[fill=white,draw=black,line width=0.35pt] (6.336,-2.128) circle (1.7pt);
\filldraw[fill=white,draw=black,line width=0.35pt] (5.875,-2.395) circle (1.7pt);
\filldraw[fill=white,draw=black,line width=0.35pt] (5.876,-2.927) circle (1.7pt);
\filldraw[fill=white,draw=black,line width=0.35pt] (6.337,-3.192) circle (1.7pt);
\filldraw[fill=white,draw=black,line width=0.35pt] (6.798,-2.925) circle (1.7pt);
\filldraw[fill=white,draw=black,line width=0.35pt] (8.966,-1.055) circle (1.7pt);
\filldraw[fill=white,draw=black,line width=0.35pt] (8.552,-1.879) circle (1.7pt);
\filldraw[fill=white,draw=black,line width=0.35pt] (9.472,-1.826) circle (1.7pt);
\filldraw[fill=white,draw=black,line width=0.35pt] (10.549,-0.378) circle (1.7pt);
\filldraw[fill=white,draw=black,line width=0.35pt] (9.878,-0.718) circle (1.7pt);
\filldraw[fill=white,draw=black,line width=0.35pt] (10.218,-1.389) circle (1.7pt);
\filldraw[fill=white,draw=black,line width=0.35pt] (10.889,-1.049) circle (1.7pt);
\filldraw[fill=white,draw=black,line width=0.35pt] (8.988,-2.549) circle (1.7pt);
\filldraw[fill=white,draw=black,line width=0.35pt] (8.399,-2.340) circle (1.7pt);
\filldraw[fill=white,draw=black,line width=0.35pt] (8.018,-2.836) circle (1.7pt);
\filldraw[fill=white,draw=black,line width=0.35pt] (8.372,-3.351) circle (1.7pt);
\filldraw[fill=white,draw=black,line width=0.35pt] (8.972,-3.174) circle (1.7pt);
\filldraw[fill=white,draw=black,line width=0.4pt] (1.415,0.133) circle (2.2pt);
\filldraw[fill=white,draw=black,line width=0.4pt] (2.831,-0.101) circle (2.2pt);
\filldraw[fill=white,draw=black,line width=0.4pt] (4.251,0.218) circle (2.2pt);
\filldraw[fill=white,draw=black,line width=0.4pt] (5.671,-0.101) circle (2.2pt);
\filldraw[fill=white,draw=black,line width=0.4pt] (7.087,0.133) circle (2.2pt);
\node[anchor=north east] at (-0.114,-0.190) {$x$};
\node[anchor=west] at (8.645,0.038) {$y$};
\node[anchor=south, font=\large] at (7.695,0.646) {$\boldsymbol{\omega}$};
\end{tikzpicture}%
}
  \caption{Cactus diagrams dominating in the limit $N\to\infty$. Here $\omega \in \Omega_{y,x}^r$ with $r=6$.}
  \label{fig:Ninfty}
\end{figure}
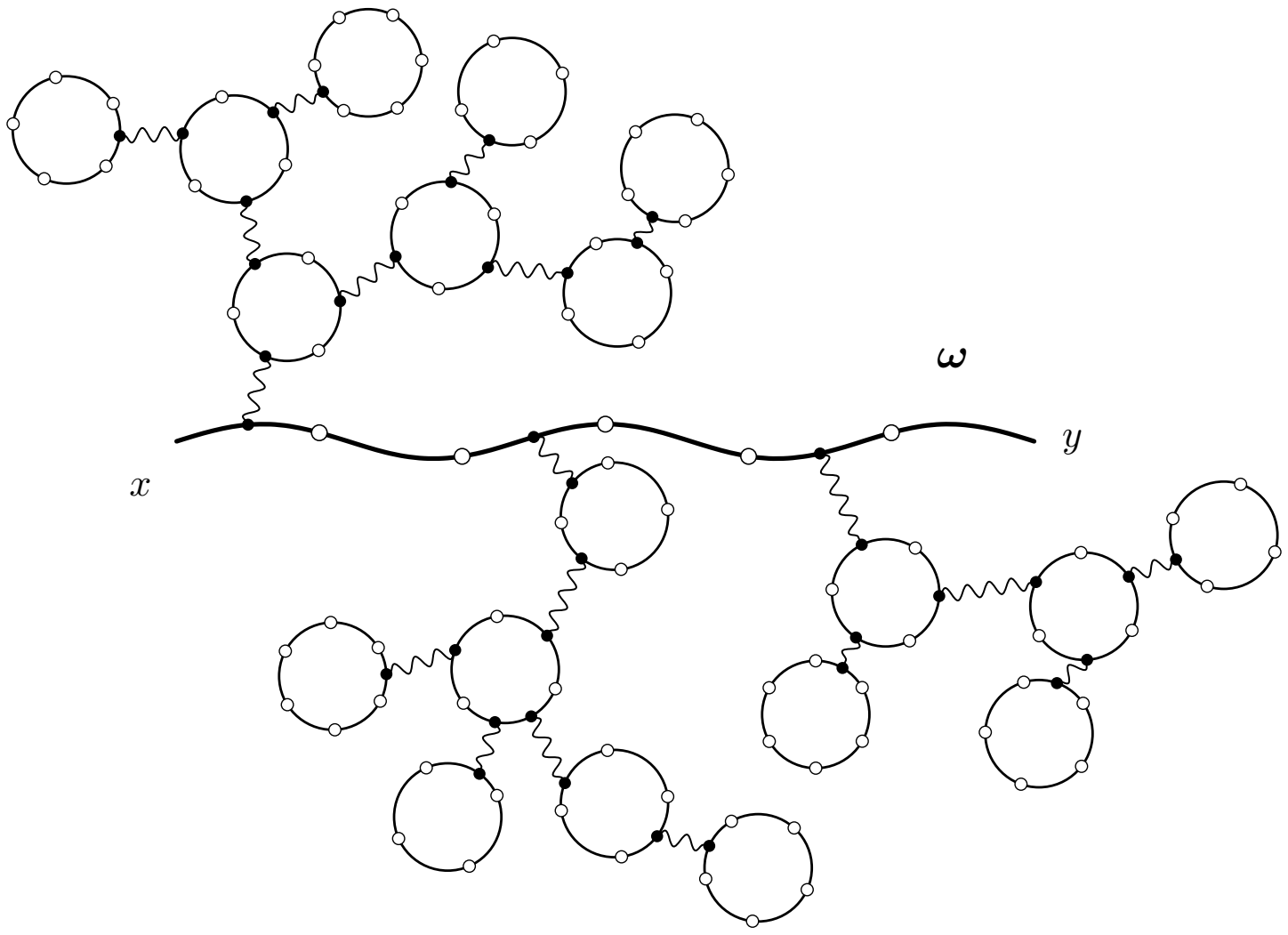

Next we analyze \eqref{reduced_density_matrix_introduction} as $N \rightarrow \infty$. Using the Feynman rules from Figure \ref{Feynman_rules}, and by counting the powers of $N$ and $\frac{1}{N}$, we see that the graphs contributing in the limit $N \rightarrow \infty$ correspond to the \emph{cactus diagrams}. In particular, we have an open path and trees of particle loops growing out it as described in Figure \ref{fig:Ninfty}.
As in the analysis of \eqref{log_Z^N_introduction}, we obtain a corresponding quantity for an ideal Bose gas with renormalized chemical potential.

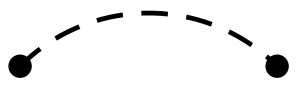
\begin{figure}[htbp]
  \centering
  \begin{tikzpicture}
    \draw[line width=0.9pt, dash pattern=on 5pt off 3.5pt] (0,0) to[bend left=45] (1.7,0);
    \fill (0,0) circle (2.2pt);
    \fill (1.7,0) circle (2.2pt);
    \node[anchor=west] at (2.15,0.18) {$\longleftrightarrow\ e^{-\mathcal{V}}- 1 \equiv e^{-\mathcal{V}_{s,t}(\omega,\omega)}-1$\,.};
  \end{tikzpicture}
  \caption{In the limit $N\to0$, the dashed curve denotes a factor $e^{-\mathcal{V}}-1 \equiv e^{-\mathcal{V}_{s,t}(\omega,\omega)}-1$. Here, we recall \eqref{V_{s,t}}. The black insertion points are on $\omega|_{[s-1,s]}$ and $\omega|_{[t-1,t]}$ respectively.}
  \label{Feynman_rule_3}
\end{figure}

Next we analyze \eqref{reduced_density_matrix_introduction} as $N \rightarrow 0$.
The key observation to note is that diagrams containing loops vanish according to Figure \ref{Feynman_rules}. In particular, the only contributions that remain in the limiting regime come from open paths connecting $x$ to $y$ together with their self-interactions.
We introduce a new Feynman rule by which the segments $\omega|_{[s-1,s]}$ and $\omega|_{[t-1,t]}$ of a path $\omega \in \Omega^r$ interact, according to \eqref{V_{s,t}} above. Here, $r,s,t \in \N^*$. See Figure \ref{Feynman_rule_3}.

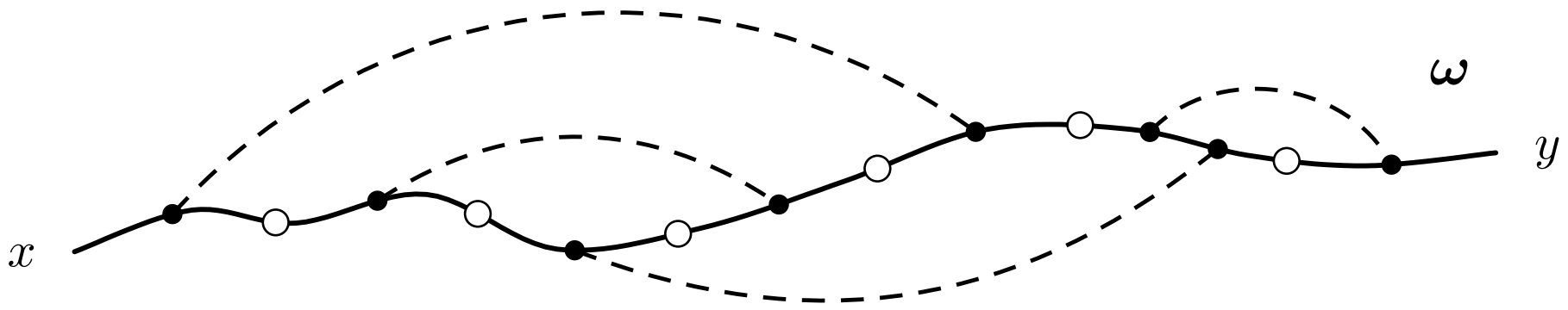
\begin{figure}[htbp]
  \centering
\scalebox{1.0}{%
\begin{tikzpicture}[
  dashline/.style={line width=0.9pt, dash pattern=on 5pt off 3.5pt},
]
\draw[line width=1.1pt, line cap=round] plot coordinates {(0.000,0.000) (0.044,0.017) (0.099,0.040) (0.164,0.067) (0.237,0.099) (0.316,0.132) (0.400,0.166) (0.487,0.200) (0.574,0.233) (0.661,0.262) (0.745,0.287) (0.826,0.307) (0.900,0.320) (0.970,0.325) (1.037,0.324) (1.102,0.317) (1.167,0.306) (1.230,0.292) (1.294,0.276) (1.358,0.260) (1.422,0.245) (1.488,0.232) (1.556,0.223) (1.627,0.218) (1.700,0.220) (1.776,0.229) (1.855,0.246) (1.936,0.267) (2.019,0.293) (2.102,0.321) (2.188,0.350) (2.273,0.378) (2.359,0.402) (2.445,0.422) (2.531,0.437) (2.616,0.443) (2.700,0.440) (2.783,0.426) (2.866,0.400) (2.948,0.366) (3.030,0.326) (3.112,0.281) (3.194,0.234) (3.276,0.186) (3.359,0.141) (3.443,0.099) (3.528,0.064) (3.613,0.037) (3.700,0.020) (3.788,0.012) (3.878,0.011) (3.968,0.015) (4.059,0.023) (4.151,0.035) (4.244,0.051) (4.337,0.070) (4.430,0.090) (4.523,0.112) (4.616,0.135) (4.708,0.158) (4.800,0.180) (4.892,0.203) (4.983,0.228) (5.075,0.255) (5.167,0.284) (5.258,0.314) (5.350,0.345) (5.442,0.377) (5.533,0.410) (5.625,0.443) (5.717,0.475) (5.808,0.508) (5.900,0.540) (5.992,0.573) (6.083,0.609) (6.175,0.647) (6.267,0.685) (6.358,0.724) (6.450,0.762) (6.542,0.800) (6.633,0.835) (6.725,0.867) (6.817,0.896) (6.908,0.921) (7.000,0.940) (7.092,0.955) (7.186,0.965) (7.280,0.973) (7.374,0.977) (7.468,0.978) (7.562,0.978) (7.656,0.974) (7.748,0.970) (7.839,0.963) (7.928,0.956) (8.015,0.948) (8.100,0.940) (8.182,0.930) (8.262,0.917) (8.339,0.901) (8.415,0.884) (8.489,0.865) (8.562,0.845) (8.635,0.825) (8.707,0.805) (8.780,0.786) (8.852,0.769) (8.926,0.753) (9.000,0.740) (9.075,0.729) (9.149,0.718) (9.223,0.707) (9.296,0.698) (9.370,0.689) (9.444,0.681) (9.518,0.674) (9.593,0.669) (9.668,0.665) (9.744,0.662) (9.821,0.660) (9.900,0.660) (9.983,0.662) (10.072,0.667) (10.166,0.675) (10.263,0.684) (10.360,0.694) (10.456,0.705) (10.549,0.716) (10.637,0.727) (10.718,0.738) (10.790,0.747) (10.851,0.755) (10.900,0.760)};
\draw[dashline] (0.751,0.289) to[bend left=42] (6.912,0.921);
\draw[dashline] (2.323,0.392) to[bend left=34] (5.402,0.363);
\draw[dashline] (3.836,0.011) to[bend right=30] (8.768,0.789);
\draw[dashline] (8.247,0.920) to[bend left=55] (10.100,0.669);
\fill (0.751,0.289) circle (2.2pt);
\fill (2.323,0.392) circle (2.2pt);
\fill (3.836,0.011) circle (2.2pt);
\fill (5.402,0.363) circle (2.2pt);
\fill (6.912,0.921) circle (2.2pt);
\fill (8.247,0.920) circle (2.2pt);
\fill (8.768,0.789) circle (2.2pt);
\fill (10.100,0.669) circle (2.2pt);
\filldraw[fill=white,draw=black,line width=0.5pt] (1.543,0.225) circle (2.8pt);
\filldraw[fill=white,draw=black,line width=0.5pt] (3.093,0.291) circle (2.8pt);
\filldraw[fill=white,draw=black,line width=0.5pt] (4.629,0.138) circle (2.8pt);
\filldraw[fill=white,draw=black,line width=0.5pt] (6.158,0.639) circle (2.8pt);
\filldraw[fill=white,draw=black,line width=0.5pt] (7.713,0.972) circle (2.8pt);
\filldraw[fill=white,draw=black,line width=0.5pt] (9.296,0.698) circle (2.8pt);
\node[anchor=east] at (-0.160,-0.030) {$x$};
\node[anchor=west] at (11.060,0.760) {$y$};
\node[anchor=south, font=\large] at (10.55,1.15) {$\boldsymbol{\omega}$};
\end{tikzpicture}%
}
  \caption{Diagrams contributing to \eqref{reduced_density_matrix_introduction}
 in the limit $N\to0$. Here $\omega \in \Omega^r_{y,x}$ with $r=7$. The dashed lines represent the interactions between unit segments of $\omega$.}
  \label{N_tends_to_0}
\end{figure}

With the Feynman rule of Figure \ref{Feynman_rule_3}, we see that the terms in the limiting regime come from diagrams as in Figure \ref{N_tends_to_0}. The self-interactions correspond to interactions of the unit segments of $\omega$ as outlined in \eqref{widetilde_Gamma_rewritten}.

\subsubsection{An alternative approach: saddle-point methods}
We do not pursue this here, but an alternative approach to studying the $N \rightarrow \infty$ limit would be to rewrite the grand canonical partition function \eqref{Z^N_definition} as an oscillatory integral with large parameter $N$. In this formulation, the asymptotics as $N \rightarrow \infty$ can be formally analyzed by using saddle-point (non stationary phase) methods. For a summary of the setup and a formal discussion of the analysis, we refer the reader to \cite[Section 3]{FKSS_2020_2} (more precisely to  \cite[(24), (26)]{FKSS_2020_2}).

\subsection{Organization of the paper}
In Section \ref{Section_3.1}, we analyze the free energy and prove Theorem \ref{Theorem_1}. 
The key ingredients are Proposition \ref{Proposition_1} on the systematic $\frac{1}{N}$ expansion and Proposition \ref{Proposition_2} on the renormalization of the chemical potential in the leading tree contribution obtained in Proposition \ref{Proposition_1}.
In Section \ref{Section_3.2}, we prove Theorem \ref{Theorem_2}. In Appendix \ref{Lemma_1_Lemma_2_proof}, we prove a modification of the Kruskal algorithm (Lemma \ref{Lemma_1}) and a graph counting bound (Lemma \ref{Lemma_2}), both of which we use in the proof of the $\frac{1}{N}$ expansion in Proposition \ref{Proposition_1}.

\section{Analysis of the $N \rightarrow \infty$ and $N \rightarrow 0$ limits}

We now analyze the $N \rightarrow \infty$ and $N \rightarrow 0$ limits of the free energy associated with the partition function \eqref{Z^N_definition} and of the reduced density matrices \eqref{Gamma_kernel_rewritten} for fixed $M$. We analyze the free energy in Section \ref{Section_3.1} and we give the details of the proof of Theorem \ref{Theorem_1}. In Section \ref{Section_3.2}, we analyze the reduced density matrices and prove Theorem \ref{Theorem_2}.

\subsection{Analysis of the free energy. Proof of Theorem \ref{Theorem_1}}
\label{Section_3.1}

Let us note that Theorem \ref{Theorem_1} (ii) follows directly from Lemma \ref{Ginibre_representation_Z} (i). Namely, we deduce \eqref{Theorem_1.5_ii} from the first equality in \eqref{Z^N}, by using the nonnegativity of $v$ (by Assumption \ref{Assumption_on_v}) as well as \eqref{heat_kernel_estimate} and \eqref{W^T_identity}, which imply that 
\begin{equation*}
\sum_{k=1}^{\infty} \frac{1}{k!} \prod_{i=1}^{k} \Biggl(N \sum_{r_i=1}^{\infty} \frac{\ee^{-\kappa r_i}}{r_i}
\int \mathbb{W}^{r_i}(\dd \omega_i) \Biggr)=\mathcal{O}_{d,\kappa}(N)\,.
\end{equation*}
We note that in order to obtain \eqref{Theorem_1.5_ii}, we do not need to assume \eqref{smallness_condition_1}.

For the remainder of the section, we analyze the regime $N \rightarrow \infty$ and suppose that \eqref{smallness_condition_1} holds. Recalling \eqref{N_hat}, we hence take $\hatN=N$. Let us now set up the proof of Theorem \ref{Theorem_1} (i). Using \eqref{Z^N} and the linked cluster theorem, we obtain the identity
\begin{equation}
\label{log_Z^N}
\log \Xi^N= \sum_{n=1}^{\infty} \frac{1}{n!} \sum_{\mathcal{G} \in \mathscr{C}_n} \int \prod_{i=1}^{n}
N \mathbb{L}_{\kappa}(\dd \omega_i)\,\ee^{-\frac{1}{2 N} \mathcal{V}(\omega_i,\omega_i)}\,\prod_{\{i,j\} \in \mathcal{G}} G_N(\omega_i,\omega_j)\,,
\end{equation}
where 
\begin{equation}
\label{C_n}
\mathscr{C}_n \deq \text{ set of all labelled connected graphs on $\{1,\ldots,n\}$. }
\end{equation}
Here, we recall \eqref{G_N}. The justification of the application of the linked cluster theorem follows \cite{Ueltschi_2004}; see \cite[Remark 5.8]{FKSS_2023} for a detailed explanation.

Using \eqref{G_N} and  \eqref{C_n}, we define for $n \in \N^*$ the \emph{Ursell function}
\begin{equation}
\label{varphi}
\varphi_N(\omega_1,\ldots,\omega_n) \deq \frac{1}{n!} \sum_{\mathcal{G} \in \mathscr{C}_n} \prod_{\{i,j\} \in \mathcal{G}} G_N(\omega_i,\omega_j)\,.
\end{equation}
By convention, the expression in \eqref{varphi} equals $1$ if $n=1$. Using \eqref{varphi}, we can hence rewrite \eqref{log_Z^N} as
\begin{equation}
\label{log_Z^N_B} 
\log \Xi^N=\sum_{n=1}^{\infty} \int \prod_{i=1}^{n} N \mathbb{L}_{\kappa}(\dd \omega_i)\, \ee^{-\frac{1}{2N} \mathcal{V}(\omega_i,\omega_i)}\, \varphi_N(\omega_1,\ldots,\omega_n)\,.
\end{equation}

We now state the two propositions which imply Theorem \ref{Theorem_1}. The first one lets us write \eqref{rescaled_free_energy} as a systematic and rigorous expansion in terms of powers of $\frac{1}{N}$. In this expansion, the leading term of order $\frac{1}{N}$ is obtained from tree diagrams. The result is precisely stated as follows.

\begin{proposition}[Reducing to tree diagrams and a systematic $1/N$ expansion]
\label{Proposition_1}
The following results hold provided that \eqref{smallness_condition_1} holds with $c>0$ sufficiently small,
\begin{itemize}
\item[(i)] We have
\begin{equation}
\label{log_Z^N_Proposition_1}
\log  \Xi^{N}= N \left[T(\kappa)+\mathcal{O}_{d,v,\kappa} \left(\frac{1}{N}\right)\right]\,,
\end{equation}
where
\begin{equation}
\label{T(kappa)}
T(\kappa)\deq\sum_{n=1}^{\infty}\frac{1}{n!} \sum_{\mathcal{T} \in \mathscr{T}_n} \int \prod_{i=1}^{n} \mathbb{L}_{\kappa} (\dd \omega_i) \prod_{\{i,j\} \in \mathcal{T}} \bigl[-\mathcal{V}(\omega_i,\omega_j) \bigr]\,.
\end{equation}
In \eqref{T(kappa)}, $\mathscr{T}_n$ denotes the set of unrooted labelled trees on $\{1,\ldots,n\}$. The series \eqref{T(kappa)} is absolutely convergent.
\item[(ii)] We can write $\frac{\log \Xi^N}{N}$ as a \textbf{systematic $\frac{1}{N}$ expansion}, i.e.\ 
there exist finite coefficients $L_q(\kappa)$ such that 
\begin{equation}
\label{1/N_expansion}
\frac{\log \Xi^N}{N} \sim \sum_{q=0}^{\infty} \frac{1}{N^q} L_q(\kappa)\,.
\end{equation}
By \eqref{1/N_expansion} we mean that, for all $Q \in \N^*$
\begin{equation}
\label{1/N_expansion_2}
\frac{\log \Xi^N}{N} = \sum_{q=0}^{Q-1} \frac{1}{N^q} L_q(\kappa)+\mathcal{O}_{d,Q,v,\kappa} \left(\frac{1}{N^Q}\right)\,.
\end{equation}
The coefficients $L_q(\kappa)$ can be explicitly computed and we have 
\begin{equation}
\label{L_0=T(kappa)}
L_0(\kappa)=T(\kappa) 
\end{equation}
for the contribution $T(\kappa)$ from the trees defined in \eqref{T(kappa)} above.
\end{itemize}
\end{proposition}
\begin{remark}
\label{L_q_construction}
The coefficients $L_q(\kappa)$  for $q \in \N$ in \eqref{1/N_expansion}--\eqref{1/N_expansion_2} can in be explicitly computed. See \eqref{L_q_explicit_formula}  below, with $\alpha(\omega_i,\omega_j)$ given in \eqref{alpha_definition}, for a closed formula. We only use the explicit formula \eqref{L_0=T(kappa)} for $q=0$ in our analysis though.
\end{remark}

In the limit $N \rightarrow \infty$, the leading order term \eqref{T(kappa)} in the expansion \eqref{1/N_expansion} can be written as the free energy of an ideal Bose gas with a renormalized chemical potential. The procedure of renormalizing the chemical potential is given by the following proposition.

\begin{proposition}[Renormalizing the chemical potential]
\label{Proposition_2}
The following claims hold.
\begin{itemize}
\item[(i)]
The quantity \eqref{T(kappa)} can be rewritten as 
\begin{equation}
\label{Big_star}
T(\kappa)=\int \mathbb{L}_{\kappa}(\dd \omega)\, \exp\left(r f_{\kappa} \right)\,,
\end{equation}
where $f_\kappa \in \R$ is a quantity that solves the fixed-point equation 
\begin{equation}
\label{self_consistent_equation}
f_{\kappa}=-\widehat{v}(0)\,\sum_{r=1}^{\infty} \psi^r(0) \,\ee^{-\kappa r}\,\ee^{rf_{\kappa}}\,.
\end{equation}
In \eqref{self_consistent_equation}, we recall \eqref{heat_kernel}.
\item[(ii)] The equation \eqref{self_consistent_equation} has a unique solution $f_{\kappa}\leq 0$.
\end{itemize}
\end{proposition}

\begin{remark}
\label{f_kappa_remark}
Let us note that we can compute $f_{\kappa}$ in Proposition \ref{Proposition_2} without any additional assumptions on $v$ and $\kappa$  (as in \eqref{smallness_condition_1} needed for Proposition \ref{Proposition_1} (i)). 
\end{remark}

We now prove Theorem \ref{Theorem_1} assuming Propositions \ref{Proposition_1} and \ref{Proposition_2}.
\begin{proof}[Proof of Theorem \ref{Theorem_1}]
The result of claim (i) follows Proposition \ref{Proposition_1} (i) and Proposition \ref{Proposition_2}. We also use the Ginibre representation in the form of Lemma \ref{Ginibre_representation_Z} (i) with $N=1$ and recall \eqref{L_kappa} and \eqref{renormalization_of_chemical_potential} to note that 
\begin{equation}
\label{Xi_tilde_identity}
\widetilde{\Xi}=\sum_{n=0}^{\infty} \frac{1}{n!} \prod_{i=1}^{n} \Biggl(\sum_{r_i=1}^{\infty} \frac{\ee^{-\kappa_{\mathrm{ren}} r_i}}{r_i}
\int \mathbb{W}^{r_i}(\dd \omega_i) \Biggr)=\exp\biggl(\int \mathbb{L}_{\kappa_{\mathrm{ren}}}(\dd \omega) \biggr)\,.
\end{equation}
Furthermore, we deduce \eqref{Theorem_1_i_B} from \eqref{1/N_expansion_2} with $Q=1$, \eqref{L_0=T(kappa)}, \eqref{Big_star}, and \eqref{Xi_tilde_identity}.
As was noted earlier, the result of claim (ii) follows directly from Lemma \ref{Ginibre_representation_Z} (i).
\end{proof}

The remainder of this section is devoted to the proof of Propositions \ref{Proposition_1} and \ref{Proposition_2} above. Let us first prove Proposition \ref{Proposition_1}. 
\begin{proof}[Proof of Proposition \ref{Proposition_1}]
Let us note that claim (i)  is the special case of claim (ii) when $Q=1$. We hence prove claim (ii) for general $Q \in \N^*$.
Let us denote by $\mathscr{L}_{n,q}$ the set of all labelled connected graphs on $\{1,\ldots,n\}$ 
with $n-1+q$ edges. In particular, we have that $\mathscr{L}_{n,0}=\mathscr{T}_n$. 
With this notation, we rewrite \eqref{log_Z^N} as
\begin{multline}
\label{log_Z^N_rewritten}
\log \Xi^N=\sum_{q=0}^{Q-1} \sum_{n=1}^{\infty} \frac{1}{n!} \sum_{\Gamma \in \mathscr{L}_{n,q}} \int \prod_{i=1}^{n}
N \mathbb{L}_{\kappa}(\dd \omega_i)\,\ee^{-\frac{1}{2 N} \mathcal{V}(\omega_i,\omega_i)}\,\prod_{\{i,j\} \in \Gamma} G_N(\omega_i,\omega_j)
\\
+\sum_{n=3}^{\infty} \frac{1}{n!} \sum_{\Gamma \in \mathcal{L}_{n,\geq Q}} \int \prod_{i=1}^{n}
N \mathbb{L}_{\kappa}(\dd \omega_i)\,\ee^{-\frac{1}{2 N} \mathcal{V}(\omega_i,\omega_i)}\,\prod_{\{i,j\} \in \Gamma} G_N(\omega_i,\omega_j)\,.
\end{multline}
In \eqref{log_Z^N_rewritten}, we write
\begin{equation}
\label{loop_graphs_ii}
\mathscr{L}_{n, \geq Q} \deq \bigcup_{r=Q}^{\infty} \mathscr{L}_{n,r}\,.
\end{equation}
For $q=0,\ldots,Q-1$, we let
\begin{equation}
\label{I_{N,q}}
I_{N,q} \equiv I_{N,q} (\kappa) \deq \sum_{n=1}^{\infty} \frac{1}{n!} \sum_{\Gamma \in \mathscr{L}_{n,q}} \int \prod_{i=1}^{n}
N \mathbb{L}_{\kappa}(\dd \omega_i)\,\ee^{-\frac{1}{2 N} \mathcal{V}(\omega_i,\omega_i)}\,\prod_{\{i,j\} \in \Gamma} G_N(\omega_i,\omega_j)\,.
\end{equation}
Moreover, we define
\begin{equation}
\label{I_{N,geq_Q}}
I_{N,\geq Q} \equiv I_{N,\geq Q}(\kappa) \deq \sum_{n=3}^{\infty} \frac{1}{n!} \sum_{\Gamma \in \mathcal{L}_{n,\geq Q}} \int \prod_{i=1}^{n}
N \mathbb{L}_{\kappa}(\dd \omega_i)\,\ee^{-\frac{1}{2 N} \mathcal{V}(\omega_i,\omega_i)}\,\prod_{\{i,j\} \in \Gamma} G_N(\omega_i,\omega_j)\,.
\end{equation}
From \eqref{log_Z^N_rewritten}--\eqref{I_{N,geq_Q}}, we have 
\begin{equation}
\label{log_Z^N_rewritten_2}
\frac{\log \Xi^N}{N}=\frac{1}{N} \sum_{q=0}^{Q-1} I_{N,q}+ \frac{1}{N} I_{N,\geq Q}\,.
\end{equation}

Let us now analyze the terms $I_{N,q}$ and $I_{N,\geq Q}$ from \eqref{I_{N,q}}--\eqref{I_{N,geq_Q}} above separately.

\paragraph{\textbf{1. Analysis of $I_{N,q}$ for $q=0,\ldots,Q-1$}}
We fix $0 \leq q \leq Q-1$ and analyze \eqref{I_{N,q}}. 
\paragraph{Step 1: Analysis of the leading contribution to $I_{N,q}$}
Let us first consider the expression
\begin{multline}
\label{I_{N,q}_hat}
\hat{I}_{N,q} \equiv \hat{I}_{N,q} (\kappa) \deq \sum_{n=1}^{\infty} \frac{1}{n!} \sum_{\Gamma \in \mathscr{L}_{n,q}} \int \prod_{i=1}^{n}
N \mathbb{L}_{\kappa}(\dd \omega_i)\, \prod_{\{i,j\} \in \Gamma} \left[-\frac{1}{N}\, \mathcal{V}(\omega_i,\omega_j) \right]
\\
= N^{1-q}\,\sum_{n=1}^{\infty} \frac{1}{n!} \sum_{\Gamma \in \mathscr{L}_{n,q}} \int \prod_{i=1}^{n}
\mathbb{L}_{\kappa}(\dd \omega_i)\, \prod_{\{i,j\} \in \Gamma}  \,\left[-\mathcal{V}(\omega_i,\omega_j) \right]  \eqd N^{1-q} \, \hat{I}_{q} \equiv N^{1-q} \, \hat{I}_{q} (\kappa)\,.
\end{multline}
Note that \eqref{I_{N,q}_hat} comes from \eqref{I_{N,q}} by formally taking the $k=0$ term in the expansions given by expanding in the self-interaction factors appearing in \eqref{log_Z^N_introduction} as 
\begin{equation*}
\ee^{-\frac{1}{2 N} \mathcal{V}(\omega_i,\omega_i)}=\sum_{k=0}^{\infty} \frac{1}{k!} \left[-\frac{1}{2\hatN} \,\mathcal{V}(\omega_i,\omega_i)\right]^k\,,
\end{equation*}
as well as the $k=1$ term in the expansions given by \eqref{expansion_of_G_N}.
We expect the other contributions to be of lower order in terms of powers of $N$ (this will be shown rigorously in Step 2 below).

The expression \eqref{I_{N,q}_hat} gives a contribution to \eqref{I_{N,q}} which is $\sim N^{1-q}$, 
provided that we show
\begin{equation}
\label{I_hat_kappa_bound_1}
|\hat{I}_{q}| \equiv |\hat{I}_{q}(\kappa)| \lesssim_{d,q,v,\kappa} 1\,.
\end{equation}
The rest of the terms contribute a lower power of $N$ and will be analyzed in Step 2 below.

We now show \eqref{I_hat_kappa_bound_1}, provided that \eqref{smallness_condition_1} holds with $c>0$ small.
Let us first note the following bounds for the loop measure \eqref{L_kappa}.
\begin{equation}
\label{factorial_sum_bound_1}
\int \mathbb{L}_{\kappa}(\dd \omega) \lesssim_d \frac{1}{\kappa}\,,\qquad 
\int \mathbb{L}_{\kappa}(\dd \omega)\,r^m \lesssim_d \frac{(m-1)!}{\kappa^m} \,\,\forall m \in \N^*\,.
\end{equation}
In order to show \eqref{factorial_sum_bound_1}, let us first note that for $\ell \in \N$, we have 
\begin{equation}
\label{factorial_sum}
\sum_{r=1}^{\infty} \ee^{-\kappa r}\,r^{\ell} \lesssim \frac{\ell!}{\kappa^{\ell+1}}\,.
\end{equation}
The estimate \eqref{factorial_sum} follows by considering Riemann sums for the integral $\int_0^{\infty} \dd t \,\ee^{-\kappa t}\,t^{\ell}=\frac{\ell!}{\kappa^{\ell+1}}$ (see also\cite[Lemma 5.9]{FKSS_2023}).  
By \eqref{L_kappa}, \eqref{heat_kernel_estimate}, and \eqref{factorial_sum}, we have that for $m \in \N^*$
\begin{equation}
\label{factorial_sum_bound}
\int \mathbb{L}_{\kappa}(\dd \omega)\,r^m=\sum_{r=1}^{\infty} \frac{\ee^{-\kappa r}}{r}\,r^m\,\psi^r(0) \lesssim_d\sum_{r=1}^{\infty} \ee^{-\kappa r}\,r^{m-1}\lesssim \frac{(m-1)!}{\kappa^m}\,.
\end{equation}
The second inequality in \eqref{factorial_sum_bound_1} follows from \eqref{factorial_sum_bound}. The first inequality in \eqref{factorial_sum_bound_1} follows by analogous arguments.

Let us furthermore introduce some terminology and notation.
Given $n \in \N^*$ and $(\delta_1,\ldots,\delta_n) \in \N^n$, we let
\begin{equation}
\label{L^{delta_1,...delta_n}_{n,q}}
\mathscr{L}^{\delta_1,\ldots,\delta_n}_{n,q} \deq \bigl\{\mathcal{G} \in \mathscr{L}_{n,q}\,, \mathrm{deg}(i)=\delta_i\,\,\forall\, i=1,\ldots,n\bigr\}\,.
\end{equation}
In \eqref{L^{delta_1,...delta_n}_{n,q}}, $\mathrm{deg}(i)$ denotes the number elements of $\{1,\ldots,n\}$ which are connected to $i$ by an edge of $\mathscr{L}$.
When $n \geq 2$, we note that 
\begin{equation}
\label{compatibility_condition}
\mathscr{L}^{\delta_1,\ldots,\delta_n}_{n,q} \neq \emptyset \text{ if and only if } \delta_i \in \N^*\,\, \forall i=1,\ldots,n \text{ and }
\delta_1+\cdots+\delta_n=2(n-1+q)\,.
\end{equation}
When $n=1$, we note that 
\begin{equation}
\label{compatibility_condition_2}
\mathscr{L}^{\delta_1}_{1,q} \neq \emptyset \text{ if and only if }  q=0 \text{ and } \delta_1=0\,, \text{ in which case } \mathscr{L}^{\delta_1}_{1,q} =\{1\}\,.
\end{equation}
Let $n \in \N^*$ be fixed. Recalling \eqref{L^{delta_1,...delta_n}_{n,q}}, we consider 
\begin{equation}
\label{Gamma_fixed}
\Gamma \in \mathscr{L}^{\delta_1,\ldots,\delta_n}_{n,q} 
\end{equation}
for $(\delta_1,\ldots,\delta_n) \in \N^n$ fixed. Let us define 
\begin{equation}
\label{hat_I_Gamma}
\hat{I}_{\Gamma} \equiv \hat{I}_{\Gamma}(\kappa) \deq \int \prod_{i=1}^{n}
\mathbb{L}_{\kappa}(\dd \omega_i)\, \prod_{\{i,j\} \in \Gamma} \mathcal{V}(\omega_i,\omega_j)\,.
\end{equation}
If $n=1$, then by \eqref{compatibility_condition_2} and \eqref{Gamma_fixed}, we have that $\Gamma=\{1\}$ and 
\begin{equation}
\label{I_hat_1}
\hat{I}_{\{1\}}= \int \mathbb{L}_{\kappa} (\dd \omega_1) \lesssim_d \frac{1}{\kappa}\,,
\end{equation}
by recalling \eqref{factorial_sum_bound_1}. We henceforth assume that $n \geq 2$.
Recalling \eqref{hat_I_Gamma}, and using \eqref{Gamma_fixed}, \eqref{loop_interaction_bound_2}, we deduce that
\begin{equation}
\label{hat_I_Gamma_2}
\hat{I}_{\Gamma} \leq \|v\|_{L^{\infty}}^{n-1+q}\, \prod_{i=1}^{n} \int \mathbb{L}_{\kappa} (\dd \omega_i) \,r_i^{\delta_i}
\leq C_d^n \, \|v\|_{L^{\infty}}^{n-1+q}\,\prod_{i=1}^{n} \frac{(\delta_i-1)!}{\kappa^{\delta_i}} 
=\frac{C_d^n}{\kappa^{2(n-1+q)}}\, \|v\|_{L^{\infty}}^{n-1+q}\, \prod_{i=1}^n (\delta_i-1)!\,.
\end{equation}
In \eqref{hat_I_Gamma_2}, we also used \eqref{factorial_sum_bound_1} and \eqref{compatibility_condition}.

We note that the number of $(\delta_1,\ldots,\delta_n) \in \N^{*}$ satisfying the condition $\delta_1+\cdots+\delta_n=2(n-1+q)$ in  \eqref{compatibility_condition} is equal to
\begin{equation}
\label{number_of_delta_i}
\binom{2n-3+q}{n-1} \leq 2^{2n-3+q} \lesssim_q 2^{2n}\,.
\end{equation}

Recalling \eqref{I_{N,q}_hat}, \eqref{hat_I_Gamma}, and using \eqref{compatibility_condition}--\eqref{compatibility_condition_2}, \eqref{I_hat_1}, \eqref{hat_I_Gamma_2}--\eqref{number_of_delta_i}, we have that 
\begin{multline}
\label{hat_I_q_bound}
0 \leq \hat{I}_q \leq \hat{I}_{\{1\}}+\sum_{n=2}^{\infty} \frac{1}{n!} \mathop{\sum_{(\delta_1,\ldots,\delta_n) \in \N^*}}_{\delta_1+\cdots+\delta_n=2(n-1+q)} \sum_{\Gamma \in \mathscr{L}_{n,q}^{\delta_1,\ldots,\delta_n}} \hat{I}_{\Gamma}
\\
\lesssim_{d,q} \frac{1}{\kappa} +\sum_{n=2}^{\infty} \frac{1}{n!}\, 2^{2n} \,\frac{2^n \,(n-2)!\, n^{2q}}{(\delta_1-1)!\,\cdots\,(\delta_n-1)!}\,\frac{C_d^n}{\kappa^{2(n-1+q)}}\, \|v\|_{L^{\infty}}^{n-1+q}\, \prod_{i=1}^n (\delta_i-1)!
\\
\lesssim_{d,q} \frac{1}{\kappa}+\left(\frac{\|v\|_{L^{\infty}}}{\kappa^2}\right)^{q-1}\, \sum_{n=2}^{\infty} \left(\frac{C_d \|v\|_{L^{\infty}}}{\kappa^2}\right)^n\,n^{2q} \lesssim_{d,q,v,\kappa} 1\,,
\end{multline}
provided that \eqref{smallness_condition_1} holds.  Note that the choice of $c>0$ in \eqref{smallness_condition_1} does not depend on $q$. We hence deduce \eqref{I_hat_kappa_bound_1} from \eqref{hat_I_q_bound}.

\paragraph{Step 2: Analysis of the lower order contributions to $I_{N,q}$}

Given $\omega \in \Omega^r, \tilde{\omega} \in \Omega^{\tilde{r}}$ with $r, \tilde{r} \in \N^{*}$, we recall \eqref{G_N} and define $\alpha(\omega,\tilde{\omega}) \geq 0$ according to
\begin{equation}
\label{alpha_definition}
G_N(\omega,\tilde{\omega}) = \ee^{-\frac{1}{N} \mathcal{V}(\omega,\tilde{\omega})}-1=-\frac{1}{N} \mathcal{V}(\omega,\tilde{\omega})\, \ee^{-\frac{1}{N} \alpha(\omega,\tilde{\omega})}\,.
\end{equation}
By \eqref{loop_interaction_bound_1}, \eqref{alpha_definition}, and the mean-value theorem, we have that 
\begin{equation}
\label{alpha_bound}
\alpha(\omega,\tilde{\omega}) \in [0,\mathcal{V}(\omega,\tilde{\omega})]\,.
\end{equation}
Recalling \eqref{G_N}, \eqref{I_{N,q}}, \eqref{compatibility_condition}--\eqref{compatibility_condition_2}, and using \eqref{alpha_definition}, we write
\begin{multline}
\label{I_{N,q}_rewritten}
I_{N,q}= \sum_{n=1}^{\infty} \frac{1}{n!} \sum_{\Gamma \in \mathscr{L}_{n,q}} \int \prod_{i=1}^{n} N \mathbb{L}_{\kappa}(\dd \omega_i)\, \ee^{-\frac{1}{2N} \mathcal{V}(\omega_i,\omega_i)}\, \prod_{\{i,j\} \in \Gamma} \left[-\frac{1}{N} \mathcal{V}(\omega_i,\omega_j)\,\ee^{-\frac{1}{N} \alpha(\omega_i,\omega_j)}\right]
\\
=\sum_{n=1}^{\infty} \frac{1}{n!} \sum_{\Gamma \in \mathscr{L}_{n,q}} N^{1-q} \int \prod_{i=1}^{n} \mathbb{L}_{\kappa}(\dd \omega_i)\, \prod_{\{i,j\} \in \Gamma} \left[- \mathcal{V}(\omega_i,\omega_j)  \right]
\\
\times \exp\left\{-\frac{1}{N} \left[\sum_{i=1}^{n} \frac{1}{2} \mathcal{V}(\omega_i,\omega_i) + \sum_{\{i,j\} \in \Gamma} \alpha(\omega_i,\omega_j) \right] \right\}\,,
\end{multline}
which by applying a Taylor expansion to order $Q-q$ of the exponential in the last line of \eqref{I_{N,q}_rewritten} is
\begin{multline}
\label{I_{N,q}_rewritten_2}
=\sum_{n=1}^{\infty} \frac{1}{n!} \sum_{s=0}^{Q-q-1} \frac{(-1)^s}{s!}  \sum_{\Gamma \in \mathscr{L}_{n,q}} N^{1-q-s} \int \prod_{i=1}^{n} \mathbb{L}_{\kappa}(\dd \omega_i)\, \prod_{\{i,j\} \in \Gamma} \left[- \mathcal{V}(\omega_i,\omega_j) \right]
\\
\times
\left[\sum_{i=1}^{n} \frac{1}{2} \mathcal{V}(\omega_i,\omega_i) + \sum_{\{i,j\} \in \Gamma} \alpha(\omega_i,\omega_j) \right]^s
\\
+O \Biggl(\frac{(-1)^{Q-q}}{(Q-q)!} \sum_{n=1}^{\infty} \frac{1}{n!} \sum_{\Gamma \in \mathscr{L}_{n,q}} N^{1-Q} \int \prod_{i=1}^{n} \mathbb{L}_{\kappa}(\dd \omega_i)\, \prod_{\{i,j\} \in \Gamma} \left[-\mathcal{V}(\omega_i,\omega_j) \right]
\\
\times
\left[\sum_{i=1}^{n} \frac{1}{2} \mathcal{V}(\omega_i,\omega_i) + \sum_{\{i,j\} \in \Gamma} \alpha(\omega_i,\omega_j) \right]^{Q-q}
\Biggr)\,.
\end{multline}

Let us note that the $s=0$ (i.e. the leading $\sim N^{1-q}$) contribution to \eqref{I_{N,q}_rewritten_2} equals $\hat{I}_{N,q}(\kappa)$ defined in \eqref{I_{N,q}_hat} and analyzed in Step 1 above. We now analyze the other contributions to \eqref{I_{N,q}_rewritten_2}.
By \eqref{alpha_bound} and \eqref{I_{N,q}_rewritten_2}, the claim in \eqref{1/N_expansion_2} follows if we show that for all $1 \leq s \leq Q-q$, we have
\begin{equation}
\label{Step_2_conclusion}
\sum_{n=1}^{\infty} \frac{1}{n!}  \sum_{\Gamma \in \mathscr{L}_{n,q}}  \int \prod_{i=1}^{n} \mathbb{L}_{\kappa}(\dd \omega_i)\, \prod_{\{i,j\} \in \Gamma} \mathcal{V}(\omega_i,\omega_j) \left[\sum_{i=1}^{n} \mathcal{V}(\omega_i,\omega_i) + \sum_{\{i,j\} \in \Gamma} \mathcal{V}(\omega_i,\omega_j) \right]^s \lesssim_{d,q,s,v,\kappa} 1\,.
\end{equation}
From \eqref{I_{N,q}_rewritten_2}, we obtain that the coefficients $L_q(\kappa)$ in \eqref{1/N_expansion_2} are
\begin{multline}
\label{L_q_explicit_formula} 
L_q(\kappa) \equiv \sum_{r=0}^{q} \sum_{n=1}^{\infty} \frac{1}{n!} \frac{(-1)^{q-r}}{(q-r)!}\, \sum_{\Gamma \in \mathscr{L}_{n,r}}  \int \prod_{i=1}^{n} \mathbb{L}_{\kappa}(\dd \omega_i)\, \prod_{\{i,j\} \in \Gamma} \left[-\mathcal{V}(\omega_i,\omega_j) \right]
\\
\times
\left[\sum_{i=1}^{n} \frac{1}{2} \mathcal{V}(\omega_i,\omega_i) + \sum_{\{i,j\} \in \Gamma} \alpha(\omega_i,\omega_j) \right]^{q-r}\,,
\end{multline}
where $\alpha(\omega_i,\omega_j)$ is given by \eqref{alpha_definition}. Furthermore, by \eqref{Step_2_conclusion}, the coefficients \eqref{L_q_explicit_formula} are finite.

We now show \eqref{Step_2_conclusion}. To this end, let us fix $n \in \N^*$, $(\delta_1,\ldots,\delta_n) \in \N^n$, $\Gamma \in \mathscr{L}^{\delta_1,\ldots,\delta_n}_{n,q}$, and
\begin{equation}
\label{k_fixed}
\b k \equiv \left((k_i)_{i=1,\ldots,n}, (k_{\{i,j\}})_{\{i,j\} \in \Gamma}\right)\in \N^n \times (\N^*)^{\Gamma} \text{ such that } \sum_{i=1}^{n}k_i+ \sum_{\{i,j\} \in \Gamma} k_{\{i,j\}}=n-1+p\,.
\end{equation}
Here, we recall \eqref{L^{delta_1,...delta_n}_{n,q}}--\eqref{compatibility_condition_2}. 
We define
\begin{equation}
\label{hat_I^{(p)}_Gamma_k}
\hat{I}^{(p)}_{\Gamma,\b k} \equiv \hat{I}^{(p)}_{\Gamma, \b k}(\kappa) \deq \int \prod_{i=1}^{n}
\mathbb{L}_{\kappa}(\dd \omega_i)\,\bigl[\mathcal{V}(\omega_i,\omega_i)\bigr]^{k_i}  \prod_{\{i,j\} \in \Gamma} \,\bigl[\mathcal{V}(\omega_i,\omega_j)\bigr]^{k_{\{i,j\}}}\,.
\end{equation}
If $n=1$, then we have $\Gamma=\{1\}$ by \eqref{compatibility_condition_2}--\eqref{Gamma_fixed}. Using \eqref{loop_interaction_bound_2} followed by \eqref{factorial_sum_bound_1}, \eqref{k_fixed}, we obtain
\begin{equation}
\label{I_hat_1^{(p)}_k}
\left|\hat{I}_{\{1\} ,\b k}^{(p)}\right| \leq \|v\|_{L^{\infty}}\, \int \mathbb{L}_{\kappa} (\dd \omega_1)\, r_1^{2k_1} \lesssim_d \|v\|_{L^{\infty}}\, \frac{(2k_1-1)!}{\kappa^{2k_1}}=\|v\|_{L^{\infty}}\, \frac{(2p-1)!}{\kappa^{2p}}\,.
\end{equation}
We henceforth assume that $n \geq 2$.
By applying \eqref{loop_interaction_bound_2} followed by \eqref{factorial_sum_bound_1} in \eqref{hat_I^{(p)}_Gamma_k}, we deduce that
\begin{multline}
\label{hat_I^{(p)}_Gamma_k_2}
\left| \hat{I}^{(p)}_{\Gamma,\b k} \right|  \leq \|v\|_{L^{\infty}}^{n-1+p}\, \int \prod_{i=1}^{n} \mathbb{L}_{\kappa}(\dd \omega_i)\, r_i^{2k_i}\, \prod_{\{i,j\} \in \Gamma} r_i^{k_{\{i,j\}}}\, r_j^{k_{\{i,j\}}} \leq \|v\|_{L^{\infty}}^{n-1+p}\,  \int \prod_{i=1}^{n} \mathbb{L}_{\kappa}(\dd \omega_i)\, r_i^{
a_i+\delta_i} 
\\
\leq C_d^n \|v\|_{L^{\infty}}^{n-1+p}\, \prod_{i=1}^{n} \frac{(a_i+\delta_i-1)!}{\kappa^{a_i+\delta_i}}\,,
\end{multline}
where for $i=1,\ldots,n$, we define
\begin{equation}
\label{a_i}
a_i \deq 2k_i+\sum_{j: \{i,j\} \in \Gamma} (k_{\{i,j\}}-1) \in \N\,.
\end{equation}
By \eqref{compatibility_condition}, \eqref{k_fixed},  and \eqref{a_i}, we have that
\begin{equation}
\label{a_i_delta_i_sum}
\sum_{i=1}^{n} (a_i+\delta_i)=2(n-1+p)\,, \qquad \sum_{i=1}^{n} a_i=2(p-q)\,.
\end{equation} 
Using \eqref{hat_I^{(p)}_Gamma_k_2}, \eqref{a_i_delta_i_sum}, and iteratively applying \eqref{a!_b!}, it follows that
\begin{multline}
\label{hat_I^{(p)}_Gamma_k_2_B}
\left| \hat{I}^{(p)}_{\Gamma,\b k} \right| \leq C_d^n \, \|v\|_{L^{\infty}}^{n-1+p}\, \frac{1}{\kappa^{2(n-1+p)}}\, \prod_{i=1}^{n}2^{a_i+\delta_i-1}\, a_i!\,(\delta_i-1)!
\\
=C_d^n \, \|v\|_{L^{\infty}}^{n-1+p}\, \frac{1}{\kappa^{2(n-1+p)}}\,2^{n+2(p-1)}\, \prod_{i=1}^{n}a_i!\,(\delta_i-1)!
\\
\leq C_d^n \, \|v\|_{L^{\infty}}^{n-1+p}\, \frac{1}{\kappa^{2(n-1+p)}}\,2^{n+2(p-1)}\, \left(2(p-q)\right)!\,\prod_{i=1}^{n}(\delta_i-1)!
\\
=2^{p-1}\,\left(2(p-q)\right)!\, \left(\frac{\|v\|_{L^{\infty}}}{\kappa^2}\right)^{p-1}\, \left(\frac{2C_d \|v\|_{L^{\infty}}}{\kappa^2}\right)^n\, 
\prod_{i=1}^{n} (\delta_i-1)!\,.
\end{multline}
Let us note that the bounds \eqref{I_hat_1^{(p)}_k} and \eqref{hat_I^{(p)}_Gamma_k_2_B} hold uniformly in $\b k$ satisfying \eqref{k_fixed}.

We now have all the ingredients to prove \eqref{Step_2_conclusion} stated above. We note that the contribution to the left-hand side of \eqref{Step_2_conclusion} from the $n=1$ term is bounded by \eqref{compatibility_condition_2} and \eqref{I_hat_1^{(p)}_k}, when we take $p=s+q$. In order to bound the contribution from the $n \geq 2$ terms, we recall \eqref{compatibility_condition} and use \eqref{hat_I^{(p)}_Gamma_k_2_B} again with $p=s+q$. Furthermore, we note that there are $(2n-1+q)^{s}$ factors coming from the multiplying out the square bracket in \eqref{Step_2_conclusion}. Combining these observations, we deduce that for every fixed $\Gamma \in \mathscr{L}_{n,q}^{\delta_1,\ldots,\delta_n}$, we have 

\begin{multline}
\label{Step_2_conclusion_A} 
\int \prod_{i=1}^{n} \mathbb{L}_{\kappa}(\dd \omega_i)\, \prod_{\{i,j\} \in \Gamma} \mathcal{V}(\omega_i,\omega_j) \left[\sum_{i=1}^{n} \mathcal{V}(\omega_i,\omega_i) + \sum_{\{i,j\} \in \Gamma} \mathcal{V}(\omega_i,\omega_j) \right]^s 
\\
\lesssim_{d,q,s,v,\kappa}  \left(\frac{C_d \|v\|_{L^{\infty}}}{\kappa^2}\right)^n\, 
\prod_{i=1}^{n} (\delta_i-1)!\,(2n-1+q)^{s}\,.
\end{multline} 
We now deduce \eqref{Step_2_conclusion} by using \eqref{Step_2_conclusion_A} when combined with \eqref{number_of_delta_i},  Lemma \ref{Lemma_2}, and \eqref{smallness_condition_1}. 
By using \eqref{alpha_bound}--\eqref{L_q_explicit_formula}, we deduce that 
\begin{equation}
\label{Step_2_conclusion_B}
\sum_{q=0}^{Q-1} I_{N,q}=\sum_{q=0}^{Q-1} \frac{1}{N^q} L_q(\kappa)+ \mathcal{O}_{d,Q,v,\kappa} (N^{1-Q})\,. 
\end{equation}
This concludes the analysis of 
\eqref{I_{N,q}} for $q=0,\ldots,Q-1$.

\paragraph{\textbf{2. Analysis of $I_{N, \geq Q}$}}
We now analyze \eqref{I_{N,geq_Q}}.  
By \eqref{log_Z^N_rewritten_2} and \eqref{Step_2_conclusion_B}, it suffices to show 
\begin{equation}
\label{II_N_bound}
|I_{N,\geq Q}| \lesssim_{d,Q,v,\kappa} N^{1-Q},.
\end{equation}
Given $\Gamma \in \mathcal{G}_n$, we use the shorthand
\begin{equation}
\label{G^Gamma}
G^{\Gamma}_N(\omega_1,\ldots,\omega_n)\deq\prod_{\{i,j\} \in \Gamma} G_N(\omega_i,\omega_j)\,.
\end{equation}
From \eqref{I_{N,geq_Q}} and \eqref{G^Gamma}, we write
\begin{equation}
\label{II_N_rewritten_1}
I_{N,\geq Q}=\sum_{n=3}^{\infty} \frac{1}{n!} \sum_{\Gamma \in \mathscr{L}_{n,\geq Q}} \int \prod_{i=1}^{n}
N \mathbb{L}_{\kappa}(\dd \omega_i)\,\ee^{-\frac{1}{2 N} \mathcal{V}(\omega_i,\omega_i)} \,G^{\Gamma}_N(\omega_1,\ldots,\omega_n)\,.
\end{equation}
Using the modified Kruskal map $\mathcal{K}$ given in Lemma \ref{Lemma_1} below, and recalling \eqref{G_N}, \eqref{G^Gamma}, we can rewrite \eqref{II_N_rewritten_1} as
\begin{multline}
\label{II_N_rewritten_2}
\sum_{n=3}^{\infty} \frac{1}{n!} \sum_{\mathcal{L} \in \mathscr{L}_{n,Q}} \mathop{\sum_{\Gamma \in \mathscr{L}_{n,\geq Q}}}_{\mathcal{K}(\Gamma)=\mathcal{L}}
\int \prod_{i=1}^{n} N \mathbb{L}_{\kappa}(\dd \omega_i)\,\ee^{-\frac{1}{2 N} \mathcal{V}(\omega_i,\omega_i)} \,G^{\mathcal{L}}_N(\omega_1,\ldots,\omega_n)\,G^{\Gamma \setminus \mathcal{L}}_N(\omega_1,\ldots,\omega_n)
\\
=\sum_{n=3}^{\infty} \frac{1}{n!} \sum_{\mathcal{L} \in \mathscr{L}_{n,Q}} 
\int \prod_{i=1}^{n} N \mathbb{L}_{\kappa}(\dd \omega_i)\,\ee^{-\frac{1}{2 N} \mathcal{V}(\omega_i,\omega_i)} \,G^{\mathcal{L}}_N(\omega_1,\ldots,\omega_n)\,\prod_{\{i,j\} \in M(\mathcal{L}) \setminus \mathcal{L}} \left(1+G_N(\omega_i,\omega_j)\right)
\\
=\sum_{n=3}^{\infty} \frac{1}{n!} \sum_{\mathcal{L} \in \mathscr{L}_{n,Q}} 
\int \prod_{i=1}^{n} N \mathbb{L}_{\kappa}(\dd \omega_i)\,\ee^{-\frac{1}{2 N} \mathcal{V}(\omega_i,\omega_i)} \,
\prod_{\{i,j\} \in \mathcal{L}} G_N(\omega_i,\omega_j)\,
\\
\times
\exp\left\{-\frac{1}{N} \sum_{\{i,j\} \in M(\mathcal{L}) \setminus \mathcal{L}} \mathcal{V}(\omega_i,\omega_j)\right\}\,.
\end{multline}

We now resum in \eqref{II_N_rewritten_2}.
More precisely, we take absolute values and use \eqref{loop_interaction_bound_1} to deduce that
\begin{equation}
\label{II_N_rewritten_3}
|I_{N,\geq Q}| \leq \sum_{n=3}^{\infty} \frac{1}{n!} \sum_{\mathcal{L} \in \mathscr{L}_{n,Q}} 
\int \prod_{i=1}^{n} N \mathbb{L}_{\kappa}(\dd \omega_i) \,
\prod_{\{i,j\} \in \mathcal{L}} |G_N(\omega_i,\omega_j)|\,.
\end{equation}
By \eqref{G_N} and \eqref{loop_interaction_bound_1}, we have that
\begin{equation}
\label{bound_Green_function}
|G_N(\omega_i,\omega_j)| \leq \frac{1}{N}\mathcal{V}(\omega_i,\omega_j)\,. 
\end{equation}
Using \eqref{bound_Green_function} and \eqref{II_N_rewritten_3}, we obtain
\begin{equation}
\label{II_N_rewritten_4}
|I_{N,\geq Q}| \leq \sum_{n=3}^{\infty} \frac{1}{n!} \sum_{\mathcal{L} \in \mathscr{L}_{n,Q}} 
\int \prod_{i=1}^{n} N \mathbb{L}_{\kappa}(\dd \omega_i) \,
\prod_{\{i,j\} \in \mathcal{L}} \biggl[\frac{1}{N}\,\mathcal{V}(\omega_i,\omega_j)\biggr] \lesssim_{d,Q,v,\kappa} N^{1-Q}\,,
\end{equation}
by arguing as in \eqref{hat_I_Gamma}, \eqref{hat_I_Gamma_2}, and \eqref{hat_I_q_bound} of Step 1. 
We hence deduce \eqref{II_N_bound}. 
The claim \eqref{1/N_expansion_2} of the proposition now follows from \eqref{log_Z^N_rewritten_2}, \eqref{Step_2_conclusion_B}, and \eqref{II_N_bound}.
Moreover, by \eqref{T(kappa)}  and \eqref{L_q_explicit_formula}, we deduce \eqref{L_0=T(kappa)}. This concludes the proof.
\end{proof}

\begin{remark}
\label{smallness_assumption_on_v}
We note that the quantities \eqref{log_Z^N}, \eqref{varphi}--\eqref{log_Z^N_B} are well-defined whenever $v$ satisfies Assumption \ref{Assumption_on_v}. In particular, in order to define these quantities, one does not need to assume \eqref{smallness_condition_1}. In our analysis, one assumes \eqref{smallness_condition_1} in order to justify the use of the expansions in \eqref{log_Z^N_Proposition_1} and \eqref{1/N_expansion}. Namely, one wants to show that the terms $T(\kappa)$ defined in \eqref{T(kappa)} and $L_q(\kappa)$ for $q=0,1,\ldots$ given by \eqref{1/N_expansion}  are finite. The latter is obtained using \eqref{hat_I_q_bound} and \eqref{Step_2_conclusion_A} above.
\end{remark}

We now state two auxiliary results used in the proof of Proposition \ref{Proposition_1} above.
\begin{lemma}[Modified Kruskal's algorithm]
\label{Lemma_1}
Let $n \in \N^{*}$ and $q \in \N$ be given. Recalling \eqref{loop_graphs_ii}, there exists a map $\mathcal{K} \equiv \mathcal{K}(n,q):
\mathscr{L}_{n,\geq q} \rightarrow \mathscr{L}_{n,q}$ with the property that for all $\Gamma \in \mathscr{L}_{n,q}$ there exists $M(\Gamma) \in \mathscr{L}_{n,\geq q}$ satisfying
\begin{equation}
\label{M(L)}
\mathcal{K}^{-1}(\Gamma)=\left\{\mathcal{G} \in \mathscr{L}_{n,\geq q}\,, \Gamma \subset \mathcal{G} \subset M(\Gamma) \right\}\,.
\end{equation}
\end{lemma}

\begin{lemma}[Counting the number of graphs]
\label{Lemma_2}
Recalling the set \eqref{L^{delta_1,...delta_n}_{n,q}}, we have
\begin{equation}
\label{Lemma_2_bound}
\bigl|\mathscr{L}^{\delta_1,\ldots,\delta_n}_{n,q}\bigr| \leq \frac{C_q\, 2^n \,(n-2)!\, n^{2q}}{(\delta_1-1)!\,\cdots\,(\delta_n-1)!}\,,
\end{equation}
for some $C_q>0$ depending on $q$.
\end{lemma}
We prove Lemmas \ref{Lemma_1} and \ref{Lemma_2} in Appendix \ref{Lemma_1_Lemma_2_proof}.
Let us now prove Proposition \ref{Proposition_2}. Before proceeding with the proof, let us outline the main ideas. By graphical methods, we first show that \eqref{T(kappa)} can be written in the form 
\begin{equation*}
T(\kappa)=\int \mathbb{L}_{\kappa} (\dd \omega) \,\exp\left(\int_0^r \dd s\, f_{\kappa}(s,\omega(s))\right)
\end{equation*}
for a suitable function $f_{\kappa}$; see \eqref{T(kappa)_rewritten_4} below. One can compute $f_{\kappa}$ explicitly; see \eqref{f_kappa_definition}. By translation-invariance, one verifies that $f_{\kappa}$ is indeed constant. The inductive procedure we use to obtain $f_{\kappa}$ lets us verify that it satisfies the fixed-point equation \eqref{self_consistent_equation} for which we then explicitly verify that a unique solution $f_{\kappa} < 0$ exists.

\begin{proof}[Proof of Proposition \ref{Proposition_2}]
We first show claim (i). Given $n \in \N^*$, let $\widehat{\mathscr{T}}_n$ denote the set of rooted labelled trees on $\{1,\ldots,n\}$. In our convention, we view the vertex labelled by $1$ as the root.  By choosing the root in the $n$-th summand in $n$ different ways, we can rewrite \eqref{T(kappa)} as
\begin{equation}
\label{T(kappa)_rewritten}
T(\kappa)=\sum_{n=1}^{\infty}\frac{1}{(n-1)!} \sum_{T \in \widehat{\mathscr{T}}_n} \int \prod_{i=1}^{n} \mathbb{L}_{\kappa} (\dd \omega_i) \prod_{\{i,j\} \in \mathcal{T}} \bigl[-\mathcal{V}(\omega_i,\omega_j) \bigr]\,.
\end{equation}
According to our convention and appropriate identifications, the vertex corresponding to $\omega_1$ (i.e.\ to the label $i=1$) in \eqref{T(kappa)_rewritten} corresponds to the root of the tree. The root of a tree $\mathcal{T} \in \widehat{\mathscr{T}}_n$ can have $0 \leq \ell \leq n$ descendants, each with $k_1, \ldots, k_{\ell}$ vertices respectively. By using 
\begin{equation*}
\binom{n-1}{k_1, \ldots, k_{\ell}}=\frac{(n-1)!}{k_1! \,\cdots \,k_{\ell}!}\,,
\end{equation*}
and the multinomial theorem, we have
\begin{multline}
\label{T(kappa)_rewritten_2}
\eqref{T(kappa)_rewritten} =\int \mathbb{L}_{\kappa} (\dd \omega) \sum_{\ell=0}^{\infty} \prod_{m=1}^{\ell} \Biggl\{\sum_{k_m=1}^{\infty} k_m \, \frac{1}{k_m!} \sum_{\mathcal{T}_m \in \widehat{\mathscr{T}}_{k_m}}
\int \prod_{i=1}^{k_m} \mathbb{L}_{\kappa}(\dd \omega_{m,i})\,\left[-\mathcal{V}(\omega,\omega_{m,1})\right]
\\
\times \prod_{\{i,j\} \in \mathcal{T}_m}
\bigl[-\mathcal{V}(\omega_{m,i},\omega_{m,j})\bigr]
\Biggr\}\,.
\end{multline}
In \eqref{T(kappa)_rewritten_2}, we appropriately modify our convention for rooted labelled trees such that the root of the tree $\mathcal{T}_m$ corresponds to $\omega_{m,1}$.
The additional factor of $k_m$ in \eqref{T(kappa)_rewritten_2} comes from choosing the root of $\mathcal{T}_m$ in $k_m$ ways. 
Moreover, we relabel $\omega_1$ as $\omega$.

Recalling \eqref{loop_interaction}, we can rewrite \eqref{T(kappa)_rewritten_2} as
\begin{multline}
\label{T(kappa)_rewritten_2B}
\int \mathbb{L}_{\kappa} (\dd \omega) \sum_{\ell=0}^{\infty} \prod_{m=1}^{\ell} \Biggl\{\sum_{k_m=1}^{\infty}  \frac{1}{(k_m-1)!} \sum_{\mathcal{T}_m \in \widehat{\mathscr{T}}_{k_m}}
\int  \mathbb{L}_{\kappa}(\dd \omega_{m,1})
\\
\times
\biggl[-\int_0^r \dd s_m\,\int_0^{r_{m,1}}\dd s_{m,1}\,\delta([s_m]-[s_{m,1}])\,v(\omega(s_m)-\omega_{m,1}(s_{m,1}))
\biggr]
\\
\times \int \prod_{i=2}^{k_m} \mathbb{L}_{\kappa}(\dd \omega_{m,i})\,\prod_{\{i,j\} \in \mathcal{T}_m}
\bigl[-\mathcal{V}(\omega_{m,i},\omega_{m,j})\bigr]
\Biggr\}\,,
\end{multline}
which, by ordering the times $s_1,\ldots,s_{\ell}$, equals
\begin{multline}
\label{T(kappa)_rewritten_3}
\int \mathbb{L}_{\kappa} (\dd \omega) \, \sum_{\ell=0}^{\infty} 
\frac{1}{\ell!} \int_0^r \dd s_1\,  \cdots \int_0^r \dd s_{\ell}\,
\prod_{m=1}^{\ell} \Biggl\{\sum_{k_m=1}^{\infty}  \frac{1}{(k_m-1)!} \sum_{\mathcal{T}_m \in \widehat{\mathscr{T}}_{k_m}}
\int  \mathbb{L}_{\kappa}(\dd \omega_{m,1})
\\
\times
\biggl[-\,
\int_0^{r_{m,1}}\dd s_{m,1}\,\delta([s_m]-[s_{m,1}])\,v(\omega(s_m)-\omega_{m,1}(s_{m,1}))
\biggr]
\\
\times \int \prod_{i=2}^{k_m} \mathbb{L}_{\kappa}(\dd \omega_{m,i})\,\prod_{\{i,j\} \in \mathcal{T}_m}
\bigl[-\mathcal{V}(\omega_{m,i},\omega_{m,j})\bigr]
\Biggr\}\,.
\end{multline}

In \eqref{T(kappa)_rewritten_2B}--\eqref{T(kappa)_rewritten_3}, $r$ denotes the duration of $\omega$ and $r_{m,1}$ denotes the duration of $\omega_{m,1}$ for $m=1, \ldots, \ell$. 
The above procedure is summarized in Figure \ref{Figure_1}, using the Feynman rules from Figure \ref{Feynman_rules_2}.

 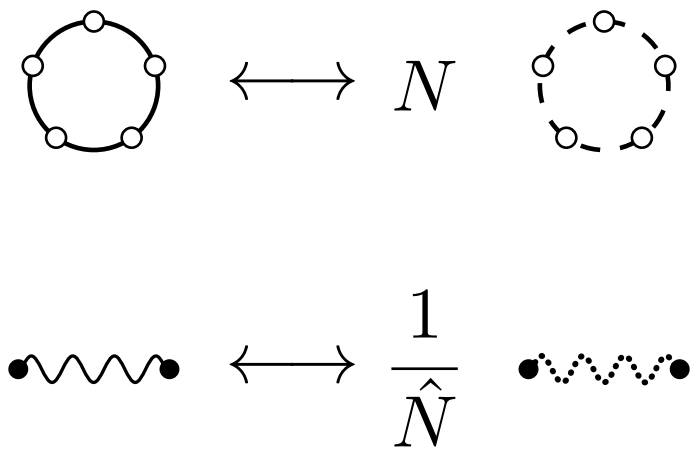
\begin{figure}[!htbp]   
 \centering
  \scalebox{1.25}{%
  \begin{tikzpicture}[
    wave/.style={line width=0.5pt, decorate,
      decoration={snake, amplitude=0.7mm, segment length=2.2mm,
        pre length=0mm, post length=0mm}},
  ]
    \begin{scope}[shift={(0,0)}]
      \draw[line width=0.7pt] (0,0) circle (0.34);
      \foreach \a in {90,162,234,306,18}{%
        \filldraw[fill=white,draw=black,line width=0.4pt] (\a:0.34) circle (1.5pt);}
    \end{scope}
    \node at (1.05,0) {$\longleftrightarrow$};
    \node at (1.75,0) {$N$};
    \begin{scope}[shift={(2.70,0)}]
      \draw[line width=0.7pt, dashed] (0,0) circle (0.34);
      \foreach \a in {90,162,234,306,18}{%
        \filldraw[fill=white,draw=black,line width=0.4pt] (\a:0.34) circle (1.5pt);}
    \end{scope}
    \draw[wave] (-0.40,-1.5) -- (0.40,-1.5);
    \fill (-0.40,-1.5) circle (1.5pt);
    \fill (0.40,-1.5) circle (1.5pt);
    \node at (1.05,-1.5) {$\longleftrightarrow$};
    \node at (1.75,-1.5) {$\dfrac{1}{\hatN}$};
    \draw[wave, line width=0.9pt, line cap=round, dash pattern=on 0pt off 1.35pt] (2.30,-1.5) -- (3.10,-1.5);
    \fill (2.30,-1.5) circle (1.5pt);
    \fill (3.10,-1.5) circle (1.5pt);
  \end{tikzpicture}%
  }
  \caption{We slightly modify the Feynman rules from Figure \ref{Feynman_rules} after we had taken out the $N$ dependence in the particle loops and the interactions. In particular a dashed loop is obtained by dividing the loop from Figure \ref{Feynman_rules} by a factor of $N$. Moreover, the dotted wavy line denotes an interaction multiplied by a factor of $\hatN$, which in this regime is equal to $N$.}
  \label{Feynman_rules_2}
\end{figure}

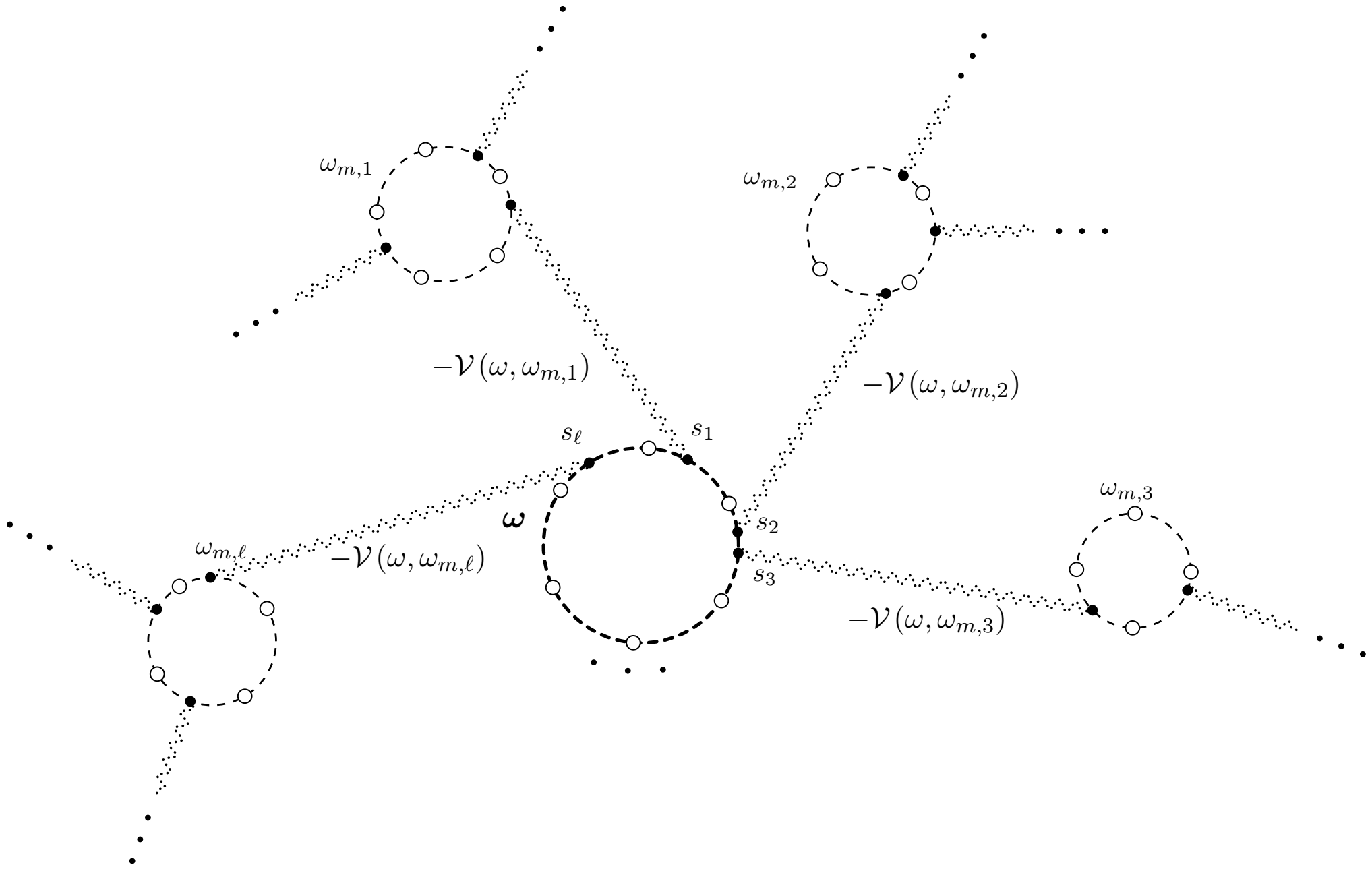
\begin{figure}[H]
  \centering
\scalebox{0.75}{%
\begin{tikzpicture}[
  loopc/.style={line width=1.3pt, line cap=round, dashed},
  loopo/.style={line width=0.7pt, dashed},
  wave/.style={line width=0.9pt, decorate,
    decoration={snake, amplitude=0.7mm, segment length=2.2mm,
      pre length=0mm, post length=0mm},
    line cap=round, dash pattern=on 0pt off 2.1pt},
]
\draw[loopc] (0.000,0.000) circle (1.276);
\draw[loopo] (-2.574,4.334) circle (0.88);
\draw[loopo] (3.014,4.114) circle (0.836);
\draw[loopo] (6.446,-0.330) circle (0.748);
\draw[loopo] (-5.610,-1.254) circle (0.836);
\draw[wave] (0.610,1.121) -- (-1.703,4.458);
\fill (0.610,1.121) circle (2.0pt);
\fill (-1.703,4.458) circle (2.0pt);
\draw[wave] (1.264,0.178) -- (3.202,3.299);
\fill (1.264,0.178) circle (2.0pt);
\fill (3.202,3.299) circle (2.0pt);
\draw[wave] (1.272,-0.100) -- (5.906,-0.848);
\fill (1.272,-0.100) circle (2.0pt);
\fill (5.906,-0.848) circle (2.0pt);
\draw[wave] (-0.678,1.081) -- (-5.633,-0.418);
\fill (-0.678,1.081) circle (2.0pt);
\fill (-5.633,-0.418) circle (2.0pt);
\draw[wave] (-2.134,5.096) -- (-1.474,6.239);
\fill (-2.134,5.096) circle (2.0pt);
\fill (-1.324,6.499) circle (1.1pt);
\fill (-1.174,6.759) circle (1.1pt);
\fill (-1.024,7.018) circle (1.1pt);
\draw[wave] (-3.336,3.894) -- (-4.517,3.212);
\fill (-3.336,3.894) circle (2.0pt);
\fill (-4.777,3.062) circle (1.1pt);
\fill (-5.037,2.912) circle (1.1pt);
\fill (-5.296,2.762) circle (1.1pt);
\draw[wave] (3.850,4.114) -- (5.170,4.114);
\fill (3.850,4.114) circle (2.0pt);
\fill (5.470,4.114) circle (1.1pt);
\fill (5.770,4.114) circle (1.1pt);
\fill (6.070,4.114) circle (1.1pt);
\draw[wave] (3.432,4.838) -- (4.037,5.886);
\fill (3.432,4.838) circle (2.0pt);
\fill (4.187,6.146) circle (1.1pt);
\fill (4.337,6.406) circle (1.1pt);
\fill (4.487,6.665) circle (1.1pt);
\draw[wave] (7.149,-0.586) -- (8.596,-1.113);
\fill (7.149,-0.586) circle (2.0pt);
\fill (8.878,-1.216) circle (1.1pt);
\fill (9.160,-1.318) circle (1.1pt);
\fill (9.442,-1.421) circle (1.1pt);
\draw[wave] (-6.334,-0.836) -- (-7.477,-0.176);
\fill (-6.334,-0.836) circle (2.0pt);
\fill (-7.737,-0.026) circle (1.1pt);
\fill (-7.997,0.124) circle (1.1pt);
\fill (-8.256,0.274) circle (1.1pt);
\draw[wave] (-5.896,-2.040) -- (-6.347,-3.280);
\fill (-5.896,-2.040) circle (2.0pt);
\fill (-6.450,-3.562) circle (1.1pt);
\fill (-6.552,-3.844) circle (1.1pt);
\fill (-6.655,-4.126) circle (1.1pt);
\filldraw[fill=white,draw=black,line width=0.5pt] (1.152,0.549) circle (2.6pt);
\filldraw[fill=white,draw=black,line width=0.5pt] (0.100,1.272) circle (2.6pt);
\filldraw[fill=white,draw=black,line width=0.5pt] (-1.052,0.723) circle (2.6pt);
\filldraw[fill=white,draw=black,line width=0.5pt] (-1.152,-0.549) circle (2.6pt);
\filldraw[fill=white,draw=black,line width=0.5pt] (-0.100,-1.272) circle (2.6pt);
\filldraw[fill=white,draw=black,line width=0.5pt] (1.052,-0.723) circle (2.6pt);
\filldraw[fill=white,draw=black,line width=0.5pt] (-1.845,4.827) circle (2.6pt);
\filldraw[fill=white,draw=black,line width=0.5pt] (-2.818,5.179) circle (2.6pt);
\filldraw[fill=white,draw=black,line width=0.5pt] (-3.454,4.363) circle (2.6pt);
\filldraw[fill=white,draw=black,line width=0.5pt] (-2.874,3.507) circle (2.6pt);
\filldraw[fill=white,draw=black,line width=0.5pt] (-1.880,3.793) circle (2.6pt);
\filldraw[fill=white,draw=black,line width=0.5pt] (3.686,4.611) circle (2.6pt);
\filldraw[fill=white,draw=black,line width=0.5pt] (2.517,4.786) circle (2.6pt);
\filldraw[fill=white,draw=black,line width=0.5pt] (2.342,3.617) circle (2.6pt);
\filldraw[fill=white,draw=black,line width=0.5pt] (3.511,3.442) circle (2.6pt);
\filldraw[fill=white,draw=black,line width=0.5pt] (6.462,0.418) circle (2.6pt);
\filldraw[fill=white,draw=black,line width=0.5pt] (5.698,-0.314) circle (2.6pt);
\filldraw[fill=white,draw=black,line width=0.5pt] (6.430,-1.078) circle (2.6pt);
\filldraw[fill=white,draw=black,line width=0.5pt] (7.194,-0.346) circle (2.6pt);
\filldraw[fill=white,draw=black,line width=0.5pt] (-4.892,-0.826) circle (2.6pt);
\filldraw[fill=white,draw=black,line width=0.5pt] (-6.038,-0.536) circle (2.6pt);
\filldraw[fill=white,draw=black,line width=0.5pt] (-6.328,-1.682) circle (2.6pt);
\filldraw[fill=white,draw=black,line width=0.5pt] (-5.182,-1.972) circle (2.6pt);
\node[anchor=east] at (-1.364,0.330) {\large$\boldsymbol{\omega}$};
\node[font=\small] at (0.810,1.490) {$ s_1 $};
\node[font=\small] at (1.660,0.260) {$ s_2 $};
\node[font=\small] at (1.620,-0.420) {$ s_3 $};
\node[font=\small] at (-0.901,1.437) {$ s_\ell $};
\node[anchor=base west] at (-4.334,4.906) {\small$\omega_{m,1}$};
\node[anchor=base west] at (1.210,4.730) {\small$\omega_{m,2}$};
\node[anchor=base west] at (5.874,0.660) {\small$\omega_{m,3}$};
\node[anchor=base west] at (-5.962,-0.110) {\small$\omega_{m,\ell}$};
\node[anchor=east] at (-0.520,2.320) {$-\mathcal{V}\mspace{2mu}(\omega,\omega_{m,1})$};
\node[anchor=west] at (2.750,2.090) {$-\mathcal{V}\mspace{2mu}(\omega,\omega_{m,2})$};
\node[anchor=center] at (3.740,-0.990) {$-\mathcal{V}\mspace{2mu}(\omega,\omega_{m,3})$};
\node[anchor=north] at (-3.050,0.150) {$-\mathcal{V}\mspace{2mu}(\omega,\omega_{m,\ell})$};
\fill (0.287,-1.625) circle (1.1pt);
\fill (-0.172,-1.641) circle (1.1pt);
\fill (-0.618,-1.530) circle (1.1pt);
\end{tikzpicture}%
}
  \caption{Here, we consider a loop $\omega$ of duration $r=6$. With conventions as in Figure \ref{Feynman_rules_2} above, it no longer carries a factor of $N$. It is joined to $\ell$ loops $\omega_{m,1},\ldots, \omega_{m,\ell}$ of the same type. They are joined up at times $0 \leq s_1 \leq s_2 \leq \cdots \leq s_{\ell} \leq r$. The interactions between the loops are denoted by the dotted lines, following Figure \ref{Feynman_rules_2}. The interaction between $\omega$ and $\omega_{m,i}$ corresponds to a factor of $-\mathcal{V}(\omega,\omega_{m,i})$ for $i=1,\ldots,\ell$.}
  \label{Figure_1}
\end{figure}

Let us define for $t \geq 0$ and $x \in \Lambda$ the quantity
\begin{multline}
\label{f_kappa_definition}
f_{\kappa}(t,x)\deq\sum_{k=1}^{\infty}\frac{1}{(k-1)!}\,\sum_{\mathcal{T} \in \widehat{\mathscr{T}}_k} \int \mathbb{L}_{\kappa} (\dd \omega_1)\,\biggl[-\int_0^{r_1}\dd s\,\delta([t]-[s])\,v(x-\omega_1(s))\biggr]
\\
\times \int \prod_{i=2}^{k} \mathbb{L}_{\kappa}(\dd \omega_i)\,\prod_{\{i,j\} \in \mathcal{T}}
\bigl[-\mathcal{V}(\omega_i,\omega_j)\bigr]\,.
\end{multline}
In \eqref{f_kappa_definition}, $r_1$ denotes the duration of $\omega_1$. In particular, we can rewrite \eqref{T(kappa)_rewritten_3} as
\begin{equation}
\label{T(kappa)_rewritten_4}
T(\kappa)=\int \mathbb{L}_{\kappa} (\dd \omega) \,\exp\left(\int_0^r \dd s\, f_{\kappa}(s,\omega(s))\right)\,.
\end{equation}
Using \eqref{L_kappa}--\eqref{loop_interaction} and \eqref{f_kappa_definition}, we deduce that 
\begin{equation}
\label{translation_invariance}
f_{\kappa}(t,x)=f_{\kappa}(0,0) \eqd f_{\kappa}\,.
\end{equation}
Namely, since we are working on the torus with periodic boundary conditions, we can translate all of the loops by $x$ to deduce that $f_{\kappa}(t,x)=f_{\kappa}(t,0)$. Furthermore, by a suitable reparametrisation of the time, we obtain that $f_{\kappa}(t,0)=f_{\kappa}(0,0)$. We obtain \eqref{Big_star} from \eqref{T(kappa)_rewritten_4}--\eqref{translation_invariance}.

Let us now show \eqref{self_consistent_equation}. From \eqref{f_kappa_definition}, \eqref{translation_invariance}, and the assumption that $v$ is even, we write
\begin{equation}
\label{self_consistent_equation_1}
f_{\kappa}=\sum_{k=1}^{\infty}\frac{1}{(k-1)!}\,\sum_{\mathcal{T} \in \widehat{\mathscr{T}}_k} \int \mathbb{L}_{\kappa} (\dd \omega_1)\,\biggl[-
\int_0^{r_1}\dd s\,\delta([s])\,v(\omega_1(s))\biggr]
\,\int \prod_{i=2}^{k} \mathbb{L}_{\kappa}(\dd \omega_i)\,\prod_{\{i,j\} \in \mathcal{T}}
\bigl[-\mathcal{V}(\omega_i,\omega_j)\bigr]\,.
\end{equation}
Arguing analogously as for \eqref{T(kappa)_rewritten_2}--\eqref{T(kappa)_rewritten_3}, with the same conventions (and relabeling $\omega_1$ by $\omega$), we obtain that
\begin{multline}
\label{self_consistent_equation_2}
\eqref{self_consistent_equation_1} =-\int \mathbb{L}_{\kappa}(\dd \omega)\,\int_0^r \dd s\,\delta([s])\,v(\omega(s))\,\sum_{\ell=0}^{\infty} \prod_{m=1}^{\ell} 
\Biggl\{\sum_{k_m=1}^{\infty}  \frac{1}{(k_m-1)!}\sum_{\mathcal{T}_m \in \widehat{\mathscr{T}}_{k_m}}  
\int \prod_{i=1}^{k_m} \mathbb{L}_{\kappa}(\dd \omega_{m,i})
\\
\times \biggl[ -\int_0^r \dd s_m \, \int_0^{r_{m,1}} \dd s_{m,1}\,\delta([s_m]-[s_{m,1}])\,v(\omega(s_m)-\omega_{m,1}(s_{m,1}))\biggr]\,\prod_{\{i,j\} \in \mathcal{T}_m}\bigl[ -\mathcal{V}(\omega_{m,i},\omega_{m,j})\bigr]\Biggr\}
\\
=-\,\int \mathbb{L}_{\kappa}(\dd \omega) \,\int_0^r \dd s\,\delta([s])\,v(\omega(s))\,
\sum_{\ell=0}^{\infty} \frac{1}{\ell!}\,\int_0^r \dd s_1\,\cdots \int_0^r \dd s_{\ell}
\\
\times \prod_{m=1}^{\ell} \Biggl\{\sum_{k_m=1}^{\infty}  \frac{1}{(k_m-1)!}\,\sum_{\mathcal{T}_m \in \widehat{\mathscr{T}}_m} \int \mathbb{L}_{\kappa}(\dd \omega_{m,1})
\, 
\biggl[- \int_0^{r_{m,1}} \dd s_{m,1}\,\delta([s_m]-[s_{m,1}])\,v(\omega(s_m)-\omega_{m,1}(s_{m,1})) \biggr]
\\
\times \int \prod_{i=2}^{k_m} \mathbb{L}_{\kappa}(\dd \omega_{m,i})\, \prod_{\{i,j\} \in \mathcal{T}_m} \bigl[-\mathcal{V}(\omega_{m,i}, \omega_{m,j})\bigr] \Biggr\}\,.
\end{multline}
Let us note that, by \eqref{f_kappa_definition} and \eqref{translation_invariance},  the quantity in each curly bracket in \eqref{self_consistent_equation_2} is equal to $f_{\kappa}$. 
From \eqref{self_consistent_equation_2}, we hence deduce that
\begin{equation}
\label{self_consistent_equation_3}
f_{\kappa}=-\int \mathbb{L}_{\kappa}(\dd \omega)\,\int_0^r \dd s\, \delta([s])\,v(\omega(s))\,\exp(r f_{\kappa})=-\int \mathbb{L}_{\kappa}(\dd \omega)\,\sum_{0 \leq s <r}\,v(\omega(s))\,\exp(r f_{\kappa})\,. 
\end{equation}
Recalling \eqref{L_kappa}, we can rewrite the right-hand side of \eqref{self_consistent_equation_3} as 
\begin{equation}
\label{self_consistent_equation_4}
-\sum_{r=1}^{\infty} \frac{\ee^{-\kappa r}}{r}\,\ee^{r f_{\kappa}}\,\sum_{0 \leq s <r} \,\biggl[\int_{\Lambda} \dd x \,\mathbb{W}^r_{x,x}(\dd \omega)\,v(\omega(s))\biggr]\,.
\end{equation}
Recalling \eqref{heat_kernel} and \eqref{W^T_identity}, for a fixed integer $0 \leq s <r$, the quantity in square brackets in \eqref{self_consistent_equation_4} equals by Fubini's theorem
\begin{multline}
\label{self_consistent_equation_5}
\int_{\Lambda}  \dd x\, \int_{\Lambda}  \dd y\,\psi^s(y-x)\,\psi^{r-s}(x-y)\,v(y)=\int_{\Lambda}  \dd y \,\left(\int_{\Lambda}  \dd x\, \psi^s(y-x)\,\psi^{r-s}(x-y) \right)\, v(y)
\\
=\int_{\Lambda}  \dd y\,\psi^r(0)\,v(y)=\psi^r(0)\,\widehat{v}(0)\,.
\end{multline}
Combining \eqref{self_consistent_equation_3}--\eqref{self_consistent_equation_5}, we deduce that
\begin{equation}
\label{self_consistent_equation_6}
f_{\kappa}
=- \widehat{v}(0)\,\sum_{r=1}^{\infty} \psi^r(0)\,\ee^{-\kappa r} \,\ee^{r f_{\kappa}}\,,
\end{equation}
and \eqref{self_consistent_equation} follows. This proves claim (i). By the same arguments as for \eqref{self_consistent_equation_6}, we note that for $\ell \in \N$, the $\ell$--th term in \eqref{self_consistent_equation_2} equals
\begin{multline}
\label{self_consistent_equation_7}
-\frac{1}{\ell!}\,\int \mathbb{L}_{\kappa}(\dd \omega) \,\int_0^r \dd s\,\delta([s])\,v(\omega(s))\,
\int_0^r \dd s_1\,\cdots \int_0^r \dd s_{\ell}
\\
\times \prod_{m=1}^{\ell} \Biggl\{\sum_{k_m=1}^{\infty}  \frac{1}{(k_m-1)!}\,\sum_{\mathcal{T}_m \in \widehat{\mathscr{T}}_m} \int \mathbb{L}_{\kappa}(\dd \omega_{m,1})
\, 
\biggl[- \int_0^{r_{m,1}} \dd s_{m,1}\,\delta([s_m]-[s_{m,1}])\,v(\omega(s_m)-\omega_{m,1}(s_{m,1})) \biggr]
\\
\times \int \prod_{i=2}^{k_m} \mathbb{L}_{\kappa}(\dd \omega_{m,i})\, \prod_{\{i,j\} \in \mathcal{T}_m} \bigl[-\mathcal{V}(\omega_{m,i}, \omega_{m,j})\bigr] \Biggr\}=- \widehat{v}(0)\,\sum_{r=1}^{\infty} \psi^r(0)\,\ee^{-\kappa r} \,\frac{r^{\ell} f_{\kappa}^{\ell}}{\ell!}\,.
\end{multline}

We now show claim (ii). By Assumption \ref{Assumption_on_v}, we know that $\widehat{v}(0) \geq 0$. We know that $\widehat{v}(0)>0$.
Let us define the map
\begin{equation}
\label{map_Phi}
\Phi(x)\deq-\widehat{v}(0)\,\sum_{r=1}^{\infty}\psi^r(0)\, \ee^{-\kappa r}\,\ee^{r x}\,.
\end{equation}
We rewrite \eqref{self_consistent_equation} as 
\begin{equation}
\label{map_Phi_fixed_point}
\Phi(f_{\kappa})=f_{\kappa}\,.
\end{equation}
By \eqref{heat_kernel_estimate}, it follows that \eqref{map_Phi} is well-defined on $(-\infty, \kappa)$. Moreover, $\Phi$ is negative and strictly decreasing on $(-\infty,\kappa)$.
Furthermore, by \eqref{heat_kernel_estimate}, we have that 
\begin{equation*}
\Phi(x) \geq - c\widehat{v}(0) \,\sum_{r=1}^{\infty} \ee^{r(x-\kappa)}=-c \widehat{v}(0)\,\frac{1}{\ee^{\kappa-x}-1}\,,
\end{equation*}
for some $c>0$, and we deduce that $\lim_{x \rightarrow -\infty} \Phi(x)=0$. We hence deduce that \eqref{map_Phi_fixed_point} has a unique solution $f_{\kappa}<0$, and the claim follows.

\end{proof}

\begin{remark}[Graphical interpretation of the proof of Proposition \ref{Proposition_2}]
\label{Proposition_2_graph_remark}
As was mentioned in Section \ref{Feynman_rules}, the proof of Proposition \ref{Proposition_2} can be interpreted graphically.
In particular, we can give a schematic justification of the fixed-point equation \eqref{self_consistent_equation}. To this end, in Figure \ref{f_kappa_1}, we first give a graphical representation of $f_{\kappa}$, written as in \eqref{self_consistent_equation_1}. 
 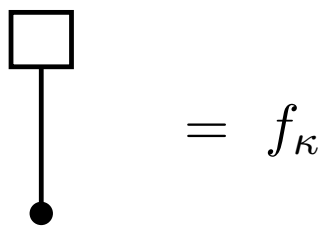
\begin{figure}[!htbp]  
  \centering
\scalebox{1.0}{%
\begin{tikzpicture}[line width=0.9pt,
  box/.style={draw, line width=0.9pt, minimum width=0.40cm, minimum height=0.36cm, inner sep=0pt}]
  \node[box] at (0,1.40) {};
  \draw (0,1.22) -- (0,0.25);
  \fill (0,0.25) circle (2.2pt);
  \node[anchor=west] at (0.80,0.80) {$=\ f_\kappa$};
\end{tikzpicture}%
}
  \caption{Graphical representation of $f_\kappa$.}
  \label{f_kappa_1}
\end{figure}
We now recall the identity \eqref{self_consistent_equation_2}, and we analyze the last expression as a sum over $\ell \in \N$. Graphically, the $\ell$--th term corresponds to $\ell$ insertions of the factor $f_{\kappa}$ along $\omega$ at times $0 \leq s_1, \ldots, s_{\ell} \leq r$; note that the factor of $\frac{1}{\ell!}$ comes from ordering the times. In particular, summing over the number of insertions, we obtain the equation graphically written in Figure \ref{f_kappa_2}. Recalling \eqref{self_consistent_equation_7}, the term with $\ell$ insertions in Figure \ref{f_kappa_2} is written in Figure \ref{f_kappa_3}.
From the graphical identities in Figures \ref{f_kappa_2} and \ref{f_kappa_3}, we obtain the fixed-point equation \eqref{self_consistent_equation}.

 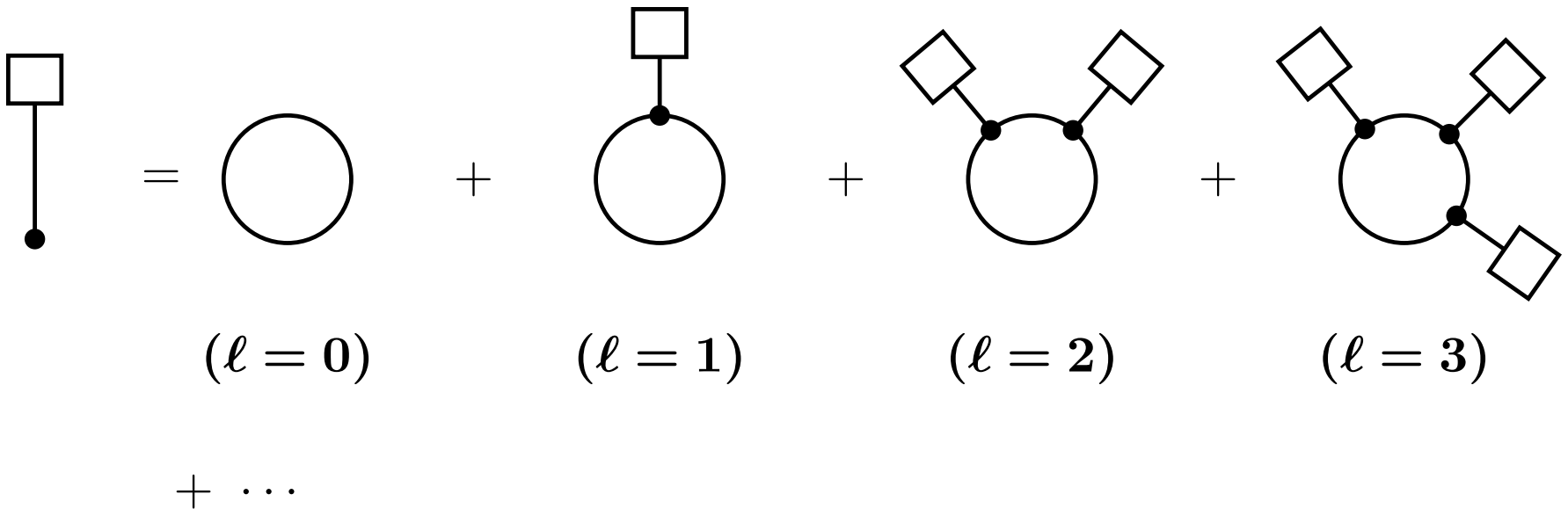
\begin{figure}[!htbp]   
 \centering
\scalebox{1.0}{%
\begin{tikzpicture}[line width=0.9pt,
  box/.style={draw, line width=0.9pt, minimum width=0.40cm, minimum height=0.36cm, inner sep=0pt}]
\node[box] at (0,1.05) {};
\draw (0,0.87) -- (0,-0.15);
\fill (0,-0.15) circle (2.2pt);
\node at (0.95,0.30) {$=$};
\draw (1.90,0.30) circle (0.48);
\node at (3.30,0.30) {$+$};
\draw (4.70,0.30) circle (0.48);
\draw (4.700,0.780) -- (4.700,1.220);
\fill (4.700,0.780) circle (2.2pt);
\node[box, rotate=0.0] at (4.700,1.400) {};
\node at (6.10,0.30) {$+$};
\draw (7.50,0.30) circle (0.48);
\draw (7.191,0.668) -- (6.909,1.005);
\fill (7.191,0.668) circle (2.2pt);
\node[box, rotate=40.0] at (6.793,1.143) {};
\draw (7.809,0.668) -- (8.091,1.005);
\fill (7.809,0.668) circle (2.2pt);
\node[box, rotate=-40.0] at (8.207,1.143) {};
\node at (8.90,0.30) {$+$};
\draw (10.30,0.30) circle (0.48);
\draw (10.004,0.678) -- (9.734,1.025);
\fill (10.004,0.678) circle (2.2pt);
\node[box, rotate=38.0] at (9.623,1.167) {};
\draw (10.639,0.639) -- (10.951,0.951);
\fill (10.639,0.639) circle (2.2pt);
\node[box, rotate=-45.0] at (11.078,1.078) {};
\draw (10.693,0.025) -- (11.054,-0.228);
\fill (10.693,0.025) circle (2.2pt);
\node[box, rotate=-125.0] at (11.201,-0.331) {};
\node at (1.90,-1.05) {$\boldsymbol{(\ell=0)}$};
\node at (4.70,-1.05) {$\boldsymbol{(\ell=1)}$};
\node at (7.50,-1.05) {$\boldsymbol{(\ell=2)}$};
\node at (10.30,-1.05) {$\boldsymbol{(\ell=3)}$};
\node[anchor=west] at (0.90,-2.05) {$+\ \cdots$};
\end{tikzpicture}%
}
  \caption{Expansion of $f_\kappa$: the loop $\omega$ is dressed by $\ell=0,1,2,3,\ldots$ insertions $f_\kappa$ (according to Figure \ref{f_kappa_1}).}
  \label{f_kappa_2}
\end{figure}

\begin{figure}[!htbp] 
\centering
\scalebox{1.0}{%
\begin{tikzpicture}[line width=0.9pt,
  box/.style={draw, line width=0.9pt, minimum width=0.40cm, minimum height=0.36cm, inner sep=0pt}]
\draw (0,0) circle (0.51);
\draw (-0.089,0.502) -- (-0.165,0.936);
\fill (-0.089,0.502) circle (2.0pt);
\node[box, rotate=10.0] at (-0.196,1.113) {};
\node at (-0.196,1.553) {$\boldsymbol{1}$};
\draw (0.418,0.293) -- (0.778,0.545);
\fill (0.418,0.293) circle (2.0pt);
\node[box, rotate=-55.0] at (0.926,0.648) {};
\node at (1.266,0.968) {$\boldsymbol{2}$};
\fill (0.719,-0.127) circle (1.3pt);
\fill (0.516,-0.516) circle (1.3pt);
\fill (0.127,-0.719) circle (1.3pt);
\draw (-0.418,-0.293) -- (-0.778,-0.545);
\fill (-0.418,-0.293) circle (2.0pt);
\node[box, rotate=-235.0] at (-0.926,-0.648) {};
\node at (-1.266,-0.968) {$\boldsymbol{\ell}$};
\node[anchor=west] at (2.10,0.0) {$\displaystyle =-\widehat{v}(0)\,\sum_{r=1}^{\infty}\psi^r(0)\,\ee^{-\kappa r}\,\frac{r^{\ell}f_{\kappa}^{\ell}}{\ell!} \equiv \eqref{self_consistent_equation_7}\,.$};
\end{tikzpicture}%
}
  \caption{The general term in Figure \ref{f_kappa_2}: a loop with $\ell$ insertion points, each carrying a factor $f_\kappa$ (according to Figure \ref{f_kappa_1}).}
  \label{f_kappa_3}
\end{figure}

\end{remark}

\subsection{Analysis of the reduced density matrices}
\label{Section_3.2}

In this section, we analyze the reduced density matrices \eqref{Gamma_kernel_rewritten} in the limit when $N \rightarrow \infty$ and $N \rightarrow 0$. Here, with notation as in \eqref{Gamma_kernel_rewritten}, we consider fixed $M$.

\begin{proof}[Proof of Theorem \ref{Theorem_2}]
We first prove claim (i). We recall the convention \eqref{p=p_1+...+p_M}.
We write 
\begin{equation*}
\mathbf{x} \equiv (\mathbf{x}^1,\ldots,\mathbf{x}^{\K})\,\equiv (x_1,\ldots,x_p)\,, 
\quad \mathbf{y}\equiv (\mathbf{y}^1,\ldots,\mathbf{y}^{\K}) \equiv (y_1,\ldots,y_p)  
\in \Lambda^p
\end{equation*}
Let us define the following measures (which we consider both in the $N \rightarrow \infty$ and $N \rightarrow 0$ regime).

\begin{align}
\label{mu^N_1}
\int \mu^N(\dd \omega) &\deq \int N  \mathbb{L}_{\kappa}(\dd \omega)\,\ee^{-\frac{1}{2 \hatN}\,\mathcal{V}(\omega,\omega)}\,.
\\
\label{mu^N_2}
\int \widehat{\mu}^{N}_{y,x}(\dd \omega) &\deq \int \sum_{r=1}^{\infty} \ee^{-\kappa r} \, \mathbb{W}^{r}_{y,x}(\dd \omega)\,\ee^{-\frac{1}{2 \hatN}\,\mathcal{V}(\omega,\omega)}\,.
\\
\label{mu^N_3}
\int \widehat{\mu}^{\infty}_{y,x}(\dd \omega) &\deq \int \sum_{r=1}^{\infty} \ee^{-\kappa r} \, \mathbb{W}^{r}_{y,x}(\dd \omega)\,. 
\end{align}
In \eqref{mu^N_2}--\eqref{mu^N_3}, we consider $x,y \in \Lambda$.
For \eqref{mu^N_1}--\eqref{mu^N_3}, we recall \eqref{N_hat}, \eqref{path_measures_1}, \eqref{L_kappa}--\eqref{loop_interaction}.
Note that \eqref{mu^N_3} differs from \eqref{mu^N_2} in the factor of the self-interaction.

Given $q \in \N^*$ and $\b \omega=(\omega_1,\ldots,\omega_q) \in \prod_{i=1}^{q} \Omega^{r_i}$ with $r_i \in \N^*$ for $i=1,\ldots,q$ and recalling \eqref{varphi}, we define 
\begin{equation}
\label{Xi_hat_definition}
\widehat{\Xi}^{N}(\b \omega) \deq \sum_{n=q}^{\infty} \frac{n!}{(n-q)!}\, \int \mu^N(\dd \omega_{q+1})\, \cdots\, \mu^{N}(\dd \omega_n) \, \varphi_N (\omega_1,\ldots, \omega_n)\,.
\end{equation}
By convention, the $n=q$ term in \eqref{Xi_hat_definition} equals $q!\,\varphi_N (\omega_1,\ldots, \omega_q)$.
Using \eqref{vector_of_loops_interaction} and \eqref{mu^N_1}, we can rewrite the quantity \eqref{Z^N(omega)} as
\begin{multline}
\label{Xi^N_rewritten}
\Xi^N(\b \omega)=\sum_{n=q}^{\infty} \frac{1}{(n-q)!}\, \int \mu^N(\dd \omega_{q+1})\, \cdots\, \mu^N(\dd \omega_n)\,\prod_{1 \leq i < j \leq n} \exp\left(-\frac{1}{\hatN} \mathcal{V}(\omega_i,\omega_j)\right)\,
\\
\times
\prod_{i=1}^{q} \exp\left(-\frac{1}{2\hatN} \mathcal{V}(\omega_i,\omega_i)\right)\,.
\end{multline}
We now use \eqref{Xi_hat_definition}--\eqref{Xi^N_rewritten}, and \cite[Theorem 2]{Ueltschi_2004} with the notation\footnote{which corresponds to $G_N(\omega_i,\omega_j)$ in our notation, following \eqref{G_N} above.} $\zeta(\omega_i,\omega_j) \equiv \ee^{-\frac{1}{2N} \mathcal{V}(\omega_i,\omega_j)}-1$ to write
\begin{equation}
\label{cluster_expansion}
\frac{\Xi^N(\b \omega)}{\Xi^N}= \left[\sum_{\Pi \in \mathscr{P}_q} \prod_{\xi \in \Pi} \widehat{\Xi}^N\left((\omega_i)_{i \in \xi}\right)\right]\,\prod_{i=1}^{q} \exp\left(-\frac{1}{2\hatN} \mathcal{V}(\omega_i,\omega_i)\right)\,.
\end{equation}
In \eqref{cluster_expansion}, we recall that $\mathscr{P}_q$ denotes the set of all partitions of $\{1,\ldots,q\}$.

Using \eqref{Gamma_kernel_rewritten}, \eqref{mu^N_2}, and \eqref{cluster_expansion}, we obtain that
\begin{multline}
\label{Gamma_kernel_rewritten_3}
(\Gamma^N_{p_1,\ldots,p_{\K}})_{\mathbf{x}^1,\ldots,\mathbf{x}^{\K};\,\mathbf{y}^1,\ldots,\mathbf{y}^{\K}}
\\
=\sum_{\pi \in S_{p_1} \times \cdots \times S_{p_{\K}}} 
\int \widehat{\mu}^{N}_{y_{\pi(1)},\,x_1}(\dd \omega_1)\,\cdots \widehat{\mu}^{N}_{y_{\pi(p)},\,x_p}(\dd \omega_p)
\, \sum_{\Pi \in \mathscr{P}_p} \prod_{\xi \in \Pi} \widehat{\Xi}^N\left((\omega_i)_{i \in \xi}\right)\,.
\end{multline}
Let us note that the self-interaction factors on the right-hand side \eqref{cluster_expansion} are put into the measures $\widehat{\mu}_{y_{\pi(i)}, x_i}$ appearing in \eqref{Gamma_kernel_rewritten_3}. This is the reason we put the self-interacting factors in \eqref{mu^N_2} above; see also \cite[Proposition 5.1 (ii)]{FKSS_2023} for similar arguments.

Given $k \in \N^*$, we take $\pi=\mathrm{Id}$ and consider the quantity
\begin{equation}
\label{J^N}
J^N_{x_1,\ldots,x_k; \,y_1,\ldots,y_k} \deq \int \widehat{\mu}^{N}_{y_1,x_1}(\dd \omega_1)\, \cdots \, \widehat{\mu}^{N}_{y_k,x_k}(\dd \omega_k)\, \left|\widehat{\Xi}^N(\omega_1,\ldots,\omega_k)\right|\,.
\end{equation}
We first show that \eqref{J^N} vanishes as $N \rightarrow \infty$ when $k \geq 2$ and then we show \eqref{Theorem_2_i_claim}
 when $k=1$.

The same arguments apply to
\begin{equation*}
J^N_{x_{i_1},\ldots,x_{i_k};\, y_{\pi(i_1)},\ldots,y_{\pi(i_k)}} \text{ for all } 1 \leq i_1 < i_2 <\cdots <i_k \leq p \text{ and all } \pi \in S_{p_1} \times \cdots \times S_{p_{\K}}\,.
\end{equation*}
In particular, this shows that the contribution to \eqref{Gamma_kernel_rewritten_3} when $\Pi \neq \{\{1\},\{2\},\ldots,\{p\}\}$ vanishes as $N \rightarrow \infty$. We now divide the proof of claim (i) into two steps-the first is the reduction to considering $\Pi = \{\{1\},\{2\},\ldots,\{p\}\}$, and the second is the proof of the claim for this choice of $\Pi$.

\paragraph{\textbf{Step 1:  Proof that the contribution to \eqref{Gamma_kernel_rewritten_3} when $\Pi \neq \{\{1\},\{2\},\ldots,\{p\}\}$ vanishes as $N \rightarrow \infty$}}
Let $k \geq 2$ be given. As was noted above, it suffices to show that \eqref{J^N} vanishes as $N \rightarrow \infty$. To this end, let us note that by using \eqref{Xi_hat_definition}, followed by \eqref{varphi} in \eqref{J^N}, we have 
\begin{multline}
\label{J^N_1}
J^N_{x_1,\ldots,x_k;\,y_1\,\ldots,y_k} \leq \sum_{n=k}^{\infty} \int \widehat{\mu}^{N}_{y_1,x_1}(\dd \omega_1)\, \cdots \,\widehat{\mu}^{N}_{y_k,x_k}(\dd \omega_k)
\frac{1}{(n-k)!} \int \mu^{N}(\dd \omega_{k+1}) \,\cdots \, \mu^{N}(\dd \omega_n)\, 
\\
\times 
\,\left|\sum_{\mathcal{G} \in \mathscr{C}_n} \prod_{\{i,j\} \in \mathcal{G}} G_N(\omega_i,\omega_j) \right|\,.
\end{multline}
By resumming analogously as in \eqref{II_N_rewritten_2}--\eqref{II_N_rewritten_3} with $Q=0$, and by using \eqref{bound_Green_function} and \eqref{mu^N_1}, we have that
\begin{multline}
\label{J^N_2}
\eqref{J^N_1} \leq \sum_{n=k}^{\infty} \int \widehat{\mu}^{N}_{y_1,x_1}(\dd \omega_1)\, \cdots \,\widehat{\mu}^{N}_{y_k,x_k}(\dd \omega_k)  \,N \mathbb{L}_{\kappa}(\dd \omega_{k+1})\, \cdots \,N\mathbb{L}_{\kappa}(\dd \omega_n)\,
\\ 
\times \frac{1}{(n-k)!}\, \sum_{\mathcal{T} \in \mathscr{T}_n} \prod_{\{i,j\} \in \mathcal{T}} \biggl[\frac{1}{N} \,\mathcal{V}(\omega_i,\omega_j)\biggr]\,.
\end{multline}
We now estimate \eqref{J^N_2} by using the integration algorithm introduced in \cite[Section 5]{FKSS_2023} on the lattice (which extends to the continuum by the same methods; see \cite[Section 5]{Garouniatis_Saksida_Sohinger}). 
We use the shorthand $T(\omega) \equiv r$ if $\omega \in \Omega^r$ and $T(\tilde{\omega}) \equiv \tilde{r}$ if $\tilde{\omega} \in \Omega^{\tilde{r}}$. Let us note the following bounds.

\begin{align}
\label{(i)}
&\int \mathbb{L}_{\kappa} (\dd \tilde{\omega})\, T(\tilde{\omega})^q\, \mathcal{V}(\omega,\tilde{\omega}) \lesssim_d \frac{T(\omega)}{\kappa^{q+1}}\, q!\,\|v\|_{L^{\infty}}\,.
\\
\label{(ii)}
&\int \widehat{\mu}^{\infty}_{y,x} (\dd \tilde{\omega})\, T(\tilde{\omega})^q\, \mathcal{V}(\omega,\tilde{\omega}) \lesssim_d \frac{T(\omega)}{\kappa^{q+2}}\, (q+1)!\,\|v\|_{L^{\infty}} \text{ uniformly in 
} x,y \in \Lambda\,.
\\
\label{(iii)}
&\int \widehat{\mu}^{\infty}_{y,x} (\dd \tilde{\omega})\, T(\tilde{\omega})^q \lesssim_d \frac{q!}{\kappa^{q+1}} \text{ uniformly in 
} x,y \in \Lambda\,.
\end{align}
In \eqref{(ii)}--\eqref{(iii)}, we recall \eqref{mu^N_3}. The bound \eqref{(ii)} follows by recalling \eqref{loop_interaction_bound_2} and arguing as for \eqref{factorial_sum_bound}.
Similarly, using \eqref{loop_interaction_bound_2}, \eqref{factorial_sum}--\eqref{heat_kernel_estimate}, we deduce \eqref{(ii)} by noting that 
\begin{multline}
\label{(ii)_proof}
\int \widehat{\mu}_{y,x}^{\infty}(\dd \tilde{\omega}) \,T(\tilde{\omega})^q\,\mathcal{V}(\omega,\tilde{\omega}) \leq \sum_{\tilde{T} \in \N^*} \ee^{-\kappa \tilde{T}}\, \psi^{\tilde{T}}(y-x)\,\tilde{T}^{q+1}\, T(\omega)\, \|v\|_{L^{\infty}} 
\\
\lesssim_d T(\omega)\, \left(\sum_{\tilde{T} \in \N^*} \ee^{-\kappa \tilde{T}} \, \tilde{T}^{q+1} \right)\, \|v\|_{L^{\infty}} \leq \frac{T(\omega)}{\kappa^{q+2}}\, (q+1)!\,\|v\|_{L^{\infty}}\,.
\end{multline}
Moreover, we deduce \eqref{(iii)} by using \eqref{heat_kernel_estimate}, \eqref{factorial_sum} and noting that
\begin{equation}
\label{(iii)_proof}
\int \widehat{\mu}_{y,x}^{\infty}(\dd \tilde{\omega})\, T(\tilde{\omega})^q \leq
\sum_{\tilde{T} \in \N^*} \ee^{-\kappa \tilde{T}}\, \psi^{\tilde{T}}(y-x)\, \tilde{T}^q \lesssim_d \frac{q!}{\kappa^{q+1}}\,.
\end{equation}
We note that the bounds in \eqref{(ii)_proof}--\eqref{(iii)_proof} are uniform in $x,y \in \Lambda$.

Using \eqref{(i)}--\eqref{(iii)} above, the integration algorithm from \cite[Lemma 5.10]{FKSS_2023} (see also \cite[Lemma 5.8]{Garouniatis_Saksida_Sohinger}), and counting the powers of $N$ and $\tfrac{1}{N}$, we deduce that 
\begin{equation}
\label{J^N_3}
\eqref{J^N_2} \lesssim_{k,d,\kappa} \sum_{n=k}^{\infty}  N^{n-k} \,\frac{1}{N^{n-1}} \,C^n\,\frac{\|v\|_{L^{\infty}}^n}{\kappa^{2n}}\, \lesssim_{k,v,\kappa} \frac{1}{N^{k-1}}\,.
\end{equation}
In \eqref{J^N_3}, we also recall \eqref{smallness_condition_1}. When applying the integration algorithm from \cite[Lemma 5.10]{FKSS_2023}, we can ensure that the root of the tree corresponds to an open path\footnote{In \cite[Lemma 5.7]{FKSS_2023} and \cite[Lemma 5.8]{Garouniatis_Saksida_Sohinger}, one also proves an estimate when the root corresponds to a closed path. This is part (iii) of both \cite[Lemma 5.7]{FKSS_2023} and \cite[Lemma 5.8]{Garouniatis_Saksida_Sohinger}, and it is used in the study of the free energy.} and is hence integrated out using (iii). In particular, we conclude that \eqref{J^N} vanishes as $N \rightarrow \infty$ uniformly in $(x_1,\ldots,x_k), (y_1,\ldots,y_k) \in \Lambda^k$ unless $k=1$, as was claimed.

\paragraph{\textbf{Step 2: Analysis of the contribution to \eqref{Gamma_kernel_rewritten_3} when $\Pi = \{\{1\},\{2\},\ldots,\{p\}\}$ and conclusion of the proof of part (i)}}
Using \eqref{J^N_3} in \eqref{Gamma_kernel_rewritten_3}, it follows that
\begin{multline}
\label{Gamma_kernel_rewritten_4}
(\Gamma^N_{p_1,\ldots,p_{\K}})_{\mathbf{x}^1,\ldots,\mathbf{x}^{\K};\,\mathbf{y}^1,\ldots,\mathbf{y}^{\K}}
\\
=\sum_{\pi \in S_{p_1} \times \cdots \times S_{p_{\K}}} 
\int \widehat{\mu}^{N}_{y_{\pi(1)},\,x_1}(\dd \omega_1)\,\cdots \,\widehat{\mu}^{N}_{y_{\pi(p)},\,x_p}(\dd \omega_p)
\, \prod_{i=1}^{p} \widehat{\Xi}^N(\omega_i) +\mathcal{O}_{p,d,v,\kappa,\K}\left(\tfrac{1}{N}\right)\,.
\end{multline}
Here, we also recall \eqref{p=p_1+...+p_M}. The error term in \eqref{Gamma_kernel_rewritten_4} is taken with respect to the norm $\|\cdot\|_{L^{\infty}_{\mathbf{x}}L^{\infty}_{\mathbf{y}}}$.
Pictorially, graphs with more than one open path (in the sense of the Ginibre representation given by Lemma \ref{Ginibre_representation_Z} (ii)) vanish in the limit $N \rightarrow \infty$. 

Let us now analyze the leading-order term in \eqref{Gamma_kernel_rewritten_4}. To this end, let us consider $\pi=\mathrm{Id} \equiv \mathrm{Id}_{\{1,\ldots,p\}}$, and let us define

\begin{equation}
\label{Gamma_kernel_rewritten_4_leading_term}
(\mathcal{C}^N_{p})_{\b x; \b y} \deq 
\int \widehat{\mu}^{N}_{y_1,x_1}(\dd \omega_1)\,\cdots \,\widehat{\mu}^{N}_{y_p,x_p}(\dd \omega_p)\,\, \prod_{i=1}^{p} \widehat{\Xi}^N(\omega_i)
=\prod_{i=1}^{p} (\mathcal{C}^N_1)_{x_i;y_i}\,.
\end{equation}
Note that \eqref{Gamma_kernel_rewritten_4_leading_term} depends on $\kappa$.
The contribution to the leading-order term in \eqref{Gamma_kernel_rewritten_4} corresponding to the other elements $\pi \in S_{p_1} \times \cdots \times S_{p_{\K}}$ is analyzed analogously.

We recall \eqref{varphi}, \eqref{mu^N_1}, \eqref{Xi_hat_definition}, and note that for all $x,y \in \Lambda$, we can write
\begin{equation}
\label{C^N_{x;y}}
(\mathcal{C}^N_1)_{x;y}=\sum_{n=1}^{\infty} n\, \int \widehat{\mu}^{N}_{y,x}(\dd \omega_1)\, \prod_{i=2}^{n} \left[N\mathbb{L}_{\kappa}(\dd \omega_i)\, \ee^{-\frac{1}{2 N}\, \mathcal{V}(\omega_i,\omega_i)} \right]\,
\varphi_N(\omega_1,\ldots,\omega_n)\,.
\end{equation}
In comparison with the free energy which involves only closed paths \eqref{log_Z^N_B}, the quantity \eqref{C^N_{x;y}} involves in addition one open path $\omega_1$.

By recalling \eqref{mu^N_2}--\eqref{mu^N_3}, using \eqref{(i)}, \eqref{(iii)}, 
counting the powers of $N$ and $\frac{1}{N}$, and arguing analogously as for \eqref{1/N_expansion_2} with $Q=1$ and \eqref{L_0=T(kappa)} in the proof of Proposition \ref{Proposition_1}, we obtain that
\begin{equation}
\label{C^N_{x;y}_approximation}
(\mathcal{C}^N_1)_{x;y}=T_{x,y}(\kappa)+\mathcal{O}_{d,v,\kappa} \bigl(\tfrac{1}{N}\bigr)\,,
\end{equation}
where, in analogy with \eqref{T(kappa)_rewritten}, we define
\begin{equation}
\label{T_{x,y}(kappa)}
T_{x,y}(\kappa) \deq \sum_{n=1}^{\infty} \frac{1}{(n-1)!}\,\sum_{\mathcal{T} \in \mathscr{T}_n}   \int \widehat{\mu}^{\infty}_{y,x}(\dd \omega_1)\,  \mathbb{L}_{\kappa}(\dd \omega_2)\,\cdots\, \mathbb{L}_{\kappa}(\dd \omega_n)\,\prod_{\{i,j\} \in \mathcal{T}}\left[-\mathcal{V}(\omega_i,\omega_j)\right]\,.
\end{equation} 
and the error in \eqref{C^N_{x;y}_approximation} is taken in the $L^{\infty}_x L^{\infty}_y$ norm. 
The only difference is that when we are integrating over the open path $\omega_1$, we are using the estimate \eqref{(iii)} above.
Note that in \eqref{T_{x,y}(kappa)}, we are summing over unrooted trees on $\{1,\ldots,n\}$. We a posteriori designate the root to be the vertex corresponding to the label $1$, i.e.\ to the one open path $\omega_1$. Note that in \eqref{T_{x,y}(kappa)}, we are summing over cactus diagrams as in Figure \ref{fig:Ninfty} above.

Arguing analogously as for \eqref{T(kappa)_rewritten_2}, we can rewrite \eqref{T_{x,y}(kappa)} as
\begin{multline}
\label{T_{x,y}(kappa)_rewritten}
T_{x,y}(\kappa)=\int \widehat{\mu}^{\infty}_{y,x} (\dd \omega_1)\, \sum_{\ell=0}^{\infty} \prod_{m=1}^{\ell} \Biggl\{\sum_{k_m=1}^{\infty}  \frac{1}{(k_m-1)!} \sum_{\mathcal{T}_m \in \widehat{\mathscr{T}}_{k_m}}
\int \prod_{i=1}^{k_m} \mathbb{L}_{\kappa}(\dd \omega_{m,i})\,\left[-\mathcal{V}(\omega_1,\omega_{m,1})\right]
\\
\times \prod_{\{i,j\} \in \mathcal{T}_m}
\bigl[-\mathcal{V}(\omega_{m,i},\omega_{m,j})\bigr]
\Biggr\}\,.
\end{multline}
By arguing as for \eqref{T(kappa)_rewritten_2B}--\eqref{T(kappa)_rewritten_3}, we obtain that 
\begin{multline}
\label{T_{x,y}(kappa)_rewritten_2}
\eqref{T_{x,y}(kappa)_rewritten}= 
\int \widehat{\mu}^{\infty}_{y,x} (\dd \omega_1)\, \sum_{\ell=0}^{\infty} \prod_{m=1}^{\ell} \Biggl\{\sum_{k_m=1}^{\infty}  \frac{1}{(k_m-1)!} \sum_{\mathcal{T}_m \in \widehat{\mathscr{T}}_{k_m}}
\int  \mathbb{L}_{\kappa}(\dd \omega_{m,1})
\\
\times
\biggl[-\int_0^{r_1} \dd s_m\,\int_0^{r_{m,1}}\dd s_{m,1}\,\delta([s_m]-[s_{m,1}])\,v(\omega_1(s_m)-\omega_{m,1}(s_{m,1}))
\biggr]
\\
\times \int \prod_{i=2}^{k_m} \mathbb{L}_{\kappa}(\dd \omega_{m,i})\,\prod_{\{i,j\} \in \mathcal{T}_m}
\bigl[-\mathcal{V}(\omega_{m,i},\omega_{m,j})\bigr]
\Biggr\}
\\
=\int \widehat{\mu}^{\infty}_{y,x} (\dd \omega_1)\, \sum_{\ell=0}^{\infty} 
\frac{1}{\ell!} \int_0^{r_1} \dd s_1\,  \cdots \int_0^{r_1} \dd s_{\ell}\,
\prod_{m=1}^{\ell} \Biggl\{\sum_{k_m=1}^{\infty}  \frac{1}{(k_m-1)!} \sum_{\mathcal{T}_m \in \widehat{\mathscr{T}}_{k_m}}
\int  \mathbb{L}_{\kappa}(\dd \omega_{m,1})
\\
\times
\biggl[-\,
\int_0^{r_{m,1}}\dd s_{m,1}\,\delta([s_m]-[s_{m,1}])\,v(\omega_1(s_m)-\omega_{m,1}(s_{m,1}))
\biggr]
\\
\times \int \prod_{i=2}^{k_m} \mathbb{L}_{\kappa}(\dd \omega_{m,i})\,\prod_{\{i,j\} \in \mathcal{T}_m}
\bigl[-\mathcal{V}(\omega_{m,i},\omega_{m,j})\bigr]
\Biggr\}\,.
\end{multline}
In \eqref{T_{x,y}(kappa)_rewritten_2}, we write $r_1 \equiv T(\omega_1)$ and  $r_{m,1} \equiv T(\omega_{m,1})$ for $m=1, \ldots, \ell$. 
Recalling \eqref{f_kappa_definition}, \eqref{translation_invariance}, we obtain from \eqref{T_{x,y}(kappa)_rewritten_2} that
\begin{equation}
\label{T_{x,y}(kappa)_rewritten_3}
T_{x,y}(\kappa)=\int \widehat{\mu}^{\infty}_{y,x} (\dd \omega_1) \,\exp\left(\int_0^{r_1} \dd s\, f_{\kappa}(s,\omega_1(s))\right)=\int \widehat{\mu}^{\infty}_{y,x}(\dd \omega_1)\, \ee^{r_1 f_{\kappa}}\,.
\end{equation}
Using \eqref{Gamma_kernel_rewritten_4}--\eqref{Gamma_kernel_rewritten_4_leading_term}, \eqref{C^N_{x;y}_approximation}, and \eqref{T_{x,y}(kappa)_rewritten_3} and writing $r_i \equiv T(\omega_i)$ for $i=1,\ldots,p$, we obtain that 
\begin{equation}
\label{Theorem_2_i_proof}
(\Gamma^N_{p_1,\ldots,p_{\K}})_{\mathbf{x}^1,\ldots,\mathbf{x}^{\K};\,\mathbf{y}^1,\ldots,\mathbf{y}^{\K}}=\sum_{\pi \in S_{p_1} \times \cdots \times S_{p_{\K}}} 
\prod_{i=1}^{p}\left[ \int \widehat{\mu}^{\infty}_{y_{\pi(i)},\,x_i} (\dd \omega_i)\,\ee^{r_i f_{\kappa}} \right]
+\mathcal{O}_{p,d,v,\kappa,\K}\left(\tfrac{1}{N}\right)\,.
\end{equation}
We deduce \eqref{Theorem_2_i_claim} from \eqref{Theorem_2_i_proof} by recalling \eqref{varphi}, \eqref{mu^N_3}--\eqref{Xi_hat_definition}, and \eqref{Gamma_kernel_rewritten_3}.
This proves claim (i).

We now prove claim (ii). For simplicity of notation, let us first consider the case $p=1$.  
The case for general $p$ follows by minor modifications. 
Our starting point is \eqref{Gamma_kernel_rewritten_3} with $\K=1$ and $p_1=1$. We write 
\begin{multline}
\label{ii_A}
(\Gamma^N_{1})_{x;y}
=\int \widehat{\mu}^{N}_{y,\,x}(\dd \omega_1)\,\widehat{\Xi}^N(\omega_1)
\\
=(\widehat{\Gamma}_1)_{x;y}+ \sum_{n=2}^{\infty} \frac{n!}{(n-1)!}\,\int \widehat{\mu}^{N}_{y,x}(\dd \omega_1) \, \mu^N(\dd \omega_2)\, \cdots \, \mu^N(\dd \omega_n)\,
\varphi_N(\omega_1,\ldots,\omega_n)
\,.
\end{multline}
In \eqref{ii_A}, we recall \eqref{G_N}, \eqref{widetilde_Gamma}, \eqref{varphi}, \eqref{mu^N_1}--\eqref{mu^N_2}, and \eqref{Xi_hat_definition}.
Let us emphasize that in the $N \rightarrow 0$ regime, by \eqref{N_hat}, we are taking 
\begin{equation}
\label{G_N_2}
G_N(\omega,\tilde{\omega})=\ee^{-\mathcal{V}(\omega,\tilde{\omega})}-1
\end{equation}
in \eqref{G_N}.
Part (ii) follows if we show that for $N$ small enough depending on $d$ and $\kappa$, we have
\begin{equation}
\label{ii_B}
\left|\sum_{n=2}^{\infty} \frac{n!}{(n-1)!}\,\int \widehat{\mu}^{N}_{y,x}(\dd \omega_1) \, \mu^N(\dd \omega_2)\, \cdots \, \mu^N(\dd \omega_n)\,
\varphi_N(\omega_1,\ldots,\omega_n)\right| \lesssim_{d,\kappa} N\,,
\end{equation}
uniformly in $x,y \in \Lambda$. Let us note that the implied constant in \eqref{ii_B} does not depend on $v$.

We now prove \eqref{ii_B}. To this end, let us first note that by \eqref{loop_interaction_bound_1} and \eqref{G_N_2}, we have 
\begin{equation}
\label{G_N_2_bound}
|G_N(\omega_i,\omega_j)| \leq 1\,.
\end{equation}
For $n \geq 2$ fixed, by the tree bound from \cite[Lemma 5.6]{FKSS_2023} and \eqref{G_N_2_bound}, we have
\begin{equation}
\label{ii_C_1}
|\varphi_N(\omega_1,\ldots,\omega_n)| \leq \frac{1}{n!} \sum_{\mathcal{T} \in \mathscr{T}_n} \prod_{\{i,j\} \in \mathcal{T}} \left| G_N(\omega_i,\omega_j) \right| \leq \frac{1}{n!}  \left|\mathscr{T}_n \right|\,.
\end{equation}
By Cayley's formula \cite[Proposition 5.3.2]{Stanley_EC2}, we have $|\mathscr{T}_n| \leq n^{n-2}$. Combining this with Stirling's formula and \eqref{ii_C_1}, we have
\begin{equation}
\label{ii_C}
|\varphi_N(\omega_1,\ldots,\omega_n)| \lesssim \frac{1}{\sqrt{2\pi n} \left(\frac{n}{e}\right)^n}\,n^{n-2} \leq C^n\,.
\end{equation}

Using \eqref{ii_C} and recalling \eqref{loop_interaction_bound_1}, \eqref{mu^N_1}--\eqref{mu^N_3}, it follows that 
\begin{multline}
\label{ii_D}
\left|\sum_{n=2}^{\infty} \frac{n!}{(n-1)!}\,\int \widehat{\mu}^{N}_{y,x}(\dd \omega_1) \, \mu^N(\dd \omega_2)\, \cdots \, \mu^N(\dd \omega_n)\,
\varphi_N(\omega_1,\ldots,\omega_n)\right|
\\
\leq
\sum_{n=2}^{\infty} C^n N^{n-1}\,  \int \widehat{\mu}^{\infty}_{y,x}(\dd \omega_1)\, \mathbb{L}_{\kappa}(\dd \omega_2) \, \cdots \, \mathbb{L}_{\kappa}(\dd \omega_n)\,.
\end{multline}
By \eqref{heat_kernel_estimate}, \eqref{W^T_identity}, and \eqref{mu^N_3}, we have

\begin{equation}
\label{ii_D_1}
\int \widehat{\mu}^{\infty}_{y,x}(\dd \omega) \leq \int \sum_{r=1}^{\infty} \ee^{-\kappa r}\, \psi^T(y-x) \lesssim_d \sum_{r=1}^{\infty} \ee^{-\kappa r} \lesssim_{\kappa} 1\,,
\end{equation}
uniformly in $x,y \in \Lambda$.
By \eqref{factorial_sum_bound_1}, \eqref{ii_D_1}, it follows that 
\begin{equation}
\label{ii_E}
\eqref{ii_D} \leq \sum_{n=2}^{\infty} C_{d,\kappa}^n N^{n-2}=\mathcal{O}_{d,\kappa}(N)
\end{equation}
for $N$ small enough depending on $d,\kappa$.
We hence deduce \eqref{ii_B} from \eqref{ii_E} and claim (ii) follows when $p=1$.

The analysis for general $p \in \N^*$ is analogous. We just outline the main differences. Again, the starting point is \eqref{Gamma_kernel_rewritten_3} with $\K=1$, where now $p_1=p$. Given $q \in \N^*$ and $\tilde{x}_1,\ldots,\tilde{x}_q, \tilde{y}_1,\ldots,\tilde{y}_q \in \Lambda$,
we write, by \eqref{Xi_hat_definition}
\begin{multline}
\label{Theorem_1.6_ii_general_p_1}
\int \widehat{\mu}^N_{\tilde{y}_1,\tilde{x}_1}(\dd \omega_1) \cdots \widehat{\mu}^N_{\tilde{y}_q,\tilde{x}_q}(\dd \omega_q)
\,\widehat{\Xi}^{N}(\omega_1,\ldots,\omega_q)
\\
=q! \int \widehat{\mu}^N_{\tilde{y}_1,\tilde{x}_1}(\dd \omega_1) \cdots \widehat{\mu}^N_{\tilde{y}_q,\tilde{x}_q}(\dd \omega_q)
\,\varphi_N(\omega_1,\ldots,\omega_q)
\\
+\sum_{n=q+1}^{\infty} \frac{n!}{(n-q)!}\, \int \widehat{\mu}^N_{\tilde{y}_1,\tilde{x}_1}(\dd \omega_1) \cdots \widehat{\mu}^N_{\tilde{y}_q,\tilde{x}_q}(\dd \omega_q)\, \mu^N(\dd \omega_{q+1})\, \cdots \, \mu^N(\dd \omega_n)\, \varphi_N(\omega_1,\ldots,\omega_n)
\\
=\int \widehat{\mu}^N_{\tilde{y}_1,\tilde{x}_1}(\dd \omega_1) \cdots \widehat{\mu}^N_{\tilde{y}_q,\tilde{x}_q}(\dd \omega_q)
\,\sum_{\mathcal{G} \in \mathscr{C}_q} \prod_{\{i,j\} \in \mathcal{G}} \left[\ee^{-\mathcal{V}(\omega_i,\omega_j)}-1\right]+\mathcal{O}_{d,\kappa,q}(N)\,.
\end{multline}
For the leading term on the right-hand side of \eqref{Theorem_1.6_ii_general_p_1}, we recalled \eqref{varphi}. In order to obtain the estimate on the error term in \eqref{Theorem_1.6_ii_general_p_1}, we argued analogously as for \eqref{ii_B}. Note that now the implied constant depends on $q$. We now use \eqref{Theorem_1.6_ii_general_p_1} in \eqref{Gamma_kernel_rewritten_3} to deduce \eqref{widetilde_Gamma} for general $p \in \N^*$, with $F$ given by \eqref{F_definition}.
\end{proof}

\begin{remark}
We could further expand in \eqref{C^N_{x;y}_approximation} by arguing as in the proof of Proposition \ref{Proposition_1} (ii) above. This would give us an asymptotic expansion similar to \eqref{1/N_expansion}--\eqref{1/N_expansion_2} in \eqref{Theorem_2_i_claim}. 
\end{remark}

\begin{remark}
\label{smallness_assumption_on_v_2}
Let us note that we are using \eqref{smallness_condition_1} in order to obtain \eqref{C^N_{x;y}_approximation} in the proof of Theorem \ref{Theorem_2} (i). This is analogous to the arguments used as in \eqref{hat_I_q_bound} and \eqref{Step_2_conclusion_A}  in the proof of  Proposition \ref{Proposition_1}.
\end{remark}

\begin{remark}
\label{Assumption_3.1_remark_2}
In the proof of \ref{Theorem_2} (ii), we do not need to assume \eqref{smallness_condition_1} as we can use the bound \eqref{G_N_2_bound}, which in turn implies \eqref{ii_C}. This is in comparison with the bound \eqref{bound_Green_function} that we need to use in the $N \rightarrow \infty$ regime, as we need to extract the factors of $\frac{1}{N}$ in order to balance out the factors of $N$ appearing in $N \mathbb{L}_{\kappa}(\dd \omega_i)$ in the Ginibre representation from Lemma \ref{Ginibre_representation_Z}.
\end{remark}

\appendix

\section{The modified Kruskal algorithm and graph counting bounds}
\label{Lemma_1_Lemma_2_proof}
In this appendix, we prove Lemma \ref{Lemma_1} and Lemma \ref{Lemma_2}, both of which were used in the proof of Proposition \ref{Proposition_1} in Section \ref{Section_3.1}.

\begin{proof}[Proof of Lemma \ref{Lemma_1}]
We construct the map $\mathcal{K}$ explicitly, using a suitable modification of the Kruskal map \cite{Kruskal_1956}.
To this end, we first order the edges on the complete graph on $\{1,\ldots,n\}$ according to an arbitrary strict linear order $<$. Given $\mathcal{G} \in \mathscr{L}_{n,\geq q}$, we define the sequence $(F_k)_{k \geq 0} \equiv (F_k(\mathcal{G}))_{k \geq 0}$ of subgraphs of $\mathcal{G}$ in the following way.
\begin{itemize}
\item[(i)] $F_0\deq\emptyset$.
\item[(ii)] Let $k \in \N$ be given. We find the smallest edge $e_{k+1} \in \mathcal{G} \setminus F_k$ with the property that $F_k \cup \{e_{k+1}\}$ satisfies 
\begin{equation}
\label{F_k}
\delta'_1+\cdots+\delta'_n \leq 2(n-1+q)\,,
\end{equation}
where in \eqref{F_k}, $\delta'_1,\ldots,\delta'_n$ denote the degrees of the vertices of $F_k \cup \{e_{k+1}\}$.
If no such edge $e_{k+1}$ exists, we let $F_{k+1}\deq F_k$, and terminate the procedure.
\end{itemize}
By construction, given $\mathcal{G} \in \mathscr{L}_{n,\geq q}$, there exists $k \in \N$ such that the procedure above terminates at the $k$-th step. For such $k$, we define $\mathcal{K}(\mathcal{G}) \deq F_k$.
Given $\Gamma \in \mathscr{L}_{n,q}$, we define 
\begin{equation}
\label{M(L)_definition}
M(\Gamma)\deq\mathop{\bigcup_{\mathcal{G} \in \mathscr{L}_{n,\geq q}}}_{\mathcal{K}(\mathcal{G})=\Gamma} \mathcal{G}\,.
\end{equation}
In \eqref{M(L)_definition} and in the sequel, the union refers to the set of edges.
Let us now show that \eqref{M(L)_definition} satisfies \eqref{M(L)}. In particular, it suffices to show that \eqref{M(L)_definition} satisfies the following three properties.
\begin{itemize} 
\item[(i)] $\mathcal{K}(\Gamma)=\Gamma$.
\item[(ii)] Let $\mathcal{G}_1, \mathcal{G}_2 \in \mathscr{L}_{n,\geq q}$ be such that $\mathcal{K}(\mathcal{G}_1)=\mathcal{K}(\mathcal{G}_2)=\Gamma$. Then, we have $\mathcal{K}(\mathcal{G}_1 \cup \mathcal{G}_2)=\Gamma$.
\item[(iii)] Let $\mathcal{G}_1, \mathcal{G}_2 \in \mathscr{L}_{n,\geq q}$ be such that $\Gamma \subset \mathcal{G}_2 \subset \mathcal{G}_1$ and $\mathcal{K}(\mathcal{G}_1)=\Gamma$. Then, we have  $\mathcal{K}(\mathcal{G}_2)=\Gamma$.
\end{itemize}
Let us note that claims (i) and (iii) follow immediately from the construction of the map $\mathcal{K}$. 

Let us now prove claim (ii). We argue by contradiction. Let us assume that $\mathcal{K}(G_1 \cup \mathcal{G}_2) \neq \Gamma$. By construction of $\mathcal{K}$, there exists $m \in \N^*$ such that 
\begin{equation}
\label{Lemma_1_1}
F_m(\mathcal{G}_1 \cup \mathcal{G}_2) \neq F_m(\mathcal{G}_1)=F_m(\mathcal{G}_2)\,.
\end{equation}
We choose $m$ to be the smallest integer satisfying \eqref{Lemma_1_1}.
Let us note that $m \geq 2$ since $F_1(\mathcal{G}_1 \cup \mathcal{G}_2)=F_1(\mathcal{G}_1)=F_1(\mathcal{G}_2)$ is the smallest edge of $\Gamma$. By minimality of $m$, we have that 
\begin{equation}
\label{Lemma_1_2}
F_{m-1}(\mathcal{G}_1 \cup \mathcal{G}_2)=F_{m-1}(\mathcal{G}_1)=F_{m-1}(\mathcal{G}_2)\,.
\end{equation}
By construction of the map $\mathcal{K}$ applied to $\mathcal{G}_1 \cup \mathcal{G}_2$, we have that
\begin{equation}
\label{Lemma_1_3}
F_m(\mathcal{G}_1 \cup \mathcal{G}_2)=F_{m-1}(\mathcal{G}_1 \cup \mathcal{G}_2) \cup \{e\}
\end{equation}
for some edge $e \in \mathcal{G}_1 \cup \mathcal{G}_2$. If $e \in \mathcal{G}_1$, by using \eqref{Lemma_1_2}--\eqref{Lemma_1_3} and the construction of $\mathcal{K}$, we obtain that 
$F_m(\mathcal{G}_1)=F_m(\mathcal{G}_1 \cup \mathcal{G}_2)=F_{m-1}(\mathcal{G}_1) \cup \{e\}$, thus contradicting \eqref{Lemma_1_1}. Similarly, we obtain a contradiction in the case when $e \in \mathcal{G}_2$. This shows claim (ii).
\end{proof}

\begin{proof}[Proof of Lemma \ref{Lemma_2}]
As in the proof of Lemma \ref{Lemma_1}, we impose a strict linear order $<$ on the edges of the complete graph on $\{1,\ldots,n\}$. Using this order, we can define a map $\mathbf{K} \equiv \mathbf{K}_{q}: \mathscr{L}_{n,q} \rightarrow \mathscr{T}_{n}$ using the Kruskal algorithm \cite{Kruskal_1956}. By this map, given $\Gamma \in \mathscr{L}_{n,q}$, the graph $\mathbf{K}(\Gamma) \in \mathscr{T}_n$ is a spanning tree.

Let us now analyze how $\mathbf{K}$ acts on $\mathscr{L}^{\delta_1,\ldots,\delta_n}_{n,q}$. We note that, given $\Gamma \in \mathscr{L}^{\delta_1,\ldots,\delta_n}_{n,q}$, we have that 
\begin{equation*}
\mathbf{K}(\Gamma) \in \mathscr{T}^{\delta'_1,\ldots,\delta'_n}_{n} \equiv  \mathscr{L}^{\delta'_1,\ldots,\delta'_n}_{n,0} \,,
\end{equation*}
where 
\begin{equation}
\label{delta'}
\delta'_1+\cdots+\delta'_n=2(n-1)\,,\qquad \delta'_i \geq \delta_i -q \quad \forall i \in \{1,\ldots,n\}\,.
\end{equation}
Here, we recalled \eqref{compatibility_condition}.
Let us note that 
\begin{equation}
\label{tree_bound_2}
\bigl|\mathscr{T}^{\delta'_1,\ldots,\delta'_n}_{n}\bigr| = \frac{(n-2)!}{(\delta'_1-1)!\, \cdots \,(\delta'_n-1)!}\,.
\end{equation}
The bound \eqref{tree_bound_2} is a well-known result, which can be obtained e.g.\ from \cite[Theorem 11.5.1]{Brualdi} and \cite[Theorem 5.3.4]{Stanley_EC2}. 
For $i=1,\ldots,n$, we let 
\begin{equation}
\label{Delta_i}
\Delta_i \deq \delta_i-\delta'_i\,.
\end{equation}
By \eqref{compatibility_condition}, \eqref{delta'}, and \eqref{Delta_i}, we have that
\begin{equation}
\label{Delta_i_2}
\sum_{i=1}^{n} \Delta_i=2q\,.
\end{equation}
For all $i=1,\ldots,n$, we hence have that 
\begin{equation}
\label{Delta_i_3}
\frac{(\delta_i-1)!}{(\delta'_i-1)!} \leq 2^{\delta_i-1}\,\Delta_i!
\end{equation}
since $\binom{\delta_i-1}{\delta'_i-1} \leq 2^{\delta_i-1}$.
By \eqref{compatibility_condition}, \eqref{Delta_i_2}--\eqref{Delta_i_3}, we have that
\begin{equation}
\label{delta'_2}
\frac{(\delta_1-1)!\,\cdots\,(\delta_n-1)!}{(\delta'_1-1)!\,\cdots\,(\delta'_n-1)!}=2^{n+2(q-1)}\, \prod_{i=1}^{n} \Delta_i!
\leq 2^{n+2(q-1)}\, \left(\Delta_1+\cdots+\Delta_n\right)!= 2^{n+2(q-1)}\,(2q)!
\,.
\end{equation}
In \eqref{delta'_2}, we iteratively used the inequality 
\begin{equation}
\label{a!_b!}
a! \,b! \leq (a+b)!\,.
\end{equation}
Using \eqref{tree_bound_2}--\eqref{delta'_2} and noting that we can choose the $q$ edges of $\Gamma$ which are deleted when forming the spanning tree $\mathbf{K}(\Gamma)$ in 
\begin{equation*}
\binom{\binom{n}{2}}{q} \leq \frac{n^{2q}}{q!} 
\end{equation*}
ways, we conclude that \eqref{Lemma_2_bound} holds.
\end{proof}

\bigskip

\noindent
J\"urg Fr\"ohlich, ETH Z\"urich, Institute for Theoretical Physics, \href{mailto:juerg@phys.ethz.ch}{juerg@phys.ethz.ch}.
\\[0.3em]
Antti Knowles, University of Geneva, Section of Mathematics, \href{mailto:antti.knowles@unige.ch}{antti.knowles@unige.ch}.
\\[0.3em]
Vedran Sohinger, University of Warwick, Mathematics Institute, \href{mailto:V.Sohinger@warwick.ac.uk}{V.Sohinger@warwick.ac.uk}.

\paragraph{Acknowledgements}
AK acknowledges funding from the European Research Council (ERC) and
the Swiss State Secretariat for Education, Research and Innovation (SERI) through the consolidator
grant ProbQuant, as well as funding from the Swiss National Science Foundation through the NCCR
SwissMAP grant. The authors thank Benjamin Schlein and Daniel Ueltschi for useful discussions about this project.
\paragraph{AI disclaimer} AI did not contribute to the formulation, proofs, or writing of any results in this paper. The images in the document were constructed in tikz with the assistance of Claude Opus 4.8 and 5.5. The latter AI software was also used to check the references in the bibliography.
\end{document}